\pdfoutput=1
\documentclass[twocolumn,floatfix,amsmath,amssymb,superscriptaddress,nofootinbib,longbibliography]{revtex4-2}

\usepackage[colorlinks=true,linkcolor=blue,citecolor=blue]{hyperref}
\usepackage[utf8]{inputenc}
\usepackage{bm}
\usepackage{array}
\usepackage{mathtools}
\usepackage{parskip}
\usepackage{dsfont}
\usepackage{physics}
\usepackage{graphicx}

\begin{document}

\preprint{}
\title{Non-Hermitian solitonic DNA as non-Abelian topological memory}

\author{Russell Yang}
\email{russell.yang@alumni.harvard.edu}
\author{Ching Hua Lee}
\affiliation{Department of Physics, National University of Singapore, Singapore 117542}
\date{\today}

\begin{abstract}
Information storage in a dynamical medium faces two competing demands: writing must be fast, while the stored record must neither decay nor be corrupted by the medium's own evolution. We show that non-linear lattices governed by asymmetric Lotka--Volterra dynamics resolve this tension by autonomously writing a topological record of their own soliton dynamics. By combining three seemingly disparate ingredients, namely non-linearity, non-Hermiticity, and internal spinor-like interactions, we achieve a complete realization of this new paradigm. Here, we derive closed-form propagation laws for the lattice solitons and show that asymmetric, non-Hermitian couplings amplify a soliton exponentially along its path, curving its worldline through a non-linear analogue of the non-Hermitian skin effect. When solitons carrying distinct internal components collide, they deposit permanent, chirally signed imprints on the lattice background, which degrade orders of magnitude more slowly than they are written. The curved trajectories lead to repeated collisions that braid the soliton worldlines, and the ordered sequence of signed imprints constitutes a braid word, i.e., a topological object that is insensitive to continuous perturbations of the underlying dynamics, classified by knot invariants such as the Alexander polynomial, and reconstructable from a single late-time snapshot of the lattice without knowledge of the intermediate evolution. In analogy with the base sequence of a DNA strand, the lattice thus stores information as an ordered string of discrete symbols along a one-dimensional medium. Our results establish solitonic braiding as a design principle for topologically protected classical memory in far-from-equilibrium systems.
\end{abstract}

\maketitle

\section{Introduction}

Solitary waves, or solitons, are a prized class of stable solutions to non-linear partial differential equations and coupled systems of differential equations~\cite{drazin_solitons_2002,dauxois_physics_2006}. Their realization necessarily entails non-linearity, which permits the balanced cancellation of dispersive effects~\cite{zabusky_interaction_1965,gardner_method_1967}, such that the wave packet retains its shape as it propagates and remains well localised with a definite position at every instant. On discrete lattices this balance is exemplified by the integrable Toda and Volterra chains~\cite{toda_vibration_1967,toda_theory_1989,flaschka_toda_1974,manakov_complete_1975,kac_explicitly_1975}, whose multi-soliton solutions survive collisions with at most a phase shift. Beyond their mathematical significance, solitons have been harnessed across a wide variety of platforms, ranging from optical-fibre communication~\cite{hasegawa_transmission_1973,mollenauer_experimental_1980}, microresonator frequency combs~\cite{kippenberg_dissipative_2018} and discrete or topological waveguide arrays~\cite{christodoulides_discrete_1988,lederer_discrete_2008,mukherjee_observation_2020,jurgensen_quantized_2021,szameit_discrete_2024} to matter-wave solitons in Bose--Einstein condensates~\cite{khaykovich_formation_2002,strecker_formation_2002,nguyen_collisions_2014}. One such lattice model is the Asymmetric Lotka--Volterra Equation (ALVE), which governs antisymmetrically coupled population networks~\cite{lotka_analytical_1920,volterra_fluctuations_1926,goelVolterraOtherNonlinear1971,hofbauer_evolutionary_1998}, condensate occupations~\cite{vorbergGeneralizedBoseEinsteinCondensation2013,knebelEvolutionaryGamesCondensates2015}, and evolutionary games~\cite{akinEvolutionaryDynamicsZerosum1984,chawanyaLargeDimensionalReplicatorEquations2002,knebelCoexistenceSurvivalConservative2013}. Its topological and non-Hermitian properties have recently come into the spotlight~\cite{yoshida_chiral_2021,yoshida_nonhermitian_2022,umer_topologically_2022,zhang_emergent_2023,liang_edge_2026,sone_hermitian_2026}, and soliton solutions of the ALVE have been reported previously~\cite{knebelTopologicalPhaseTransition2020a}. However, their quantitative propagation laws, their response to non-Hermitian couplings, and their potential for information storage have not been systematically investigated.

The robustness and discreteness of lattice solitons, which keep a definite position and survive collisions intact, are precisely the properties one would want from a carrier of information. This raises the question of whether solitons can be made to remember their own history, and in particular whether a lattice system can record how its solitons have crossed one another. Two developments outside soliton physics suggest that such a record is within reach.

The first is the physics of open classical and quantum systems, which are effectively described by non-Hermitian Hamiltonians~\cite{bender_real_1998,ruter_observation_2010,regensburger_paritytime_2012,elganainy_nonhermitian_2018,miri_exceptional_2019,ozdemir_paritytime_2019,ashida_nonhermitian_2020,bergholtz_exceptional_2021,okuma_nonhermitian_2023,meng_exceptional_2024}, whose most striking manifestation is the non-Hermitian skin effect (NHSE), the exponential accumulation of all linear eigenstates at a boundary under asymmetric couplings~\cite{hatano_localization_1996,hatano_vortex_1997,yao_edge_2018,kunst_biorthogonal_2018,lee_anatomy_2019,yokomizo_nonbloch_2019,okuma_topological_2020,zhang_correspondence_2020,li_critical_2020,li_impurity_2021,lin_topological_2023,zhang_review_2022,wang_amoeba_2024,gohsrich_nonhermitian_2025}. The NHSE reshapes spectra and band topology~\cite{gong_topological_2018,kawabata_symmetry_2019,li_geometric_2019,tai_zoology_2023,li_pseudogaps_2022,yang_designing_2022,lee_hybrid_2019,zou_observation_2021}, responses and dynamics~\cite{lee_unraveling_2020,li_quantized_2021,lee_ultrafast_2020,lee_exceptional_2022,qin_kinked_2024,xiao_observation_2024,yang_reversing_2026} and interacting many-body states~\cite{mu_emergent_2020,lee_manybody_2021,shen_nonhermitian_2022,qin_dynamical_2025}, and has been observed in photonic~\cite{weidemann_topological_2020,xiao_nonhermitian_2020}, mechanical~\cite{brandenbourger_nonreciprocal_2019,ghatak_observation_2020}, electrical-circuit~\cite{helbig_generalized_2020,hofmann_reciprocal_2020,stegmaier_topological_2021}, acoustic~\cite{zhang_acoustic_2021}, cold-atom~\cite{li_topological_2020,lei_activating_2024,liang_dynamic_2022,zhao_twodimensional_2025} and digital quantum~\cite{shen_observation_2025} platforms. Its non-linear extension has only recently come into focus, through non-linear skin modes and skin solitons~\cite{yuce_nonlinear_2021,ezawa_dynamical_2022,manda_skin_2024,longhi_modulational_2025,kawabata_hopf_2025,wang_nonlinear_2025,wu_observation_2026,li_solitons_2026,kokkinakis_selftrapping_2026}, accelerating wave packets~\cite{manda_crossovers_2026} and non-reciprocally driven solitons and pulses~\cite{veenstra_nonreciprocal_2024,jana_harnessing_2025}, and whether its accumulation mechanism can curve soliton worldlines in a controlled manner remains largely unexplored.

The second is the long-standing recognition that topological degrees of freedom are robust carriers of information. In topological quantum computation, braiding non-Abelian anyons realizes operations that are protected because they depend only on the topology of the braiding worldlines~\cite{kitaev_faulttolerant_2003,freedman_topological_2003,kitaev_anyons_2006,nayak_nonabelian_2008,dassarma_majorana_2015}, and braiding operations have recently been demonstrated on superconducting~\cite{andersen_nonabelian_2023,xu_nonabelian_2024} and trapped-ion~\cite{iqbal_nonabelian_2024} processors, on photonic chips~\cite{zhang_nonabelian_2022} and in acoustic waveguides~\cite{chen_classical_2022,yang_nonabelian_2024}. Knot and braid invariants also arise in classical wave settings, from Chern--Simons field theory~\cite{witten_quantum_1989,atiyahGeometryPhysicsKnots1993,kauffman_knots_2001} to momentum-space nodal knots and linkages that have been imaged directly in metamaterials~\cite{li_realistic_2018,li_seifert_2019,lee_imaging_2020} and the braids and knots formed by non-Hermitian energy bands~\cite{wang_topological_2021,patil_measuring_2022,zhang_observation_2023,guo_exceptional_2023}. Separately, yet on a related note, DNA exemplifies how a one-dimensional medium carrying an ordered sequence of discrete symbols can serve as a remarkably dense and durable memory~\cite{watson_molecular_1953,zhirnov_nucleic_2016,church_nextgeneration_2012,goldman_towards_2013,erlich_dna_2017,ceze_molecular_2019,meiser_synthetic_2022,doricchi_emerging_2022,zhang_parallel_2024}. 

In this work, we bring these threads together and show that a non-linear lattice can autonomously write a permanent, topologically protected record of its own soliton collisions. First, we derive closed-form propagation laws for ALVE solitons, namely their velocity [Eq.~(\ref{eqn:soliton_velocity})] and the curved trajectories induced by asymmetric couplings [Eq.~(\ref{eqn:NH_ODE})], which we identify as a non-linear Lotka--Volterra counterpart of the NHSE. Next, we show that collisions between solitons carrying distinct internal components leave permanent, chirally signed imprints on the background field [Eq.~(\ref{eqn:sig_scale_main})], whereas spinless collisions leave none. Finally, much as the base sequence of DNA stores information as an ordered, directional string of discrete symbols along a one-dimensional strand, the ordered sequence of signed imprints along the lattice constitutes a braid word that encodes the complete crossing history of the soliton strands. This braid word is classified by knot invariants such as the Alexander polynomial, and can be read out from a single late-time snapshot of the lattice without reconstructing any intermediate dynamics.

\section{Overview of our paradigm}\label{sec:overview}
\begin{figure}[h]
    \includegraphics[width=\linewidth]{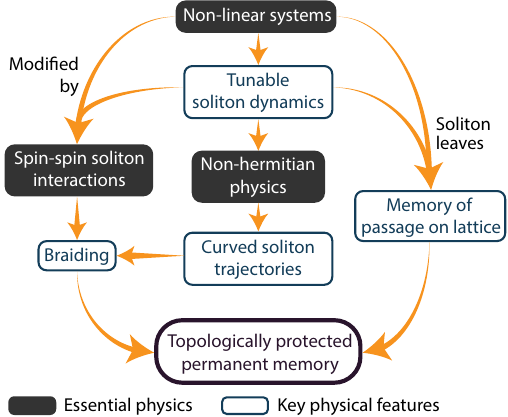}
    \caption{\textbf{A new paradigm to realize topologically protected memory.} Three physical ingredients (dark boxes) combine to produce the key physical features (light boxes). A non-linear lattice hosts solitons (Sec.~\ref{sec:governing}). A collision between solitons leaves a signature on the lattice that does not age, which acts as the memory substrate (Sec.~\ref{subsec:signals}). Two modifications make this memory operable. Non-Hermitian couplings curve the soliton trajectories in a controlled manner (Sec.~\ref{subsection:non_herm}), and internal degrees of freedom allow several soliton strands to interact and to record their crossings in the manner of braiding anyons (Secs.~\ref{subsec:internal} and \ref{sec:Topo_memory}). Together these ingredients minimally constitute what is required to complete the paradigm.
    \label{fig:1}}
\end{figure}

The realization of topologically protected permanent memory requires three physical ingredients, summarized in Fig.~\ref{fig:1}, namely a non-linear lattice that hosts solitons, non-Hermitian couplings that curve their trajectories, and internal degrees of freedom that distinguish distinct soliton strands, which can then interact.

The starting point is a non-linear system defined on a discrete lattice. Non-linearity is essential because it permits the existence of soliton-like solutions, i.e., localized, shape-preserving excitations that propagate through the lattice without dispersing~\cite{drazin_solitons_2002,toda_theory_1989}. These solitons are tunable in the sense that their velocity depends monotonically on their amplitude [Eq.~(\ref{eqn:soliton_velocity})], which will later allow us to control their trajectories. In this work, we use the ALVE as a concrete platform (Sec.~\ref{sec:governing}), which is a generalized predator--prey model~\cite{lotka_analytical_1920,volterra_fluctuations_1926} in which a soliton describes a population shock propagating through a food chain [Fig.~\ref{fig:2}(a,b)]. Note, however, that this paradigm extends to any discrete non-linear system that hosts soliton-like solutions on a lattice.

Two independent features of soliton dynamics are then exploited. The first is a \emph{passive} property of the lattice itself: When solitons carrying distinct internal components collide, they leave a permanent, signed imprint on the background field at the collision site [Sec.~\ref{subsec:internal}]. In the regime where the soliton amplitude $A$ greatly exceeds the background $\varepsilon$, this imprint turns out not to age, and persists till arbitrarily late times (Sec.~\ref{subsec:signals}). The lattice therefore functions as a recording substrate, and the collection of imprints forms a static, readable record of the full dynamical history. This is in direct analogy with a strand of DNA, in that the dynamics transcribes an ordered sequence of discrete symbols onto the lattice, and the sequence can later be read base by base~\cite{church_nextgeneration_2012,goldman_towards_2013}.

The second feature concerns the \emph{active} control of soliton trajectories, which requires two modifications to rudimentary non-linear dynamics. First, we introduce non-Hermiticity. In a conservative lattice, the amplitude and hence the velocity of a soliton is constant, i.e., its worldline is a straight line [Fig.~\ref{fig:2}(b)], such that two solitons that collide and separate will never meet again. Non-Hermiticity, parametrized by the asymmetric coupling vector $\va{a}$, causes the soliton amplitude to grow or decay exponentially along its path [Eq.~(\ref{eqn:NHSE_main}), Fig.~\ref{fig:2}(g)] through an accumulation mechanism analogous to the non-Hermitian skin effect~\cite{yao_edge_2018,lee_anatomy_2019}, which we term the non-linear Lotka--Volterra skin effect (Sec.~\ref{subsection:non_herm}). This makes the velocity position-dependent and \emph{curves} the soliton trajectory [Eq.~(\ref{eqn:NH_ODE})], opening the possibility of repeated encounters between solitons. The modification is made at the level of the global coupling parameters (rather than local initial conditions), so that the derived results hold generically.

Second, we introduce internal degrees of freedom on each lattice site, promoting the scalar population $\psi_n$ to a multi-component population vector $\bm{\psi}_n$ [Sec.~\ref{subsec:nH-ALVE}, Fig.~\ref{fig:2}(c)]. For bookkeeping we label the $q$ components by a spin-$|S|$ index with $q=2|S|+1$. This choice is structural, since the standard spin matrices couple only adjacent components, exactly as the generators of the braid group act only on adjacent strands. Each component hosts its own soliton, so the system now contains multiple strands whose worldlines can interweave. When two solitons collide, their components cannot mix except through the coupling $\va{d}\cdot\hat{\va{S}}$. This mixing generically breaks the symmetry of the scattering event and deposits a signed imprint whose sign records which of the two solitons carried the larger amplitude, and hence travelled faster, at the collision [Eq.~(\ref{eqn:sig_scale_main})]. We show that each collision can thereby be assigned an over- or under-crossing, in close analogy with the braiding of anyon worldlines in topological quantum computation~\cite{kitaev_faulttolerant_2003,nayak_nonabelian_2008}, and that the ordered sequence of imprints forms a braid word (Sec.~\ref{sec:Topo_memory}). Because this braid word is a topological object, invariant under continuous deformations that preserve the crossing sequence, the resulting memory is topologically protected. It can be classified by knot invariants such as the Alexander polynomial, and read out from a single late-time snapshot of the background field without reconstructing any intermediate dynamics (Fig.~\ref{fig:5}).

Together, these ingredients culminate in a new paradigm for topologically protected memory. Sections~\ref{sec:governing} and \ref{sec:ingredients} develop the quantitative description of each ingredient, Sec.~\ref{sec:Topo_memory} assembles them into the memory protocol and demonstrates it, and possible experimental platforms are discussed in Methods~\ref{subsec:M-platforms}.

\section{Qualitative Introduction: Governing equation for soliton dynamics}\label{sec:governing}

\subsection{Single-component lattice}\label{subsec:scalar}

Our solitonic DNA is realized within the framework of a generalized predator--prey model, known as the asymmetric Lotka--Volterra equation (ALVE)~\cite{lotka_analytical_1920,volterra_fluctuations_1926,goelVolterraOtherNonlinear1971,murray_mathematical_2004}. Consider a chain of $N$ sites, where site $n$ represents a generation in a food chain and $\psi_n(t)>0$ its population [Fig.~\ref{fig:2}(a)]. Each generation is fed by its predecessor and depleted by its successor. In the nearest-neighbour, single-component case, the equation of motion reads
\begin{equation} \label{eqn:ALVE_scalar}
    \dot{\psi}_n = \psi_n\bigl[r\,\psi_{n-1} - (r-a)\,\psi_{n+1}\bigr]
\end{equation}
where $r>0$ is the coupling constant that sets the overall dynamical timescale and $a$ quantifies the asymmetry between feeding and depletion, with the relative minus sign reflecting the predator--prey structure. For $a=0$, generation $n$ gains from its predecessor at the same rate at which it is depleted by its successor, and the dynamics is conservative. We refer to this case as the Hermitian limit, in analogy with the reciprocal couplings of a Hermitian tight-binding model, although Eq.~(\ref{eqn:ALVE_scalar}) remains non-linear in $\psi$. For $a\neq0$, each generation is depleted by its successor more slowly (or more quickly) than it is fed. This is the population-dynamics counterpart of the asymmetric hopping of non-Hermitian lattice models~\cite{hatano_localization_1996} [Fig.~\ref{fig:2}(f)].

Equation~(\ref{eqn:ALVE_scalar}) supports a soliton, which represents how a bumper harvest (or a famine) propagates through the food chain. Consider a large population introduced into one generation on top of a small uniform background, as in Fig.~\ref{fig:2}(b). The abundance of food lets the next generation grow sharply while the first is depleted, and the `surplus' is handed from generation to generation as a localized pulse that retains its shape. Two properties of Eq.~(\ref{eqn:ALVE_scalar}) underlie this behaviour. The prefactor $\psi_n$ ensures that an unoccupied site ($\psi_n=0$) remains empty for all time, so that a small background population $\varepsilon>0$ is a physical necessity for propagation. In the Hermitian limit, the dynamics conserves the so-called first Manakov integral $\sum_n\ln\psi_n$~\cite{manakov_complete_1975}, which guarantees that the background is restored after a soliton has passed [Methods~\ref{subsec:M-model}]. A soliton by itself thus leaves no trace, and as we shall show, the background is marked only when solitons carrying distinct internal components collide.

\subsection{Multi-component extension: the nH-ALVE}\label{subsec:nH-ALVE}

To realize curved soliton trajectories that can braid, we need internal degrees of freedom in addition to the asymmetry $a$. Each site $n$ now carries a population vector $\bm{\psi}_n=(\psi_{n,1},\ldots,\psi_{n,q})^T$ with $q$ components, representing co-existing species within one generation, such as a host and its parasite [Fig.~\ref{fig:2}(c)]. The single-component couplings $r$ and $r-a$ of Eq.~(\ref{eqn:ALVE_scalar}) are promoted to $q\times q$ matrices, $r\,\va{d}\cdot\hat{\va{S}}$ for feeding and $r\,(\va{d}-\va{a})\cdot\hat{\va{S}}$ for depletion. The system then evolves according to the non-Hermitian ALVE (nH-ALVE)
\begin{equation} \label{eqn:ALVE}
    \dot{\psi}_{n,\alpha}=r\,\psi_{n,\alpha}\sum_{\beta}\Bigl[(\va{d}\cdot\hat{\va{S}})_{\alpha\beta}\,\psi_{n-1,\beta}-\bigl((\va{d}-\va{a})\cdot\hat{\va{S}}\bigr)_{\alpha\beta}\,\psi_{n+1,\beta}\Bigr]
\end{equation}
which preserves the multiplicative non-linearity of Eq.~(\ref{eqn:ALVE_scalar}) component by component. Here $\hat{\va{S}}=(\hat{S}_x,\hat{S}_y,\hat{S}_z)^T$ is the vector of $q\times q$ spin matrices in the standard angular-momentum representation of spin $|S|$, with $q=2|S|+1$, and $\va{d}$ and $\va{a}$ are real three-component vectors.

While the spin label is merely a bookkeeping device, not to be confused with a physical angular momentum, the angular-momentum representation is convenient for two structural reasons. First, $\hat{S}_z$ is diagonal with distinct entries, so that solitons in different components propagate at different velocities and in different directions (Sec.~\ref{subsec:internal}), allowing repeated interactions. Second, $\hat{S}_x$ is tridiagonal, so that only \emph{adjacent} components exchange population when solitons collide. This is precisely the adjacency structure of the braid-group generators, which act on adjacent strands (Sec.~\ref{sec:Topo_memory}). Any other family of matrices sharing these two properties would serve equally well.

For $|S|=1/2$, $\hat{\va{S}}\equiv\va{\boldsymbol{\sigma}}$ are the Pauli matrices and $\bm{\psi}_n=(\psi_{n,\uparrow},\psi_{n,\downarrow})^T$. Throughout this work we set $d_y=a_y=0$, since $\hat{S}_y$ is imaginary and would render the populations complex, such that $\va{d}=(d_x,0,d_z)^T$ and $\va{a}=(a_x,0,a_z)^T$. The coupling matrices are then
\begin{equation}\label{eqn:coupling_matrix_main}
\begin{split}
\va{d}\cdot\va{\boldsymbol{\sigma}} &= \mqty(d_z & d_x \\ d_x & -d_z)\\
(\va{d}-\va{a})\cdot\va{\boldsymbol{\sigma}} &= \mqty(d_z-a_z & d_x-a_x \\ d_x-a_x & -(d_z-a_z))
\end{split}
\end{equation}
and Eq.~(\ref{eqn:ALVE}) becomes
\begin{align}
\dot{\psi}_{n,\uparrow}=r\,\psi_{n,\uparrow}\bigl[&d_z\psi_{n-1,\uparrow}-(d_z-a_z)\psi_{n+1,\uparrow}\nonumber\\
&+d_x\psi_{n-1,\downarrow}-(d_x-a_x)\psi_{n+1,\downarrow}\bigr]\label{eqn:eom_up_main}\\
\dot{\psi}_{n,\downarrow}=r\,\psi_{n,\downarrow}\bigl[&-d_z\psi_{n-1,\downarrow}+(d_z-a_z)\psi_{n+1,\downarrow}\nonumber\\
&+d_x\psi_{n-1,\uparrow}-(d_x-a_x)\psi_{n+1,\uparrow}\bigr]\label{eqn:eom_down_main}
\end{align}
The diagonal coupling $d_z$ reproduces Eq.~(\ref{eqn:ALVE_scalar}) within each component, with opposite signs for the two components, such that the spin-up population is fed from the left and propagates rightward, while the spin-down population is fed from the right and propagates leftward. The off-diagonal coupling $d_x$ lets each population feed on the other component of the neighbouring generations. Its net effect vanishes while a single soliton propagates, where it produces only a transient excursion of the other component [Fig.~\ref{fig:2}(d,e)], but becomes active when two solitons of different components meet, and is then solely responsible for the recorded imprints (Sec.~\ref{subsec:internal}). The asymmetry $a_z$ plays the role of $a$ in Eq.~(\ref{eqn:ALVE_scalar}), with opposite effect on the two components, i.e., a spin-up soliton gains population along its path while a spin-down soliton loses it (Sec.~\ref{subsection:non_herm}). Finally, $a_x$ makes the exchange between components itself non-reciprocal, which balances the non-Hermitian gain during collisions (Sec.~\ref{subsection:non_herm}). The spin-$1$ and spin-$3/2$ matrices used for the three- and four-strand examples are listed in Eq.~(\ref{eqn:spin_1_matrix}) and Supp.~\ref{app:higher_spin}.

We take $A\gg\varepsilon$, where $A$ denotes the soliton amplitude and $\varepsilon$ the background population, which is required for well-defined solitons (Sec.~\ref{subsection:spinless_soliton_solutions}). We also take $|\va{a}|<|\va{d}|$, which ensures that every depletion coupling in Eq.~(\ref{eqn:ALVE}) retains its sign, such that each generation is still drained by its successor and the propagation mechanism that carries the soliton survives. For $|\va{a}|>|\va{d}|$ a generation would be fed from both sides and its population would grow without bound [Methods~\ref{subsec:M-imprint}].

\section{Key ingredients from solitonic behaviour}\label{sec:ingredients}

\begin{figure*}
    \includegraphics[width=\linewidth]{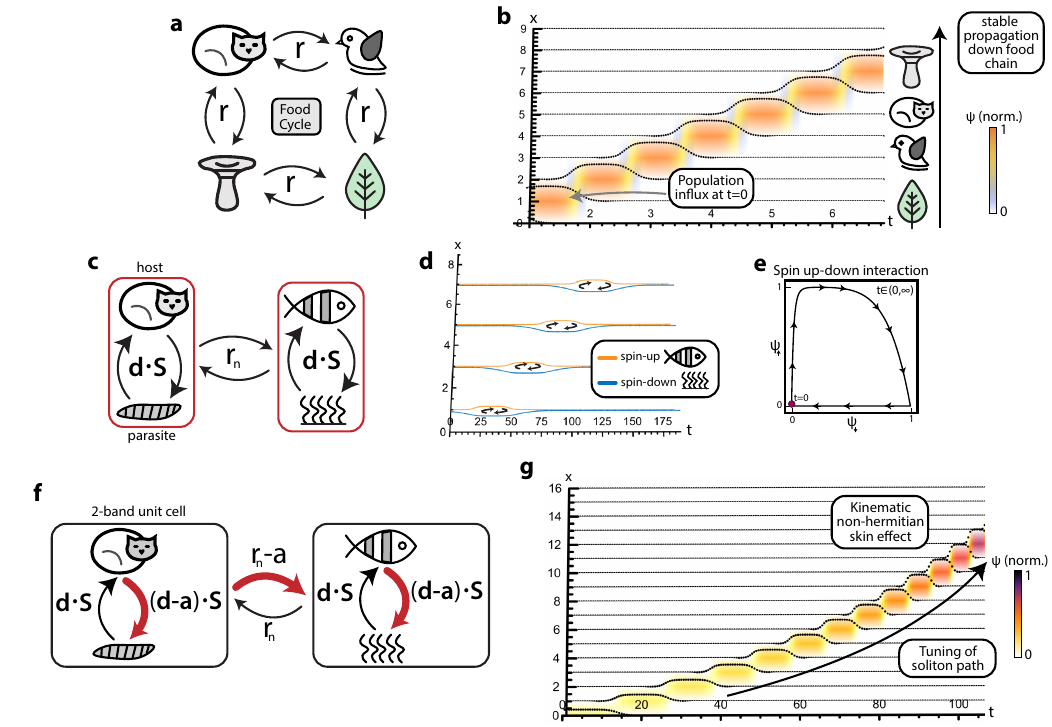}
    \caption{The rows isolate the three ingredients necessary to realize topological memory using solitons. \emph{Non-linear lattice.} \textbf{(a)} Predator--prey cycle of $N=4$ species, one realization of the Lotka--Volterra lattice [Eq.~(\ref{eqn:ALVE_scalar})], where each site is a species and each coupling $r$ describes how neighbouring populations affect each other. \textbf{(b)} Population $\psi_n(t)$ (colour, normalized) after a surplus is introduced into one species at $t=0$ on a small uniform background, revealing a soliton handed down the food chain at the constant velocity of Eq.~(\ref{eqn:soliton_velocity}). \emph{Internal degrees of freedom.} \textbf{(c)} Host--parasite pairs give each generation two co-existing populations, $\psi_\uparrow$ and $\psi_\downarrow$, coupled through $\va{d}\cdot\hat{\va{S}}$ with $\hat{\va{S}}\equiv\va{\boldsymbol{\sigma}}$ for $|S|=1/2$ [Eq.~(\ref{eqn:coupling_matrix_main})]. \textbf{(d)} Time traces of $\psi_\uparrow$ (orange) and $\psi_\downarrow$ (blue) at four generations for a spin-up soliton governed by Eq.~(\ref{eqn:ALVE}), which arrives after equal time intervals, hence at the constant velocity of Eq.~(\ref{eqn:component_velocity_main}), while the two populations are exchanged only transiently (arrows). \textbf{(e)} Trajectory of one generation in the $(\psi_\downarrow,\psi_\uparrow)$ plane from $t=0$ to $t\to\infty$, a closed loop indicating that the background is restored. \emph{Non-Hermiticity.} \textbf{(f)} Asymmetric couplings (red arrows), with each generation fed through $\va{d}\cdot\hat{\va{S}}$ but depleted through the weaker $(\va{d}-\va{a})\cdot\hat{\va{S}}$ [Eq.~(\ref{eqn:ALVE})]. \textbf{(g)} $\psi_n(t)$ (colour, normalized) on a single-component chain with constant asymmetry $a$ [Eq.~(\ref{eqn:ALVE_scalar})], revealing a soliton that grows from generation to generation [Eq.~(\ref{eqn:NHSE_main})] and accelerates along a curved worldline [Eq.~(\ref{eqn:NH_ODE})], the non-linear Lotka--Volterra skin effect. Parameters used are $r=1$ throughout, with $\va{d}=(0.2,0,0.2)^T$ and $\va{a}=\vb{0}$ in (d,e).
    \label{fig:2}}
\end{figure*}

Having introduced the qualitative behaviour of ALVE solitons, we now elaborate on the precise mathematical characterization of the three behaviours that the memory scheme relies on, namely the propagation law of a single soliton, the imprint left by the collision of solitons with distinct internal components, and the curvature of trajectories induced by non-Hermiticity. Figure~\ref{fig:2} illustrates the effect of each ingredient. To our knowledge, the quantitative laws derived in this section [Eqs.~(\ref{eqn:soliton_velocity}), (\ref{eqn:sig_scale_main}) and (\ref{eqn:NH_ODE})] have hitherto been unreported.

\subsection{Spinless Hermitian soliton solutions} \label{subsection:spinless_soliton_solutions}

Since the existence of soliton-like solutions is a fundamental property of the ALVE, we shall first investigate the simplest limit, $a=0$ in Eq.~(\ref{eqn:ALVE_scalar}).

\subsubsection{Soliton propagation}

Consider a semi-infinite open chain initialized with a single large excitation on a small uniform background,
\begin{equation}\label{eqn:IC}
\psi_n(0) =
\begin{cases}
A & n = 1\\
\varepsilon & n > 1
\end{cases}
\qquad A \gg \varepsilon > 0
\end{equation}
This is the minimal localized excitation of the chain, i.e., a population shock of size $A$ in a single generation, on top of the small but non-zero population $\varepsilon$. The condition $A\gg\varepsilon$ ensures that the dynamics is dominated by the solitary excitation rather than by the chaotic interactions that arise when neighbouring sites carry comparable populations. The logarithmic ratio $\ln(A/\varepsilon)$ measures this separation of scales and recurs in every result below. As shown in Fig.~\ref{fig:2}(b), the soliton propagates rightward, transferring population from site to site while retaining its shape.

The propagation mechanism is an exactly solvable two-site process [Methods~\ref{subsec:M-propagation}, Supp.~\ref{app:twosite}]. While the excitation is handed from site $n$ to site $n+1$, the two neighbouring sites remain at the background level, and Eq.~(\ref{eqn:ALVE_scalar}) reduces to $\dot{\psi}_n\simeq-r\psi_n\psi_{n+1}$ and $\dot{\psi}_{n+1}\simeq r\psi_n\psi_{n+1}$. The pair thus conserves $\psi_n+\psi_{n+1}=A+\varepsilon$, and the receiving site obeys the logistic equation $\dot{\psi}_{n+1}=r\psi_{n+1}(A+\varepsilon-\psi_{n+1})$. Starting from $\psi_{n+1}(t_n)=\varepsilon$ at the time $t_n$ at which the soliton reaches site $n$, its solution is the logistic expression
\begin{equation}\label{eqn:logistic_main}
\psi_{n+1}(t)=\frac{A+\varepsilon}{1+(A/\varepsilon)\,e^{-r(A+\varepsilon)(t-t_n)}}
\end{equation}
while $\psi_n=A+\varepsilon-\psi_{n+1}$ falls as its mirror image (Fig.~\ref{fig:S1}). The population has been handed over when the two sites are equal, which occurs after the propagation time
\begin{equation}\label{eqn:propagation_main}
\Delta t=\frac{\ln(A/\varepsilon)}{r(A+\varepsilon)}
\end{equation}
The rise itself takes a time of order $1/(rA)$, but the receiving site must first grow from $\varepsilon$ to $A$, which gives rise to the logarithmic factor $\ln(A/\varepsilon)$. Each propagation advances the soliton by one site and repeats identically, so that the soliton velocity is
\begin{equation}\label{eqn:soliton_velocity}
    v=\frac{1}{\Delta t}=\frac{r(A+\varepsilon)}{\ln(A/\varepsilon)}\simeq\frac{rA}{\ln(A/\varepsilon)}
\end{equation}
where the approximation holds for $A\gg\varepsilon$ [Methods~\ref{subsec:M-propagation}, Supp.~\ref{app:velocity}]. Notice that the velocity increases monotonically with $A$, so that higher-amplitude solitons travel faster, which is the essential property enabling soliton--soliton interactions. The background $\varepsilon$ also enters only logarithmically, rendering the velocity robust to moderate variations in $\varepsilon$.

Combining the logistic rise at $t_n$ with the mirror-image fall at $t_n+\Delta t$ gives the temporal profile of the soliton at a single site [Methods~\ref{subsec:M-propagation}],
\begin{equation}\label{eqn:pulse_profile_main}
\psi_n(t) \approx \varepsilon+\frac{A}{\bigl[1+e^{-rA(t - t_n)}\bigr]\bigl[1+e^{rA(t - t_n - \Delta t)}\bigr]}
\end{equation}
The pulse is flat-topped, with a rise of duration $1/(rA)$, a plateau of height $A$ and duration $\Delta t$, and a mirror-image fall. Since $rA\,\Delta t\simeq\ln(A/\varepsilon)\gg1$, the two edges are well separated, such that at any instant essentially a single site carries the excitation, giving the soliton a definite lattice position. In the opposite, continuum limit $\ln(A/\varepsilon)=O(1)$ the two edges merge and the pulse becomes a rounded, $\mathrm{sech}^2$-like profile of the Korteweg--de Vries type~\cite{drazin_solitons_2002,toda_theory_1989}. The memory scheme below operates in the strongly discrete regime $\ln(A/\varepsilon)\gg1$, where the strong localization of the soliton ultimately sharpens the braiding imprints (Sec.~\ref{sec:Topo_memory}).

\subsubsection{Two-soliton collisions}

\begin{figure}[t]
    \includegraphics[width=\linewidth]{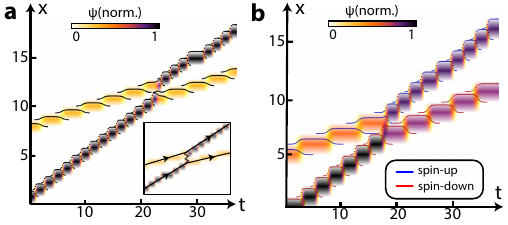}
    \caption{\textbf{Feynman diagrams and worldlines of soliton collisions} \textbf{(a)} Population $\psi_n(t)$ of two \textit{spinless} solitons governed by Eq.~(\ref{eqn:ALVE_scalar}) with $a=0$, in which a fast soliton, $\psi_0(0)=1$, overtakes a slow one, $\psi_7(0)=0.2$. A ``carrier soliton'' (inset, wavy line) mediates the population transfer between the two, as in $t$-channel scattering, revealing a collision that is symmetric under time reversal. This collision is \textit{elastic}, in that the two amplitudes are preserved up to interchange and the background is restored to $\varepsilon$. \textbf{(b)} Two solitons of an $|S|=1/2$ system governed by Eq.~(\ref{eqn:ALVE}) with $\va{d}=(0.2,0,0.2)^T$ and $\va{a}=\vb{0}$, initialized in distinct components as $\bm{\psi}_0(0)=(\varepsilon,1)^T$ (spin-down, red contours) and $\bm{\psi}_5(0)=(0.4,\varepsilon)^T$ (spin-up, blue contours). The spin-flip coupling $d_x$ now transfers population between the components and breaks the time-reversal symmetry of the collision. The collision is then \textit{inelastic}, in that the solitons emerge with modified amplitudes and the background at the collision site retains an imprint, i.e., a permanent, signed deviation from $\varepsilon$ (Sec.~\ref{subsubsec:imprint}). This imprint is too weak for this colour scale and is resolved in Fig.~\ref{fig:4}(b). Parameters used are $r=1$ and $\varepsilon=10^{-5}$, and contours with $\psi<10^{-3}$ are suppressed for clarity.
    \label{fig:3}}
\end{figure}

As we now show, spinless solitons collide elastically and leave no record on the lattice. Consider two solitons of amplitudes $A_1>A_2$ initialized on the same chain, where the faster soliton overtakes the slower one because $v_1>v_2$ [Eq.~(\ref{eqn:soliton_velocity})]. Figure~\ref{fig:3}(a) shows the resulting ``Feynman diagram''. Well before and after the interaction, each soliton propagates along a straight worldline with its shape preserved, as expected of a quasi-particle and consistent with previous observations~\cite{knebelTopologicalPhaseTransition2020a}. Far from simply crossing during the interaction, the two worldlines are bridged by a ``carrier soliton'' [inset of Fig.~\ref{fig:3}(a)] that transfers population from the trailing peak to the leading one, so that the larger amplitude re-emerges ahead of the smaller one, i.e., the interaction is repulsive.

In the Hermitian, spinless limit the collision is exactly elastic, in that the soliton amplitudes are preserved up to interchange and the only lasting effect is a constant spatial shift of each worldline, the familiar phase shift of integrable lattice solitons~\cite{toda_theory_1989,kac_explicitly_1975}. Crucially, the background at the collision site is fully restored to $\varepsilon$ as $t\to\infty$ [Supp.~\ref{subsec:sig-collision}]. A permanent imprint, in the sense used in this work, would be a localized deviation of the late-time background from $\varepsilon$ at the collision site.

\subsection{Internal degrees of freedom}\label{subsec:internal}

To record the crossing history of the solitons, we allow each lattice site to carry $q=2|S|+1$ components, governed by the nH-ALVE [Eq.~(\ref{eqn:ALVE})]. In the population-dynamics interpretation, these represent co-existing species within a generation whose mutual interactions are modelled by $\va{d}\cdot\hat{\va{S}}$ [Fig.~\ref{fig:2}(c)]. As we shall elaborate, each component carries its own soliton strand with its own velocity, and collisions between strands of different components leave a signed imprint.

\subsubsection{Component-resolved propagation}

A soliton prepared in a single component $\alpha$, with all other components at the background level, propagates according to the scalar law of Sec.~\ref{subsection:spinless_soliton_solutions}. This follows from the multiplicative structure of Eq.~(\ref{eqn:ALVE}), whereby a component that starts at $\varepsilon$ can only grow by the exponential of the time-integrated coupling it receives from the soliton, and this coupling, which is proportional to $d_x$, reverses sign as the soliton moves from one neighbour of a site to the other [Eqs.~(\ref{eqn:eom_up_main})--(\ref{eqn:eom_down_main})]. The unoccupied component therefore undergoes a transient excursion and returns to $\varepsilon$ once the soliton has passed, which is the intra-generational dynamics seen in Fig.~\ref{fig:2}(d,e). The soliton itself is governed by the diagonal element $(\va{d}\cdot\hat{\va{S}})_{\alpha\alpha}=d_z m_\alpha$, where $m_\alpha$ is the spin projection of component $\alpha$. Replacing $r\to r\,d_z m_\alpha$ in Eq.~(\ref{eqn:soliton_velocity}) yields
\begin{equation}\label{eqn:component_velocity_main}
v_\alpha = \frac{r\,d_z m_\alpha\,A_\alpha}{\ln(A_\alpha/\varepsilon)}
\end{equation}
where $A_\alpha$ is the amplitude prepared in component $\alpha$ [Methods~\ref{subsec:M-spin}, Supp.~\ref{app:component_velocity}]. For $|S|=1/2$, where $m_\alpha=\pm1$ in the Pauli convention, the spin-up and spin-down strands counter-propagate, and distinct amplitudes produce a velocity mismatch even within the same direction. This decoupling holds while the spin-flip coupling is weaker than the propagation coupling, $d_x\lesssim d_z$, whereas for stronger $d_x$ the transient excursion reaches the soliton amplitude and the components hybridize [Methods~\ref{subsec:M-spin}].

\subsubsection{Collision imprints from spin-flip coupling}\label{subsubsec:imprint}

When solitons of two different components collide, the spin-flip coupling $d_x$ becomes active and leaves a permanent imprint, whose origin we now outline [Methods~\ref{subsec:M-imprint}]. Consider $|S|=1/2$ with $\va{a}=\vb{0}$, a spin-up soliton of amplitude $A_1$ and a spin-down soliton of amplitude $A_2$, as in Fig.~\ref{fig:3}(b). Dividing Eq.~(\ref{eqn:eom_up_main}) by $\psi_{n,\uparrow}$ gives the logarithmic rate of change of the spin-up population at any site $n$,
\begin{equation}\label{eqn:log_rate_main}
\dv{t}\ln\psi_{n,\uparrow}=r d_z\bigl(\psi_{n-1,\uparrow}-\psi_{n+1,\uparrow}\bigr)+r d_x\bigl(\psi_{n-1,\downarrow}-\psi_{n+1,\downarrow}\bigr)
\end{equation}
The first term describes the propagation of the spin-up soliton and the second the spin-flip exchange with the spin-down component.

Integrating over all time gives the net change of $\ln\psi_{n,\uparrow}$ at site $n$, which is governed by the symmetry of the soliton pulse. For an isolated soliton of either component passing through, each neighbour of site $n$ carries the same flat-topped pulse [Eq.~(\ref{eqn:pulse_profile_main})], merely shifted in time by one propagation. The difference $\psi_{n-1}-\psi_{n+1}$ is then an odd function of time about the moment at which the soliton sits on site $n$, so that both integrals vanish and the background is restored without any imprint, as in Fig.~\ref{fig:3}(a). When two solitons of different components overlap at a collision site $n_c$, this symmetry is broken. The spin-flip exchange is active for a time of order $1/(v_1+v_2)$, during which the faster soliton donates more population per unit time than it absorbs, and the approach and separation phases are no longer mirror images whenever $A_1\neq A_2$. The imprint is the net residual that survives this incomplete cancellation, and it vanishes as $d_x\to0$. Its size follows from the scales in Eq.~(\ref{eqn:log_rate_main}), where the spin-flip rate $r d_x A$ acts over the propagation time $\ln(A/\varepsilon)/(r d_z A)$ of a soliton, and only the fraction $(v_1-v_2)/(v_1+v_2)$ of the ingress and egress contributions fails to cancel. Denoting by $\delta\psi_\alpha(n)$ the late-time deviation of component $\alpha$ at site $n$ from the background, the imprint at the collision site scales as [Methods~\ref{subsec:M-imprint}, Supp.~\ref{subsubsec:residual}]
\begin{equation}\label{eqn:sig_scale_main}
\delta\psi_\uparrow(n_c) \sim \varepsilon\,\ln\!\frac{A}{\varepsilon}\;\frac{d_x}{d_z}\;\frac{A_1 - A_2}{A_1 + A_2}
\end{equation}
where $A_1$ and $A_2$ are the amplitudes of the two solitons at the collision and $A$ their typical magnitude. This expression reveals the four factors behind the imprint: the background scale $\varepsilon$, the logarithmic enhancement $\ln(A/\varepsilon)$, the ratio $d_x/d_z$ of spin-flip to propagation coupling, and the kinematic asymmetry $(A_1-A_2)/(A_1+A_2)$.

Two consequences are central to the memory scheme. The \emph{sign} of the imprint is set solely by which soliton carried the larger amplitude, and was hence the faster, which is what allows each collision to be assigned an orientation. When $A_1=A_2$, the collision is symmetric under time reversal and no imprint is generated, and when $d_x=0$ the components decouple entirely. Furthermore, the population deposited in the spin-up channel is drawn from the spin-down channel at the same site, so that the two components acquire imprints of opposite sign, $\delta\psi_\uparrow(n_c)\approx-\delta\psi_\downarrow(n_c)$, and each collision can be read from either channel [Methods~\ref{subsec:M-imprint}].

Note that two solitons of the \emph{same} component do not exchange population through $d_x$ and collide elastically, exactly as the spinless solitons of Fig.~\ref{fig:3}(a), such that only collisions between \emph{different} components are recorded. Moreover, the solitons live on a one-dimensional lattice and physically collide, such that their worldlines cross in the $(n,t)$ plane, as in Fig.~\ref{fig:3}(b). The sign of the imprint is what promotes each such planar crossing to an over- or under-crossing, which is how a braid emerges (Sec.~\ref{sec:Topo_memory}). These signed collision imprints are a new feature of multi-component ALVE dynamics, since neither a single soliton of any component nor a spinless collision leaves anything behind.

\subsection{Non-Hermiticity}\label{subsection:non_herm}

The final key ingredient is non-Hermiticity, which curves the soliton trajectories. In the Hermitian limit ($\va{a}=\vb{0}$), soliton velocities are constant [Eq.~(\ref{eqn:soliton_velocity})], producing straight worldlines as seen in Figs.~\ref{fig:2}(b) and \ref{fig:3}. Two solitons that meet and separate will diverge permanently, precluding the repeated collisions needed for non-trivial braiding.

Non-Hermiticity ($a\neq0$) introduces an asymmetry between feeding and depletion in Eq.~(\ref{eqn:ALVE_scalar}), which is a non-linear analogue of the Hatano--Nelson model~\cite{hatano_localization_1996,hatano_vortex_1997} with asymmetric hopping amplitudes $r$ and $r-a$. In the linear Hatano--Nelson model, the asymmetry accumulates all eigenstates exponentially at one boundary, which is the NHSE~\cite{yao_edge_2018,lee_anatomy_2019,yokomizo_nonbloch_2019,lin_topological_2023}. In the non-linear ALVE, the same asymmetry acts on the propagating soliton instead. Repeating the two-site reduction of Sec.~\ref{subsection:spinless_soliton_solutions} with the asymmetric couplings, the pair population is no longer conserved but grows during each propagation, and the peak amplitude is multiplied by $r/(r-a)\simeq1+a$ at every site [Methods~\ref{subsec:M-NH}]. After the soliton has travelled a distance $x_s$ its amplitude is therefore
\begin{equation}\label{eqn:NHSE_main}
A(x_s) = A\,e^{a\,x_s}
\end{equation}
to leading order in $a$ [Fig.~\ref{fig:S4}(a)]. We refer to this exponential accumulation along the soliton path as the non-linear Lotka--Volterra skin effect, to distinguish it from the linear NHSE. The latter localizes static eigenstates at a boundary, but here the amplification is carried by a propagating non-linear excitation and manifests as a curvature of its worldline [Fig.~\ref{fig:2}(g)].

Because the velocity depends on the amplitude [Eq.~(\ref{eqn:soliton_velocity})], the exponential growth makes the velocity position-dependent, and the worldline curves. Replacing $A\to A e^{a x_s}$ in Eq.~(\ref{eqn:soliton_velocity}) gives the trajectory equation [Methods~\ref{subsec:M-NH}, Supp.~\ref{app:NH_trajectory}]
\begin{equation}\label{eqn:NH_ODE}
    \dv{x_s}{t} = \frac{rA\,e^{a\,x_s}}{\ln(A/\varepsilon)+a\,x_s}
\end{equation}
where $A$ is the amplitude prepared at $t=0$. This equation is separable and admits an implicit solution in terms of the Lambert-$W$ function [Methods~\ref{subsec:M-NH}, Supp.~\ref{app:implicit_solution}], whose limits are transparent. While $a x_s\ll1$, the trajectory is straight, $x_s(t)\simeq rAt/\ln(A/\varepsilon)$, recovering the Hermitian velocity. Beyond a distance of order $1/a$ the velocity grows as $e^{a x_s}$, which is the curvature seen in Fig.~\ref{fig:2}(g), and once $a x_s\gg\ln(A/\varepsilon)$ the soliton accelerates super-exponentially, with velocity $\propto e^{a x_s}/(a x_s)$ [Methods~\ref{subsec:M-NH}]. Since the curvature is set by a global coupling rather than by initial conditions, the trajectories are tunable.

For $|S|>0$, each component experiences its own gain, such that the spin-up and spin-down strands of an $|S|=1/2$ system acquire opposite per-site gains $\pm a_z/d_z$, as read off from Eqs.~(\ref{eqn:eom_up_main})--(\ref{eqn:eom_down_main}) [Methods~\ref{subsec:M-spin}]. The spin-up strand hence accelerates while its counter-propagating spin-down partner decelerates, giving rise to the converging and diverging trajectories that underlie stable braiding [Fig.~\ref{fig:4}(a)].

While the non-Hermitian gain accumulated by an isolated soliton would by itself lead to uncontrolled growth, this growth is counteracted during collisions. During free propagation the spin-up strand gains population and the spin-down strand loses it, so that their amplitudes, and hence their velocities, drift apart. At a collision the spin-flip coupling transfers population from the larger soliton to the smaller one, since the faster soliton donates more population per unit time than it absorbs (Sec.~\ref{subsubsec:imprint}), and the asymmetric component $a_x$ makes this exchange itself non-reciprocal. Each collision therefore partially re-equalizes the two amplitudes, after which the opposite gains re-establish the velocity difference and the strands separate and converge again. This cycle of gain, exchange and loss sustains repeated collisions over long times, provided that $|\va{a}|<|\va{d}|$ so that the depletion couplings retain their sign (Sec.~\ref{subsec:nH-ALVE}). This condition is necessary for the propagation mechanism to survive, and we have verified numerically that it suffices for the parameters of Figs.~\ref{fig:4}--\ref{fig:6} [Methods~\ref{subsec:M-imprint}]. The gain-loss balance, the velocity mismatch from the spin projections, and the curved trajectories from non-Hermiticity constitute the three conditions for stable braiding.

\section{Topological memory}\label{sec:Topo_memory}
\begin{figure}
    \includegraphics[width=\linewidth]{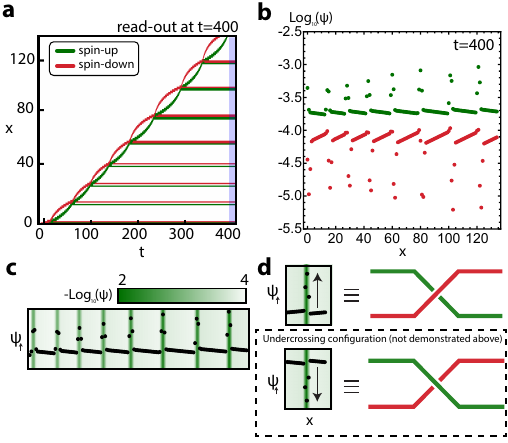}
    \caption{\textbf{Anatomy of soliton collisions leading to braiding signatures.} \textbf{(a)} Worldlines of two braiding solitons (green: spin-up; red: spin-down) of an $|S|=1/2$ system governed by Eq.~(\ref{eqn:ALVE}), which collide eight times before the read-out at $t=400$ (shaded), each collision leaving an imprint that persists at the collision site (horizontal lines). \textbf{(b)} Site populations $\psi_\uparrow(n)$ (green) and $\psi_\downarrow(n)$ (red) at $t=400$ on a logarithmic scale, revealing eight localized imprints at the eight collision sites, whereas the opposite uniform offsets of the two backgrounds are non-Hermitian wake shifts that carry no information (Sec.~\ref{subsec:signals}). \textbf{(c)} The spin-up data of (b) as a colour map of $-\log_{10}\psi_\uparrow$ with the site values superposed (black dots), whose abrupt changes of colour locate the collision sites and provide the input to the digitized read-out of Eq.~(\ref{eqn:digitized_memory}). \textbf{(d)} The sign of each imprint represents a braid crossing, with $\psi_\uparrow$ above its background read as an under-crossing and below it as an over-crossing. All eight imprints here share the same sign and hence the same orientation, the opposite orientation requiring the reverse amplitude ordering at the collision (bottom), which was not realized with these sets of parameters --- which are $r=1$, $\va{d}=(0.2,0,0.15)^T$, $\va{a}=(0.12,0,0.1)^T$, initial amplitude $A=1$ and $\varepsilon=10^{-4}$.
    \label{fig:4}}
\end{figure}
We now assemble the three ingredients into a memory scheme. Solitons of different components, prepared on the same lattice, repeatedly collide because non-Hermiticity bends their worldlines [Fig.~\ref{fig:4}(a)]. Each collision leaves a persistent, localized displacement of the background population at the collision site, whose sign records which strand was faster [Sec.~\ref{subsubsec:imprint}, Fig.~\ref{fig:4}(b)]. Because the solitons live on a one-dimensional lattice, their worldlines are planar curves in the $(n,t)$ plane that merely cross one another. The signed imprint, however, promotes each planar crossing to an over- or under-crossing, exactly as in a braid diagram [Fig.~\ref{fig:4}(d)]. The ordered sequence of signed imprints along the lattice is therefore a braid word, i.e., an abstract topological object that is insensitive to continuous deformations of the dynamics preserving the crossing order and is stored permanently in the lattice. In this section we establish, in turn, that the imprints are permanent (Sec.~\ref{subsec:signals}), how the crossing sequence is read from a single snapshot (Sec.~\ref{subsec:readout}), and how the resulting braid word is classified by a knot invariant (Sec.~\ref{subsec:braids}).

\subsection{Memory imprints on the soliton-disturbed background}\label{subsec:signals}

The memory is read from the late-time deviation of the background population from its initial uniform value. We first establish what the background looks like away from collisions, then why the collision imprints persist.

Away from collision sites, the background is featureless. In the Hermitian limit, a single soliton traversing a uniform background leaves the value $\varepsilon$ unchanged up to corrections of order $\varepsilon/A$, as guaranteed by the conservation of $\sum_n\ln\psi_n$ [Sec.~\ref{sec:governing}, Methods~\ref{subsec:M-model}]. In the non-Hermitian case, the wake instead acquires a uniform offset $\varepsilon\to\varepsilon\,e^{\pm a[\ln(A/\varepsilon)-1]}$, enhanced for a strand that gains amplitude and suppressed for one that loses it, with the sign fixed by the sign of that strand's gain and hence by $\va{a}$ [Supp.~\ref{subsec:sig-single}]. This offset is visible in Fig.~\ref{fig:4}(b) as the opposite displacements of the green and red backgrounds from $\varepsilon$. It is nevertheless spatially featureless, since it shifts every traversed site by the same factor, and is therefore invisible to the differential read-out defined below. The mechanism is thus not specific to the ALVE: Any lattice model possessing (i) a background-restoring conservation law and (ii) an internal coupling activated only during collisions will exhibit the same class of memory.

At collision sites, the signed imprint of Eq.~(\ref{eqn:sig_scale_main}) is deposited. In Fig.~\ref{fig:4}(b) the eight imprints appear as localized spikes of $\psi_\uparrow$ above, and of $\psi_\downarrow$ below, the respective backgrounds, at the eight collision sites of Fig.~\ref{fig:4}(a). Their spatial order is the temporal order of the collisions, since the pair of strands advances steadily along the lattice.

The imprint persists because the background evolves, or ``ages'', on a vastly slower timescale than the solitons. After the solitons have left, every site is still governed by Eq.~(\ref{eqn:ALVE}), so the written deviations continue to evolve. Linearizing Eq.~(\ref{eqn:ALVE_scalar}) about the background, $\psi_n=\varepsilon+\delta\psi_n$, gives $\delta\dot{\psi}_n=r\varepsilon(\delta\psi_{n-1}-\delta\psi_{n+1})$, such that the imprints are transported dispersively at a speed of at most $2r\varepsilon$ and do not grow at linear order, while non-linear corrections are suppressed by a further factor $\delta\psi/\varepsilon$ [Methods~\ref{subsec:M-ageing}]. Comparing with the soliton velocity [Eq.~(\ref{eqn:soliton_velocity})] gives the timescale separation
\begin{equation}\label{eqn:ageing_ratio_main}
\frac{T_\mathrm{age}}{T_\mathrm{sol}} \sim \frac{A}{\varepsilon}
\end{equation}
For the representative parameters $A=5$, $\varepsilon=10^{-8}$ used in the simulations of Fig.~\ref{fig:5}, this ratio exceeds $10^7$, confirming that the memory is effectively permanent over all relevant dynamical timescales.

\subsection{Read out}\label{subsec:readout}

\begin{figure*}
    \includegraphics[width=\linewidth]{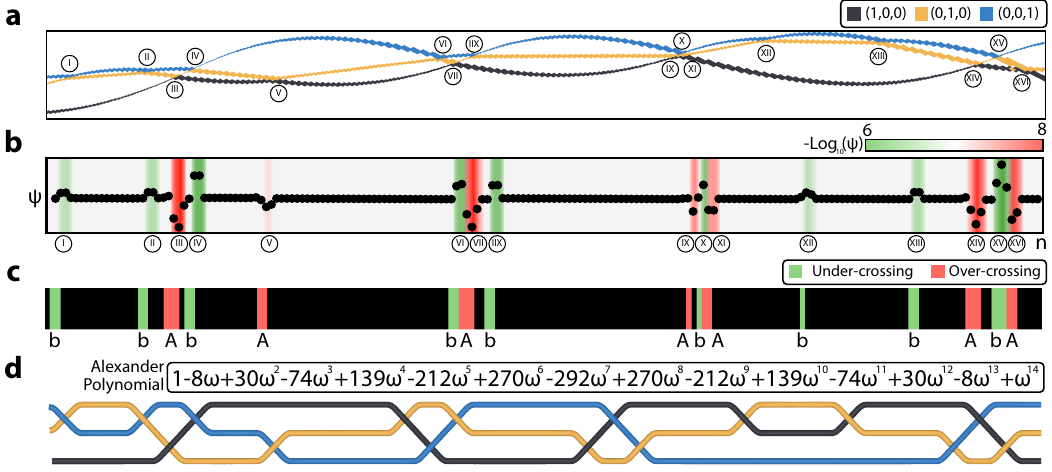}
    \caption{\textbf{(a)} Worldlines of three solitons of an $|S|=1$ system governed by Eq.~(\ref{eqn:ALVE}), in the components $(1,0,0)$ (black), $(0,1,0)$ (yellow) and $(0,0,1)$ (blue), whose repeated collisions (circled numerals) progressively braid the strands. \textbf{(b)} Late-time values of the $(0,1,0)$ component across the lattice (black dots), which takes part in every collision and hence records all sixteen crossings as deviations from its background (green and red bands), in exactly the order of the collisions in (a). \textbf{(c)} Binarized imprints [Eq.~(\ref{eqn:digitized_memory})] with threshold $\eta=0.5\times10^{-7}$, a positive deviation being read as an under-crossing (green, lower-case letter) and a negative one as an over-crossing (red, upper-case letter), where $A/a$ and $B/b$ denote crossings of strands 2--3 and 1--2. \textbf{(d)} Braid diagram reconstructed from (c), which retains only the order and type of the crossings. The braid word ``bbAbAbAbAbAbbAbA'' has the Alexander polynomial shown above the diagram [Eq.~(\ref{eqn:alex_example})], and the stored information is protected up to isotopy. Parameters used are $\va{d}=(0.22,0,0.2)^T$, $\va{a}=(0.07,0,0.06)^T$, $r=1$, $\varepsilon=10^{-8}$ and $N=251$ sites, with the solitons initialized as $\bm{\psi}_0=(7A,\varepsilon,\varepsilon)^T$, $\bm{\psi}_{10}=(\varepsilon,5A,\varepsilon)^T$ and $\bm{\psi}_{20}=(\varepsilon,\varepsilon,A)^T$ for $A=5$ [Supp.~\ref{subsubsec:spin1}].
    \label{fig:5}}
\end{figure*}

The read-out extracts the braiding history from a single late-time snapshot of the background. At a read-out time $t_\mathrm{read}$ after all collisions have concluded, we define the residual background deviation at each site $n$ and component $\alpha$,
\begin{equation}\label{eqn:readout_deviation}
\delta\psi_\alpha(n) \equiv \psi_\alpha(n, t_\mathrm{read}) - \varepsilon_\alpha
\end{equation}
where $\varepsilon_\alpha$ is the background of component $\alpha$ in the absence of collisions, including its uniform wake offset. A site carries a resolvable memory imprint whenever $|\delta\psi_\alpha(n)|>\eta_\alpha$, where $\eta_\alpha$ is a detection threshold chosen well above the residual scatter of the background and below the imprint scale of Eq.~(\ref{eqn:sig_scale_main}), and in Fig.~\ref{fig:5} we use $\eta=0.5\times10^{-7}$ with $\varepsilon=10^{-8}$. This motivates the digitized memory variable
\begin{equation}\label{eqn:digitized_memory}
m_\alpha(n) = \begin{cases}
+1, & \delta\psi_\alpha(n) > \eta_\alpha \\
-1, & \delta\psi_\alpha(n) < -\eta_\alpha \\
0, & |\delta\psi_\alpha(n)| \leq \eta_\alpha
\end{cases}
\end{equation}
In practice $\varepsilon_\alpha$ need not be known a priori, since it is estimated from the local neighbourhood of each site, which renders the read-out insensitive to the uniform wake offsets while retaining full sensitivity to the localized imprints [Methods~\ref{subsec:M-readout}].

The crossing orientation is then assigned by convention from a chosen reference component. For $|S|=1/2$ we select the spin-up component as the reference, such that $m_\uparrow(n)=+1$ is read as an under-crossing and $m_\uparrow(n)=-1$ as an over-crossing, a choice that is conventional but must be used self-consistently. Since the conjugate component acquires the opposite-sign deviation (Sec.~\ref{subsubsec:imprint}), the spin-down component carries the reversed assignment, and the same crossing can be read equivalently from either channel.

Figure~\ref{fig:4} demonstrates this protocol for the $|S|=1/2$ system. The worldlines in Fig.~\ref{fig:4}(a) show eight collision events, and the late-time background in Fig.~\ref{fig:4}(b) reveals eight corresponding imprints whose spatial ordering exactly matches the collision sequence, e.g., the fifth collision is marked near $n=60$. The colour map of Fig.~\ref{fig:4}(c) shows the same data as abrupt changes of colour, each of which is a site with $m_\uparrow(n)\neq0$. Every imprint has a definite sign, which encodes the crossing orientation of the corresponding strand exchange [Fig.~\ref{fig:4}(d) top]. In this example all eight imprints have the same sign, so that all eight crossings have the same orientation. Opposite orientations arise when the amplitude ordering of the colliding strands alternates between collisions [Fig.~\ref{fig:4}(d) bottom].

\subsection{Braid words and topological invariants}\label{subsec:braids}
A braid on $q$ strands is a record of how the strands cross as one moves along it. Formally, the braid group $B_q$ is generated by $q-1$ elementary crossings $\sigma_1,\ldots,\sigma_{q-1}$, where $\sigma_i$ exchanges the adjacent strands $i$ and $i+1$ with strand $i$ passing under strand $i+1$, and $\sigma_i^{-1}$ is the opposite (over) crossing~\cite{artin_theory_1947,birman_braids_1974,kassel_braid_2008}. A braid word is an ordered product of generators, such as $\sigma_1\sigma_2^{-1}\sigma_1$. Two words represent the same braid if they are related by the braid relations $\sigma_i\sigma_{i+1}\sigma_i=\sigma_{i+1}\sigma_i\sigma_{i+1}$ and $\sigma_i\sigma_j=\sigma_j\sigma_i$ for $|i-j|\geq2$. The group is non-Abelian, $\sigma_1\sigma_2\neq\sigma_2\sigma_1$, so the order of crossings matters. Joining the ends of the strands closes the braid into a knot or link, whose invariants, such as the Alexander polynomial $\Delta_K(\omega)$~\cite{alexander_topological_1928,atiyahGeometryPhysicsKnots1993,kauffman_knots_2001}, are insensitive to continuous deformations of the strands.

Our lattice record maps directly onto this structure, with the $q$ components of a spin-$|S|$ system being the $q$ strands. Since $\hat{S}_x$ couples only adjacent components (Sec.~\ref{subsec:nH-ALVE}), every collision involves an adjacent pair $(i,i+1)$ and is therefore an elementary crossing $\sigma_i^{\pm1}$, with the exponent fixed by the sign of the imprint (Sec.~\ref{subsec:readout}). Reading the imprints from left to right across the lattice yields the braid word. The memory is topological in the precise sense that the braid word, and any invariant computed from it, depends only on the sequence of signs and adjacent pairs. It is therefore unchanged by any perturbation of the stored record that preserves the signs and the ordering of the imprints, and by any perturbation of the writing dynamics that preserves the order and type of the crossings. Lotka--Volterra systems can be chaotic~\cite{kozlovChaosLotkaVolterra2013}, and sufficiently strong perturbations of the dynamics will eventually alter the crossing sequence. The protection therefore concerns the record, which remains exactly readable as a discrete word, rather than the continuous trajectories that wrote it. To characterize the braid we use the Alexander polynomial.


\subsubsection{Three-strand braid: $|S|=1$ example}

We now demonstrate the complete construction for three strands. Consider the set-up in Fig.~\ref{fig:5}, where an $|S|=1$ system with components $(1,0,0)$, $(0,1,0)$ and $(0,0,1)$ is evolved according to Eq.~(\ref{eqn:ALVE}) with the spin-1 matrices
\begin{equation} \label{eqn:spin_1_matrix}
\begin{split}
        &\hat{S}_x=\frac{1}{\sqrt{2}}\mqty(
    0 & 1 & 0 \\
    1 & 0 & 1 \\
    0 & 1 & 0 \\) \hspace{13pt}
        \hat{S}_y=\frac{i}{\sqrt{2}}\mqty(
    0 & -1 & 0 \\
    1 & 0 & -1 \\
    0 & 1 & 0 \\)   \\
            &\hspace{55pt}\hat{S}_z=\mqty(
    1 & 0 & 0 \\
    0 & 0 & 0 \\
    0 & 0 & -1 \\)
\end{split}
\end{equation}
Three solitons with distinct amplitudes are prepared in the three components (parameters in the caption of Fig.~\ref{fig:5}). Figure~\ref{fig:5}(a) shows their worldlines over a lattice of $N=251$ sites, where the strands repeatedly cross, each crossing being a collision of two adjacent components.

To read out the braid word, we examine the late-time background of the $(0,1,0)$ component [Fig.~\ref{fig:5}(b)]. Since $\hat{S}_x$ couples $(1,0,0)$ only to $(0,1,0)$, and $(0,1,0)$ only to $(0,0,1)$, the middle component participates in both types of crossing, $\sigma_1$ between strands 1--2 and $\sigma_2$ between strands 2--3, and therefore captures the full braid information through a single read-out channel. The average background value of this component is computed, and interactions are marked by the sites where it deviates above or below this value (green and red bands in Fig.~\ref{fig:5}(b)). Binarizing the imprints with Eq.~(\ref{eqn:digitized_memory}) [Fig.~\ref{fig:5}(c)], we assign an under-crossing (lowercase letter) to positive deviations and an over-crossing (uppercase letter) to negative deviations. We use $A/a$ for crossings involving strands 2--3 and $B/b$ for crossings involving strands 1--2. The identity of the colliding pair follows from the strand ordering at each crossing, and Supp.~\ref{app:D-braid} gives the general decoding from several read-out channels.

Reading from left to right across the binarized lattice, the ordering and type of crossings in Fig.~\ref{fig:5}(c) exactly matches the ordering of interactions in Fig.~\ref{fig:5}(a). The resulting braid word is $\text{bbAbAbAbAbAbbAbA}$, drawn in Fig.~\ref{fig:5}(d). Its Alexander polynomial, computed via the reduced Burau representation [Methods~\ref{subsec:M-readout}, Supp.~\ref{app:burau}] and shown in Fig.~\ref{fig:5}(d), is
\begin{equation}
\Delta_K(\omega) = 1-8\omega+30\omega^2-74\omega^3+\cdots+\omega^{14}
\label{eqn:alex_example}
\end{equation}
That this topological invariant can be reconstructed from the static late-time lattice, without any knowledge of the intermediate dynamics, is the central demonstration of the memory protocol.

\subsubsection{Four-strand braid: $|S|=3/2$ example}
\begin{figure}
    \includegraphics[width=\linewidth]{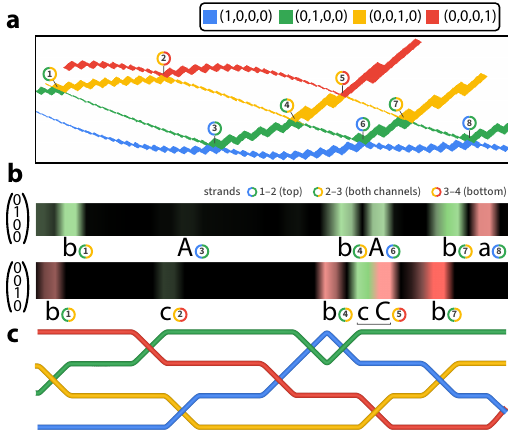}
    \caption{\textbf{Reconstruction of braids from four channels.} \textbf{(a)} Worldlines of four solitons of an $|S|=3/2$ system governed by Eq.~(\ref{eqn:ALVE}) with the spin-$3/2$ matrices of Eq.~(\ref{eqn:spin_3/2_matrix}), one in each component (colours as in the legend), revealing a continual braid whose collisions are numbered (circled numerals, with ring colours giving the colliding strands). \textbf{(b)} Late-time read-out of the $(0,1,0,0)$ (top) and $(0,0,1,0)$ (bottom) components (green and red bands: deviations of opposite sign), each band carrying the numeral of the collision that wrote it, in the same order as in (a) but not at the same horizontal position. Collisions of strands 2--3 mark both channels with opposite signs, whereas those of strands 1--2 and 3--4 mark only the top and only the bottom channel, such that the two channels together identify every crossing. These crossings are labelled $B(b)$, $A(a)$ and $C(c)$, respectively, with the sign convention reversed between the channels (Sec.~\ref{subsec:braids}). The bracket marks two adjacent bands of opposite sign at collision 5, read as two crossings of opposite orientation. \textbf{(c)} Braid diagram of the resulting braid word ``BCaBCcaBA'', which is splittable and hence has $\Delta_K(\omega)=0$.
    \label{fig:6}}
\end{figure}
In Fig.~\ref{fig:6}, we repeat the same procedure with $|S|=3/2$ (four components), using the spin-$3/2$ matrices of Eq.~(\ref{eqn:spin_3/2_matrix}). The braid group $B_4$ is generated by three elementary crossings $\sigma_1$, $\sigma_2$, $\sigma_3$, corresponding to the three adjacent component pairs. Decoding the braid now requires two read-out channels, $(0,1,0,0)$ and $(0,0,1,0)$ [Fig.~\ref{fig:6}(b)], since a single channel can only distinguish crossings that involve its own component. Together, these two channels uniquely identify each of the six possible crossings $\{\sigma_1^{\pm1},\sigma_2^{\pm1},\sigma_3^{\pm1}\}$ [Methods~\ref{subsec:M-readout}, Supp.~\ref{app:D-braid}].

The sign convention between read-out channels must be defined self-consistently. Adopting the convention of Sec.~\ref{subsec:readout} for the $(0,1,0,0)$ channel, self-consistency requires the reversed assignment in the $(0,0,1,0)$ channel, i.e., a crossing recorded as positive in one channel is recorded as negative in the other [Fig.~\ref{fig:6}(b)]. This sign reversal between adjacent read-out channels is a general feature arising from the structure of $\hat{S}_x$, which couples adjacent components with equal matrix elements but transfers population in opposite directions.

In this particular pedagogical example [Fig.~\ref{fig:6}(c)], the resulting braid is \emph{splittable}, with $\Delta_K(\omega) = 0$. Splittable braids correspond to dynamical histories in which the soliton strands partition into subgroups that are not mutually linked. The vanishing of $\Delta_K(\omega)$ hence serves as a diagnostic, indicating that the chosen parameters have not generated bona fide non-Abelian braiding across all strands. From the perspective of memory design, such configurations represent degenerate cases to be avoided when maximal topological protection is desired. Conversely, the detection of $\Delta_K(\omega) = 0$ provides a self-consistency check without requiring reconstruction of the braid word.

\section{Conclusion}\label{sec:conclusion}

We have shown that a non-linear lattice governed by the asymmetric Lotka--Volterra equation can autonomously write a topological record of its own soliton dynamics, a paradigm underpinned by three results. The soliton velocity and single-site profile of the ALVE follow from an exactly solvable two-site propagation [Eqs.~(\ref{eqn:soliton_velocity}) and (\ref{eqn:pulse_profile_main})], and asymmetric couplings amplify the soliton along its path, bending its worldline according to a closed-form trajectory equation [Eqs.~(\ref{eqn:NHSE_main}) and (\ref{eqn:NH_ODE})]. This non-linear Lotka--Volterra skin effect is the dynamical counterpart of the NHSE. Collisions between solitons carrying distinct internal components deposit permanent, signed imprints on the background [Eq.~(\ref{eqn:sig_scale_main})], which age orders of magnitude more slowly than they are written [Eq.~(\ref{eqn:ageing_ratio_main})], whereas spinless collisions leave none. The ordered sequence of signed imprints is a braid word, classified by the Alexander polynomial and reconstructable from a single late-time snapshot of the lattice (Figs.~\ref{fig:4}--\ref{fig:6}).

The paradigm admits several natural extensions. The universality of braid design, namely whether an arbitrary target braid word is reachable by a suitable choice of couplings and initial conditions, remains an open question [Supp.~\ref{app:braiding_conditions}]. Invariants finer than the Alexander polynomial, such as the Jones polynomial~\cite{jones_polynomial_1985,witten_quantum_1989,atiyahGeometryPhysicsKnots1993}, could distinguish braids that $\Delta_K(\omega)$ cannot, at the cost of a more involved decoding step. More broadly, analogous braiding memory should arise in any discrete non-linear system with three properties, namely amplitude-tunable solitons, a background-restoring conservation law, and asymmetric couplings with internal degrees of freedom. Candidate experimental platforms are discussed in Methods~\ref{subsec:M-platforms}. We anticipate that our so-called \textit{solitonic DNA} will serve as a versatile design principle for encoding in far-from-equilibrium systems, uniting non-linear dynamics with non-Hermiticity and topological protection.

\newpage

\onecolumngrid
\makeatletter
\let\MainSubsectionPrefix\p@subsection
\def\p@subsection{}
\makeatother
\section{Methods}\label{sec:methods}

\subsection{Soliton construction on the Lotka--Volterra lattice}\label{subsec:M-model}

As the simplest archetypal setting, consider the single-component ALVE of Eq.~(\ref{eqn:ALVE_scalar}), $\dot{\psi}_n=\psi_n[r\psi_{n-1}-(r-a)\psi_{n+1}]$, on an open chain of $N$ sites with $\psi_0=\psi_{N+1}=0$. Each population $\psi_n>0$ is fed by its left neighbour at rate $r$ and depleted by its right neighbour at rate $r-a$, where $a$ is in units of $r$ and we set $r=1$ in all simulations. Since the right-hand side is proportional to $\psi_n$ itself, an empty site remains empty, and hence every site must carry a small background population $\varepsilon>0$ for an excitation to propagate at all. In the Hermitian limit $a=0$, the total population $\sum_n\psi_n$ is conserved exactly, since the feeding and depletion terms cancel pairwise. The logarithmic sum $\sum_n\ln\psi_n$, known as the first Manakov integral~\cite{manakov_complete_1975}, is likewise conserved up to the boundary term $r(\psi_1-\psi_N)$, and it is this second conservation law that restores the background behind a soliton [Supp.~\ref{subsec:sig-single}].

A soliton has initial condition set by a single large population on this background, $\psi_{n_0}(0)=A$ and $\psi_{n\neq n_0}(0)=\varepsilon$ with $A\gg\varepsilon$ [Eq.~(\ref{eqn:IC})], as for the solitons of Figs.~\ref{fig:2}--\ref{fig:6}. Provided that the logarithmic ratio $\ln(A/\varepsilon)$ is large, the population $A$ is then handed from site to site as a localized pulse. Specifically, at the middle of its residence on site $n$, the travelling pulse of Eq.~(\ref{eqn:pulse_profile_main}) takes the three-site form
\begin{equation}\label{eqn:M-initial_condition}
\bigl(\psi_{n-1},\,\psi_n,\,\psi_{n+1}\bigr)\simeq\bigl(\sqrt{A\varepsilon},\,A,\,\sqrt{A\varepsilon}\bigr).
\end{equation}

\subsection{Soliton velocity \& population transfer for soliton propagation}\label{subsec:M-propagation}

\begin{figure}[htb]
    \centering
    \includegraphics[width=0.76\linewidth]{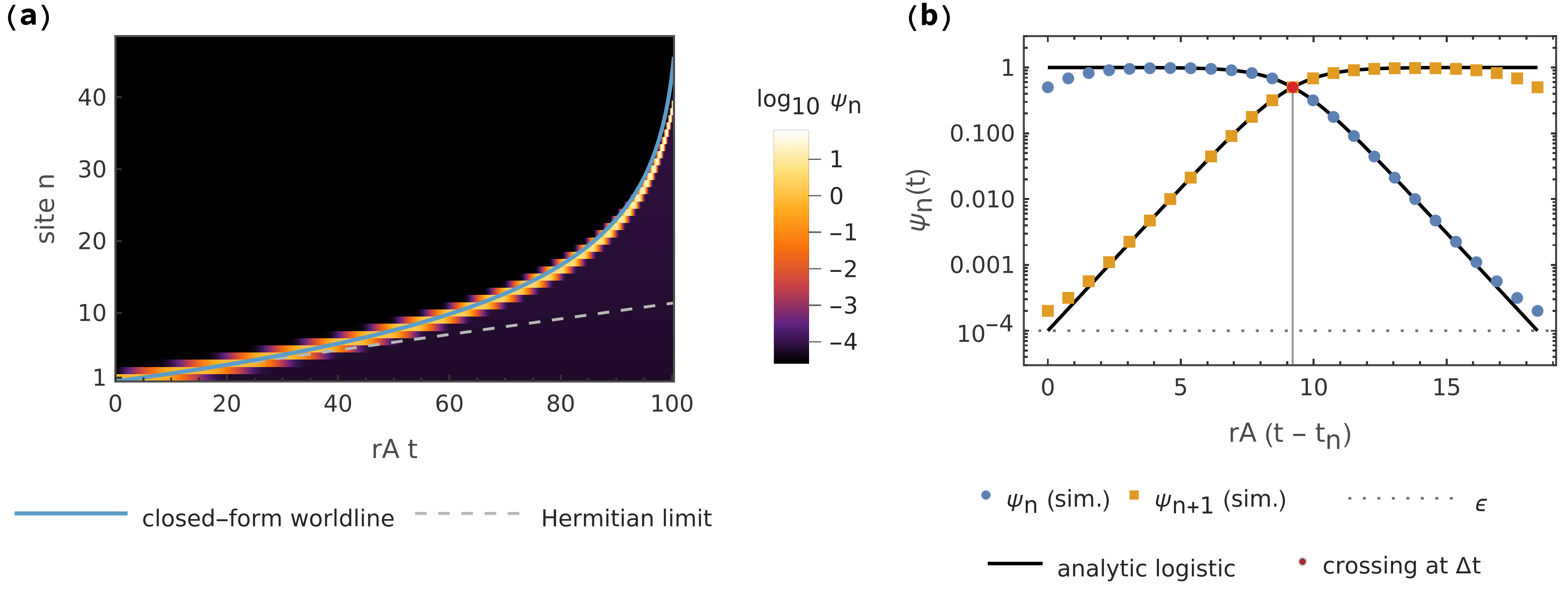}
    \caption{\textbf{Population transfer for soliton propagation} \textbf{(a)} Space-time map of $\log_{10}\psi_n(t)$ for the single-component chain of Eq.~(\ref{eqn:ALVE_scalar}) with $a=0.1$ and the soliton is initially on site 1 ($N=70$, run until the amplitude exceeds $50A$), revealing a soliton (bright ridge) that accelerates as it is amplified. The closed-form worldline of Eq.~(\ref{eqn:M-lambert}), evaluated with the exact per-site gain $\tilde a=-\ln(1-a)$ (solid line), agrees with the simulated propagation times to $1\%$ over the whole run, in contrast to the Hermitian worldline $x_0+v_0t$ with $v_0=rA/\ln(A/\varepsilon)$ (dashed line). \textbf{(b)} A single propagation for $a=0$ from site $n=15$ (circles) to site $n+1=16$ (squares) on a logarithmic scale, in excellent agreement, to $0.24\%$ across four orders of magnitude, with the logistic exchange of Eq.~(\ref{eqn:M-logistic}) (black lines), whose only input is the measured crossing time. The two populations cross (red dot) after the propagation time $\Delta t=\ln(A/\varepsilon)/rA$, and the dotted line marks $\varepsilon$. The velocity and amplitude laws are tested separately in Figs.~\ref{fig:S2} and~\ref{fig:S4}(a). Parameters used are $r=1$, $A=1$ and $\varepsilon=10^{-4}$.
    \label{fig:M1}}
\end{figure}

To uncover how the initially seeded soliton propagates, we examine a single propagation from site $n$ to site $n+1$ in the Hermitian chain. Suppose that at time $t_n$ the soliton peak occupies site $n$, with $\psi_n(t_n)=A$ and $\psi_{n+1}(t_n)=\varepsilon$, while the sites behind and ahead of this pair remain at the background level. To leading order in $\varepsilon/A$, the active pair then obeys $\dot{\psi}_n\simeq-r\psi_n\psi_{n+1}$ and $\dot{\psi}_{n+1}\simeq r\psi_n\psi_{n+1}$, which conserves the pair population $\psi_n+\psi_{n+1}=A+\varepsilon$. The receiving site obeys the logistic equation, $\dot{\psi}_{n+1}=r\psi_{n+1}(A+\varepsilon-\psi_{n+1})$, with the solution
\begin{equation}\label{eqn:M-logistic}
\psi_{n+1}(t)=\frac{A+\varepsilon}{1+(A/\varepsilon)\,e^{-r(A+\varepsilon)(t-t_n)}},\qquad
\psi_n(t)=A+\varepsilon-\psi_{n+1}(t)
\end{equation}
The two populations cross at $(A+\varepsilon)/2$ after the propagation time $\Delta t=\ln(A/\varepsilon)/[r(A+\varepsilon)]$ [Supp.~\ref{app:twosite}].

Physically, the receiving site grows exponentially at rate $rA$ but must climb from $\varepsilon$ to $A$ before the exchange is complete. Since every propagation repeats identically one site further along, the soliton advances at the constant velocity $v=1/\Delta t$ of Eq.~(\ref{eqn:soliton_velocity}), such that larger solitons are faster. By combining the logistic rise at $t_n$ with the mirror-image fall at $t_n+\Delta t$, we obtain the single-site profile of Eq.~(\ref{eqn:pulse_profile_main}), a flat-topped pulse of height $A$, edge width $1/(rA)$ and plateau duration $\Delta t$ [Supp.~\ref{app:logistic}]. Evidently, $rA\,\Delta t=\ln(A/\varepsilon)\gg1$ implies that essentially a single site carries the excitation at any instant, with its two neighbours at $\sqrt{A\varepsilon}$ as in Eq.~(\ref{eqn:M-initial_condition}).

These closed-form laws are in excellent agreement with direct simulation, with the logistic exchange of Eq.~(\ref{eqn:M-logistic}) reproducing a simulated propagation to $0.24\%$ across four orders of magnitude in population [Fig.~\ref{fig:M1}(b)]. The velocity law likewise holds to better than $0.5\%$ for $\varepsilon/A<10^{-2}$, and deviates by $5\%$ only at $\varepsilon/A\approx0.05$, where the excitation is no longer confined to one site (Fig.~\ref{fig:S2}).

\subsection{Curved worldlines from asymmetric couplings}\label{subsec:M-NH}

Non-Hermiticity enters the propagation through the asymmetry $a$, for which the pair equations become $\dot{\psi}_n\simeq-(r-a)\psi_n\psi_{n+1}$ and $\dot{\psi}_{n+1}\simeq r\psi_n\psi_{n+1}$. Since $\mathrm{d}(\psi_n+\psi_{n+1})/\mathrm{d}t=a\psi_n\psi_{n+1}\geq0$, the pair population is then no longer conserved but grows during the exchange. Dividing the two equations gives $\mathrm{d}\psi_{n+1}/\mathrm{d}\psi_n=-r/(r-a)$, such that each propagation multiplies the peak amplitude by $r/(r-a)=(1-a)^{-1}$. After $x_s$ sites the amplitude is therefore $A(1-a)^{-x_s}\simeq Ae^{ax_s}$, which is the non-linear Lotka--Volterra skin effect of Eq.~(\ref{eqn:NHSE_main}) [Supp.~\ref{app:NHSE_origin}, Fig.~\ref{fig:S4}(a)]. Underlying this accumulation is the same asymmetry that localizes all eigenstates of the linear Hatano--Nelson model at a boundary, yet its effect here to amplify the speed of a propagating soliton along its path.

Since the propagation time depends on the local amplitude, substituting $A\to Ae^{ax_s}$ in Eq.~(\ref{eqn:soliton_velocity}) promotes the constant velocity to the ordinary differential equation (ODE) of Eq.~(\ref{eqn:NH_ODE}), $\mathrm{d}x_s/\mathrm{d}t=rAe^{ax_s}/[\ln(A/\varepsilon)+ax_s]$, where $x_s(t)$ is the position of the soliton front. Since this ODE is separable, writing $\tau=\ln(A/\varepsilon)$ and integrating from the initial condition $x_s(t_0)=x_0$ gives the implicit worldline
\begin{equation}\label{eqn:M-implicit}
\Bigl(x_s+\frac{\tau+1}{a}\Bigr)e^{-ax_s}=C(t),\qquad C(t)\equiv\Bigl(x_0+\frac{\tau+1}{a}\Bigr)e^{-ax_0}-(t-t_0)\,rA
\end{equation}
This worldline is inverted by the Lambert-$W$ function, the inverse of $w\mapsto we^{w}$~\cite{corless_lambertw_1996}, as
\begin{equation}\label{eqn:M-lambert}
x_s(t)=\frac{-W_{-1}\!\bigl(-a\,e^{-(\tau+1)}\,C(t)\bigr)-\tau-1}{a}
\end{equation}
The lower real branch $W_{-1}$ must be taken, since $w=-(ax_s+\tau+1)<-1$ at every physical position [Supp.~\ref{app:implicit_solution}]. Note that $x_s$ is measured in sites from the initial condition, with the front halfway between two sites at each propagation, and hence $x_s=k-1/2$ at the $k$-th propagation and $x_0=-1/2$ for a bare initial condition at $t_0=0$.

There are various limits of Eq.~(\ref{eqn:NH_ODE}), the first being $ax_s\ll1$, for which the worldline is straight, with the Hermitian velocity $v_0=rA/\tau$, whereas for $1\lesssim ax_s\ll\tau$ the velocity grows as $v_0e^{ax_s}$, which is the pronounced curvature seen in Figs.~\ref{fig:2}(g) and~\ref{fig:M1}(a). For $ax_s\gg\tau$ the velocity grows dramatically, as $e^{ax_s}/(ax_s)$, and for $a>0$ Eq.~(\ref{eqn:M-lambert}) diverges at the finite time $t^{*}=t_0+C(t_0)/(rA)$. For $a<0$ the description instead ceases to apply once the decaying soliton has merged with the background [Supp.~\ref{app:limits}].

For $a=0.1$, the arrival times predicted by Eq.~(\ref{eqn:M-lambert}) agree with the simulated propagations to $1\%$ over the whole run when the exact per-site gain $\tilde a=-\ln(1-a)$ replaces $a$, and to $3.5\%$ with the leading-order gain [Fig.~\ref{fig:M1}(a)]. The worldline is moreover exponentially sensitive to $a$, which is reminiscent of the sensitivity of the linear NHSE to boundary conditions [Supp.~\ref{app:sensitivity}].

\subsection{Multiple soliton strands from internal degrees of freedom}\label{subsec:M-spin}

To introduce internal degrees of freedom, we promote each population to a vector $\bm{\psi}_n=(\psi_{n,1},\ldots,\psi_{n,q})^T$, and the couplings $r$ and $r-a$ to the $q\times q$ matrices $r\,\va{d}\cdot\hat{\va{S}}$ and $r\,(\va{d}-\va{a})\cdot\hat{\va{S}}$. This promotion gives the nH-ALVE of Eq.~(\ref{eqn:ALVE}), which reads compactly $\dot{\psi}_{n,\alpha}=\psi_{n,\alpha}[\vu{H}\bm{\psi}]_{n,\alpha}$ with the real evolution operator
\begin{equation}\label{eqn:M-operator}
\vu{H}=\vu{h}^{T}\otimes[\va{d}\cdot\hat{\va{S}}]-\vu{h}\otimes[(\va{d}-\va{a})\cdot\hat{\va{S}}]
\end{equation}
Here $\vu{h}$ is the $N\times N$ matrix with entries $h_{n,n+1}=r$ and zero otherwise, such that the first term feeds each site from its left neighbour and the second depletes it into its right neighbour [Supp.~\ref{app:vector_eom}]. For $\va{a}=\vb{0}$ the operator $\vu{H}$ is anti-symmetric, and the dynamics conserves the total population $\sum_{n,\alpha}\psi_{n,\alpha}$ together with $\sum_n\ln\psi_{n,\alpha}$ for every component $\alpha$, the latter again up to boundary terms.

The matrices $\hat{\va{S}}=(\hat{S}_x,\hat{S}_y,\hat{S}_z)^T$ are the standard spin-$|S|$ matrices, whose $q=2|S|+1$ components we label by their spin projections $m_\alpha=|S|+1-\alpha$ for $\alpha=1,\ldots,q$, such that the only non-zero elements of $\hat{S}_z$ and $\hat{S}_x$ are
\begin{equation}\label{eqn:M-spin}
(\hat{S}_z)_{\alpha\alpha}=m_\alpha,\qquad
(\hat{S}_x)_{\alpha,\alpha+1}=(\hat{S}_x)_{\alpha+1,\alpha}=\tfrac{1}{2}\sqrt{|S|(|S|+1)-m_\alpha m_{\alpha+1}}
\end{equation}
Since $\hat{S}_y$ is imaginary and would render the populations complex, we set $d_y=a_y=0$ throughout, i.e., $\va{d}=(d_x,0,d_z)^T$ and $\va{a}=(a_x,0,a_z)^T$. Equation~(\ref{eqn:M-spin}) reproduces the spin-$1$ and spin-$3/2$ matrices of Eqs.~(\ref{eqn:spin_1_matrix}) and~(\ref{eqn:spin_3/2_matrix}) used for the three- and four-strand braids. For $|S|=1/2$ we instead use the Pauli matrices, $\hat{\va{S}}\equiv\va{\boldsymbol{\sigma}}$, which are twice the matrices of Eq.~(\ref{eqn:M-spin}) and hence have $m_\alpha=\pm1$. Crucially, our construction relies on only two generic properties of these matrices, namely that the diagonal entries of $\hat{S}_z$ are distinct, such that each component has its own velocity, and that $\hat{S}_x$ is tridiagonal, such that population is exchanged only between adjacent components, as for braid-group generators.

When initial conditioned in a single component $\alpha$, with all other components at the background level, a soliton propagates as a scalar soliton. Indeed, the logarithmic derivative of Eq.~(\ref{eqn:ALVE}) shows that an unoccupied component $\beta\neq\alpha$ changes only through the time integral of the drive $r(\va{d}\cdot\hat{\va{S}})_{\beta\alpha}(\psi_{n-1,\alpha}-\psi_{n+1,\alpha})$. This is positive while the soliton occupies site $n-1$ and negative, with equal magnitude, while it occupies site $n+1$. Since each phase lasts on the scale of a single population-exchange time, the integrated drive first rises to
\begin{equation}\label{eqn:M-excursion}
\kappa_{\beta\alpha}=\frac{(\va{d}\cdot\hat{\va{S}})_{\beta\alpha}}{(\va{d}\cdot\hat{\va{S}})_{\alpha\alpha}}\ln\frac{A_\alpha}{\varepsilon}
\end{equation}
and then returns to zero, where $A_\alpha$ is the amplitude initial conditioned in component $\alpha$. The unoccupied component thus undergoes a transient excursion from $\varepsilon$ to $\varepsilon e^{\kappa_{\beta\alpha}}$ and back [Fig.~\ref{fig:2}(d,e)], while the soliton itself obeys the scalar ALVE with $r\to r(\va{d}\cdot\hat{\va{S}})_{\alpha\alpha}=rd_zm_\alpha$. This replacement gives the component-resolved velocity $v_\alpha=rd_zm_\alpha A_\alpha/\ln(A_\alpha/\varepsilon)$ of Eq.~(\ref{eqn:component_velocity_main}), whose direction is set by the sign of $m_\alpha$ [Supp.~\ref{app:component_velocity}].

Such decoupled propagation holds while $\varepsilon e^{\kappa_{\beta\alpha}}\ll A_\alpha$, i.e., for $d_x\lesssim d_z$, since $|\kappa_{\beta\alpha}|\simeq(d_x/d_z)\ln(A_\alpha/\varepsilon)$ for adjacent components. Simulations for $|S|=1/2$ confirm the predicted velocity to within $3\%$ up to $d_x=d_z$ [Supp.~\ref{app:component_velocity}]. For $d_x\gtrsim d_z$, in stark contrast, a soliton in one component continuously excites its neighbours, and collisions become strongly inelastic.

The initial conditions of Sec.~\ref{subsec:M-model} generalize accordingly, with the bare initial condition placing $A_\alpha$ in component $\alpha$ of a single site, as in $\bm{\psi}_0=(7A,\varepsilon,\varepsilon)^T$ of Fig.~\ref{fig:5}. The steady profile of Eq.~(\ref{eqn:M-initial_condition}) in component $\alpha$ is supplemented by the excursion of every other component $\beta$, which takes the values $\varepsilon e^{\kappa_{\beta\alpha}/2}$, $\varepsilon e^{\kappa_{\beta\alpha}}$ and $\varepsilon e^{\kappa_{\beta\alpha}/2}$ on the same three sites.

Non-Hermiticity acts on each strand separately, since a decoupled component with spin projection $m_\alpha$ is fed with coupling $rd_zm_\alpha$ and depleted with $r(d_z-a_z)m_\alpha$. A right-moving component ($m_\alpha>0$) therefore gains the factor $d_z/(d_z-a_z)$ per site and a left-moving one $(d_z-a_z)/d_z$, which are the per-site gains $\pm a_z/d_z$ of Sec.~\ref{subsection:non_herm} [Supp.~\ref{app:NH_spinful}]. Each strand then obeys the trajectory ODE of Eq.~(\ref{eqn:NH_ODE}) with $r\to rd_z|m_\alpha|$, $A\to A_\alpha$ and $a\to\pm a_z/d_z$, and this opposite curvature is the origin of the alternately converging and diverging worldlines in Fig.~\ref{fig:4}(a).

\subsection{Signed collision imprints from spin-flip coupling}\label{subsec:M-imprint}

Having seen that an isolated soliton leaves the background intact, we now trace the physical origin of the imprint left by a collision. Consider a spin-up soliton of amplitude $A_1$ moving rightward and a spin-down soliton of amplitude $A_2$ moving leftward in an $|S|=1/2$ system with $\va{a}=\vb{0}$. The spin-up population at any site $n$ then obeys Eq.~(\ref{eqn:log_rate_main}), which we write as
\begin{equation}\label{eqn:M-lograte}
\dv{t}\ln\psi_{n,\uparrow}=\mathcal{D}_n^{(\uparrow)}(t)+\mathcal{F}_n^{(\uparrow)}(t)
\end{equation}
with the propagation drive $\mathcal{D}_n^{(\uparrow)}=rd_z(\psi_{n-1,\uparrow}-\psi_{n+1,\uparrow})$ and the spin-flip drive $\mathcal{F}_n^{(\uparrow)}=rd_x(\psi_{n-1,\downarrow}-\psi_{n+1,\downarrow})$. The net change of the spin-up background at site $n$ is the time integral of these two drives, $\ln[1+\delta\psi_\uparrow(n)/\varepsilon]=\int\mathcal{D}_n^{(\uparrow)}\mathrm{d}t+\int\mathcal{F}_n^{(\uparrow)}\mathrm{d}t$.

For an isolated soliton both integrals vanish, since the two neighbours of site $n$ carry the same flat-topped pulse two propagation times apart [Supp.~\ref{subsec:sig-single}]. The difference $\psi_{n-1}-\psi_{n+1}$ is then odd about the moment at which the soliton sits on site $n$. A collision breaks this symmetry: When the two solitons overlap at the collision site $n_c$, the spin-flip drive is active for a time of order $1/(v_1+v_2)$. Whenever $A_1\neq A_2$, the approach and separation phases are then no longer mirror images. The spin-flip coupling moreover delays the spin-up pulse at $n_c\pm1$, such that the two drives conspire to leave a net residual, which vanishes as $d_x\to0$.

The scale of this residual follows from the unperturbed spin-flip integral, each half of which has magnitude $rd_x\times A_2\times\ln(A_2/\varepsilon)/(rd_zA_2)=(d_x/d_z)\ln(A_2/\varepsilon)$. Only the fraction $(v_1-v_2)/(v_1+v_2)=(A_1-A_2)/(A_1+A_2)$ of the ingress and egress contributions fails to cancel, and the product of the two factors gives the imprint of Eq.~(\ref{eqn:sig_scale_main}), whose sign is that of $A_1-A_2$ [Supp.~\ref{subsubsec:residual}]. The same argument applied to Eq.~(\ref{eqn:eom_down_main}) gives a spin-down residual of opposite sign. Physically, the spin-down soliton propagates in the opposite direction, and the population deposited in one component at $n_c$ is drawn from the other.

As an example, the collision of Fig.~\ref{fig:S7}, with $A_1=1$, $A_2=0.4$, $d_x/d_z=1/4$ and $\varepsilon=10^{-5}$, leaves the collision site at $+2.1\varepsilon$ in the spin-up component and $-0.90\varepsilon$ in the spin-down component, against the estimate $1.2\varepsilon$ of Eq.~(\ref{eqn:sig_scale_main}). For all impact phases that we have tested, the sign of the imprint is that of $A_1-A_2$.

Repeated collisions, and hence braiding, further require a velocity mismatch between components, curved worldlines, and a balance between the non-Hermitian gain accumulated between collisions and the loss incurred during them (Sec.~\ref{subsection:non_herm}). This balance demands $|\va{a}|<|\va{d}|$, without which the depletion coupling changes sign and no propagation occurs, and we have verified numerically that this condition also suffices for the parameters of Figs.~\ref{fig:4}--\ref{fig:6} [Supp.~\ref{app:braiding_conditions}].

\subsection{Braid word readout from late-time snapshot}\label{subsec:M-readout}

The read-out converts a single late-time snapshot of the lattice into a braid word in three steps. First, at a read-out time $t_{\mathrm{read}}$ after all collisions, the deviation $\delta\psi_\alpha(n)$ of Eq.~(\ref{eqn:readout_deviation}) is referenced to a local estimate of the background
\begin{equation}\label{eqn:M-local-bg}
\hat{\varepsilon}_\alpha(n)=\sum_{\substack{j=-\ell\\ j\neq0}}^{\ell}c_j\,\psi_\alpha(n+j,t_{\mathrm{read}}),\qquad \sum_jc_j=1
\end{equation}
Here the weights $c_j$ exclude the sites closest to $n$, and we use uniform weights over $3\leq|j|\leq\ell=8$. Such a local reference renders the read-out robust against smooth deformations of the background, including the non-Hermitian wake offsets of Sec.~\ref{subsec:signals}, while remaining sensitive to the localized imprints.

Second, the digitized variable $m_\alpha(n)$ of Eq.~(\ref{eqn:digitized_memory}) is evaluated on all sites not occupied by solitons, with a threshold $\eta_\alpha$ well above the residual scatter of the background and below the imprint scale of Eq.~(\ref{eqn:sig_scale_main}). Each collision typically marks two to three neighbouring sites, and the sign of the imprint is taken from the largest deviation within this cluster [Supp.~\ref{app:D-single}, Fig.~\ref{fig:S5}].

Third, for $q=2|S|+1$ components each imprint at site $n_j$ must supply both the adjacent pair of components that collided, $i_j\in\{1,\ldots,q-1\}$, and the crossing orientation, $s_j\in\{+1,-1\}$. Since $\hat{S}_x$ couples only adjacent components, a collision of components $i$ and $i+1$ leaves imprints of opposite sign in those two components only. The pattern of digitized values across a few reference components therefore identifies both. The middle component suffices for $q=3$ (Fig.~\ref{fig:5}), whereas the two inner components are needed for $q=4$, with the sign convention reversed between them [Fig.~\ref{fig:6}, Supp.~\ref{app:D-braid}]. By reading the imprints in spatial order, $j=1,2,\ldots$, we then obtain the braid word
\begin{equation}\label{eqn:M-braidword}
\beta=\prod_{j}\sigma_{i_j}^{\,s_j}
\end{equation}
This word is unchanged by any perturbation of the record that preserves the signs and the spatial ordering of the imprints, and it is in this precise sense that the memory is topologically protected. Its Alexander polynomial follows by mapping each generator to its reduced Burau matrix and evaluating a single determinant [Supp.~\ref{app:burau}].

\subsection{Resistance against lattice ageing}\label{subsec:M-ageing}

After the solitons have left, every site is still governed by Eq.~(\ref{eqn:ALVE}), such that the written imprints continue to evolve. Writing $\psi_n=\varepsilon+\delta\psi_n$ in the single-component Hermitian chain, the imprinted deviations obey
\begin{equation}\label{eqn:M-ageing}
\delta\dot{\psi}_n=r\varepsilon\bigl(\delta\psi_{n-1}-\delta\psi_{n+1}\bigr)+r\,\delta\psi_n\bigl(\delta\psi_{n-1}-\delta\psi_{n+1}\bigr)
\end{equation}
The linear term describes dispersive transport with the real dispersion $\Omega(k)=2r\varepsilon\sin k$, such that perturbations neither grow nor decay but drift at a group velocity of at most $2r\varepsilon$ [Supp.~\ref{subsec:ageing-linear}]. Comparing with the soliton velocity of Eq.~(\ref{eqn:soliton_velocity}) gives the timescale ratio $T_{\mathrm{age}}/T_{\mathrm{sol}}=A/[2\varepsilon\ln(A/\varepsilon)]\sim A/\varepsilon$ of Eq.~(\ref{eqn:ageing_ratio_main}), which is $1.3\times10^{7}$ for the parameters of Fig.~\ref{fig:5}.

The quadratic term changes the imprint profile only after a time of at least $1/(4r\delta_{\max})\sim2.5\times10^{6}$ in units of $1/r$ for the same parameters, where $\delta_{\max}=\max_n|\delta\psi_n|$ [Supp.~\ref{subsec:ageing-nonlinear}, Fig.~\ref{fig:S6}]. Asymmetric couplings add a growth rate of at most $2a\varepsilon$, which is parametrically smaller still [Supp.~\ref{subsec:ageing-extensions}]. As such, the digitized record is unchanged under three conditions on the threshold, the read-out time and the spacing of the imprints, all of which hold comfortably whenever $\varepsilon/A\ll1$ [Supp.~\ref{subsec:ageing-conditions}].

\subsection{Numerical integration in logarithmic variables}\label{subsec:M-numerics}

Since the populations span many orders of magnitude, from the background $\varepsilon$ to the soliton amplitude $A$, we integrate Eq.~(\ref{eqn:ALVE}) in the logarithmic variables $u_{n,\alpha}=\ln\psi_{n,\alpha}$, which obey $\dot{u}_{n,\alpha}=[\vu{H}\bm{\psi}]_{n,\alpha}$ with the operator of Eq.~(\ref{eqn:M-operator}). This choice preserves positivity exactly and resolves the tails at the level of $\varepsilon$ to relative accuracy. We use an explicit eighth-order Runge--Kutta integrator (DOP853) with relative tolerance $10^{-9}$ to $10^{-10}$ and absolute tolerance $10^{-13}$ or tighter. The open chains are long enough for no soliton to approach a boundary, the propagation times are located from the dense output, and $\sum_n\psi_n$ is conserved to $10^{-9}$ in the Hermitian runs.

\subsection{Platforms for asymmetric Lotka--Volterra dynamics}\label{subsec:M-platforms}

Far from being confined to population biology, where it is ubiquitous, asymmetric Lotka--Volterra dynamics has been proposed in several experimental platforms~\cite{knebelEvolutionaryGamesCondensates2015,vorbergGeneralizedBoseEinsteinCondensation2013}, of which driven-dissipative, non-interacting Bose--Einstein condensates are the most direct. In such systems, single bosons jump from mode $j$ into mode $i$ of $M$ modes at bosonically enhanced rates $R_{ij}\geq0$~\cite{vorbergGeneralizedBoseEinsteinCondensation2013}. Factorizing the correlations as $\langle \hat{n}_i\hat{n}_j\rangle \approx \bar{n}_i\bar{n}_j$, which is valid in the mean-field limit, the mean occupations $\bar{n}_i = \tr(\hat{\rho}\,\hat{n}_i)$ then obey the rate equations
\begin{equation}\label{eqn:rate_equation_2}
    \dot{\bar{n}}_i = \sum^{M}_{j=1}\left[ R_{ij}\,\bar{n}_j (\bar{n}_i+1)-R_{ji}\,\bar{n}_i (\bar{n}_j+1) \right]
\end{equation}
Their quadratic part, $\dot{\bar{n}}_i \supset \bar{n}_i \sum_j (R_{ij}-R_{ji})\,\bar{n}_j$, has exactly the ALVE form of Eq.~(\ref{eqn:ALVE}) with the interaction matrix $R_{ij}-R_{ji}$, while the linear terms act as slow pump and loss backgrounds.

To realize the braiding memory, the rate matrix $R_{ij}$ must provide a nearest-neighbour structure with tuneable asymmetry, such that the effective coupling takes the form of Eq.~(\ref{eqn:ALVE}) with non-zero $\va{a}$. It must also provide internal degrees of freedom that supply the intra-site coupling $\va{d}\cdot\hat{\va{S}}$, e.g., multi-mode condensates or hyperfine states, with far-from-equilibrium initial conditions $A \gg \varepsilon$ then initial conditioning the solitons. Note that the closed two-body sector alone yields only the anti-symmetric, conservative combination $R_{ij}-R_{ji}$, such that the non-Hermitian couplings require auxiliary reservoir modes or non-number-conserving drives. Biological population dynamics~\cite{knebelCoexistenceSurvivalConservative2013,reichenbachCoexistenceExtinctionStochastic2006,goelVolterraOtherNonlinear1971,kerr_local_2002,reichenbach_mobility_2007,frey_evolutionary_2010}, evolutionarily coupled games~\cite{akinEvolutionaryDynamicsZerosum1984,chawanyaLargeDimensionalReplicatorEquations2002} and plasma physics~\cite{manakov_complete_1975} also permit such behaviour.

Beyond condensates, non-reciprocal nearest-neighbour couplings, internal degrees of freedom and site-resolved read-out are each already available in classical metamaterials, which makes the paradigm platform-agnostic. Non-reciprocal robotic and active mechanical lattices realize asymmetric couplings directly~\cite{brandenbourger_nonreciprocal_2019,ghatak_observation_2020}, in which non-reciprocally driven solitons have moreover been observed~\cite{veenstra_nonreciprocal_2024}, as have unidirectional non-linear pulses in active electrical transmission lines~\cite{jana_harnessing_2025}. Topolectrical circuits~\cite{lee_topolectrical_2018,imhof_topolectrical_2018,sahin_topolectrical_2025} offer a particularly flexible route, since asymmetric couplings and the NHSE have been demonstrated with active circuit elements~\cite{helbig_generalized_2020,hofmann_reciprocal_2020,zou_observation_2021,stegmaier_topological_2021,zhang_electrical_2023}. Non-linear components such as diodes and varactors are moreover readily integrated~\cite{kotwal_active_2021,hohmann_observation_2023}, and the full spatial read-out of every node is routine~\cite{lee_imaging_2020}. Digital quantum processors provide a complementary route, on which lattice models with engineered couplings and site-resolved measurements, including the NHSE itself, have recently been realized~\cite{koh_simulation_2022,koh_realization_2024,shen_observation_2025}.

\clearpage
\twocolumngrid
\makeatletter
\let\p@subsection\MainSubsectionPrefix
\makeatother
\bibliography{ref}

@book{drazin_solitons_2002,
  author    = {Drazin, Philip G. and Johnson, Robin S.},
  title     = {Solitons: An Introduction},
  publisher = {Cambridge University Press},
  address   = {Cambridge},
  year      = {2002}
}

@book{dauxois_physics_2006,
  author    = {Dauxois, Thierry and Peyrard, Michel},
  title     = {Physics of Solitons},
  publisher = {Cambridge University Press},
  address   = {Cambridge},
  year      = {2006}
}

@article{zabusky_interaction_1965,
  author  = {Zabusky, Norman J. and Kruskal, Martin D.},
  title   = {Interaction of ``Solitons'' in a Collisionless Plasma and the Recurrence of Initial States},
  journal = {Phys. Rev. Lett.},
  volume  = {15},
  pages   = {240},
  year    = {1965},
  doi     = {10.1103/PhysRevLett.15.240}
}

@article{gardner_method_1967,
  author  = {Gardner, Clifford S. and Greene, John M. and Kruskal, Martin D. and Miura, Robert M.},
  title   = {Method for Solving the {K}orteweg-de{V}ries Equation},
  journal = {Phys. Rev. Lett.},
  volume  = {19},
  pages   = {1095},
  year    = {1967},
  doi     = {10.1103/PhysRevLett.19.1095}
}

@article{toda_vibration_1967,
  author  = {Toda, Morikazu},
  title   = {Vibration of a Chain with Nonlinear Interaction},
  journal = {J. Phys. Soc. Jpn.},
  volume  = {22},
  pages   = {431},
  year    = {1967},
  doi     = {10.1143/JPSJ.22.431}
}

@book{toda_theory_1989,
  author    = {Toda, Morikazu},
  title     = {Theory of Nonlinear Lattices},
  edition   = {2},
  publisher = {Springer},
  address   = {Berlin},
  year      = {1989}
}

@article{flaschka_toda_1974,
  author  = {Flaschka, Hermann},
  title   = {The {T}oda lattice. {II}. {E}xistence of integrals},
  journal = {Phys. Rev. B},
  volume  = {9},
  pages   = {1924},
  year    = {1974},
  doi     = {10.1103/PhysRevB.9.1924}
}

@article{manakov_complete_1975,
  author  = {Manakov, S. V.},
  title   = {Complete integrability and stochastization of discrete dynamical systems},
  journal = {Sov. Phys. JETP},
  volume  = {40},
  pages   = {269},
  year    = {1975}
}

@article{kac_explicitly_1975,
  author  = {Kac, M. and {van Moerbeke}, P.},
  title   = {On an explicitly soluble system of nonlinear differential equations related to certain {T}oda lattices},
  journal = {Adv. Math.},
  volume  = {16},
  pages   = {160},
  year    = {1975},
  doi     = {10.1016/0001-8708(75)90148-6}
}

@article{hasegawa_transmission_1973,
  author  = {Hasegawa, Akira and Tappert, Frederick},
  title   = {Transmission of stationary nonlinear optical pulses in dispersive dielectric fibers. {I}. {A}nomalous dispersion},
  journal = {Appl. Phys. Lett.},
  volume  = {23},
  pages   = {142},
  year    = {1973},
  doi     = {10.1063/1.1654836}
}

@article{mollenauer_experimental_1980,
  author  = {Mollenauer, L. F. and Stolen, R. H. and Gordon, J. P.},
  title   = {Experimental Observation of Picosecond Pulse Narrowing and Solitons in Optical Fibers},
  journal = {Phys. Rev. Lett.},
  volume  = {45},
  pages   = {1095},
  year    = {1980},
  doi     = {10.1103/PhysRevLett.45.1095}
}

@article{kippenberg_dissipative_2018,
  author  = {Kippenberg, Tobias J. and Gaeta, Alexander L. and Lipson, Michal and Gorodetsky, Michael L.},
  title   = {Dissipative {K}err solitons in optical microresonators},
  journal = {Science},
  volume  = {361},
  pages   = {eaan8083},
  year    = {2018},
  doi     = {10.1126/science.aan8083}
}

@article{christodoulides_discrete_1988,
  author  = {Christodoulides, D. N. and Joseph, R. I.},
  title   = {Discrete self-focusing in nonlinear arrays of coupled waveguides},
  journal = {Opt. Lett.},
  volume  = {13},
  pages   = {794},
  year    = {1988},
  doi     = {10.1364/OL.13.000794}
}

@article{lederer_discrete_2008,
  author  = {Lederer, Falk and Stegeman, George I. and Christodoulides, Demetri N. and Assanto, Gaetano and Segev, Moti and Silberberg, Yaron},
  title   = {Discrete solitons in optics},
  journal = {Phys. Rep.},
  volume  = {463},
  pages   = {1},
  year    = {2008},
  url     = {https://www.sciencedirect.com/science/article/pii/S0370157308001257}
}

@article{mukherjee_observation_2020,
  author  = {Mukherjee, Sebabrata and Rechtsman, Mikael C.},
  title   = {Observation of {F}loquet solitons in a topological bandgap},
  journal = {Science},
  volume  = {368},
  pages   = {856},
  year    = {2020},
  doi     = {10.1126/science.aba8725}
}

@article{jurgensen_quantized_2021,
  author  = {J{\"u}rgensen, Marius and Mukherjee, Sebabrata and Rechtsman, Mikael C.},
  title   = {Quantized nonlinear {T}houless pumping},
  journal = {Nature},
  volume  = {596},
  pages   = {63},
  year    = {2021},
  doi     = {10.1038/s41586-021-03688-9}
}

@article{szameit_discrete_2024,
  author  = {Szameit, Alexander and Rechtsman, Mikael C.},
  title   = {Discrete nonlinear topological photonics},
  journal = {Nat. Phys.},
  volume  = {20},
  pages   = {905},
  year    = {2024},
  doi     = {10.1038/s41567-024-02454-8}
}

@article{khaykovich_formation_2002,
  author  = {Khaykovich, L. and Schreck, F. and Ferrari, G. and Bourdel, T. and Cubizolles, J. and Carr, L. D. and Castin, Y. and Salomon, C.},
  title   = {Formation of a Matter-Wave Bright Soliton},
  journal = {Science},
  volume  = {296},
  pages   = {1290},
  year    = {2002},
  doi     = {10.1126/science.1071021}
}

@article{strecker_formation_2002,
  author  = {Strecker, Kevin E. and Partridge, Guthrie B. and Truscott, Andrew G. and Hulet, Randall G.},
  title   = {Formation and propagation of matter-wave soliton trains},
  journal = {Nature},
  volume  = {417},
  pages   = {150},
  year    = {2002},
  doi     = {10.1038/nature747}
}

@article{nguyen_collisions_2014,
  author  = {Nguyen, Jason H. V. and Dyke, Paul and Luo, De and Malomed, Boris A. and Hulet, Randall G.},
  title   = {Collisions of matter-wave solitons},
  journal = {Nat. Phys.},
  volume  = {10},
  pages   = {918},
  year    = {2014},
  doi     = {10.1038/nphys3135}
}

@article{lotka_analytical_1920,
  author  = {Lotka, Alfred J.},
  title   = {Analytical Note on Certain Rhythmic Relations in Organic Systems},
  journal = {Proc. Natl. Acad. Sci. U.S.A.},
  volume  = {6},
  pages   = {410},
  year    = {1920},
  doi     = {10.1073/pnas.6.7.410}
}

@article{volterra_fluctuations_1926,
  author  = {Volterra, Vito},
  title   = {Fluctuations in the Abundance of a Species considered Mathematically},
  journal = {Nature},
  volume  = {118},
  pages   = {558},
  year    = {1926},
  doi     = {10.1038/118558a0}
}

@article{goelVolterraOtherNonlinear1971,
  author  = {Goel, Narendra S. and Maitra, Samaresh C. and Montroll, Elliott W.},
  title   = {On the {V}olterra and Other Nonlinear Models of Interacting Populations},
  journal = {Rev. Mod. Phys.},
  volume  = {43},
  pages   = {231},
  year    = {1971},
  doi     = {10.1103/RevModPhys.43.231}
}

@book{hofbauer_evolutionary_1998,
  author    = {Hofbauer, Josef and Sigmund, Karl},
  title     = {Evolutionary Games and Population Dynamics},
  publisher = {Cambridge University Press},
  address   = {Cambridge},
  year      = {1998}
}

@article{vorbergGeneralizedBoseEinsteinCondensation2013,
  author  = {Vorberg, Daniel and Wustmann, Waltraut and Ketzmerick, Roland and Eckardt, Andr{\'e}},
  title   = {Generalized Bose-Einstein Condensation into Multiple States in Driven-Dissipative Systems},
  journal = {Phys. Rev. Lett.},
  volume  = {111},
  pages   = {240405},
  year    = {2013},
  doi     = {10.1103/PhysRevLett.111.240405}
}

@article{knebelEvolutionaryGamesCondensates2015,
  author  = {Knebel, Johannes and Weber, Markus F. and Kr{\"u}ger, Torben and Frey, Erwin},
  title   = {Evolutionary games of condensates in coupled birth--death processes},
  journal = {Nat. Commun.},
  volume  = {6},
  pages   = {6977},
  year    = {2015},
  doi     = {10.1038/ncomms7977}
}

@article{akinEvolutionaryDynamicsZerosum1984,
  author  = {Akin, Ethan and Losert, Viktor},
  title   = {Evolutionary dynamics of zero-sum games},
  journal = {J. Math. Biol.},
  volume  = {20},
  pages   = {231},
  year    = {1984},
  doi     = {10.1007/BF00275987}
}

@article{chawanyaLargeDimensionalReplicatorEquations2002,
  author  = {Chawanya, Tsuyoshi and Tokita, Kei},
  title   = {Large-Dimensional Replicator Equations with Antisymmetric Random Interactions},
  journal = {J. Phys. Soc. Jpn.},
  volume  = {71},
  pages   = {429},
  year    = {2002},
  doi     = {10.1143/JPSJ.71.429}
}

@article{knebelCoexistenceSurvivalConservative2013,
  author  = {Knebel, Johannes and Kr{\"u}ger, Torben and Weber, Markus F. and Frey, Erwin},
  title   = {Coexistence and Survival in Conservative {L}otka-{V}olterra Networks},
  journal = {Phys. Rev. Lett.},
  volume  = {110},
  pages   = {168106},
  year    = {2013},
  doi     = {10.1103/PhysRevLett.110.168106}
}

@article{yoshida_chiral_2021,
  author  = {Yoshida, Tsuneya and Mizoguchi, Tomonari and Hatsugai, Yasuhiro},
  title   = {Chiral edge modes in evolutionary game theory: {A} kagome network of rock-paper-scissors cycles},
  journal = {Phys. Rev. E},
  volume  = {104},
  pages   = {025003},
  year    = {2021},
  doi     = {10.1103/physreve.104.025003}
}

@article{yoshida_nonhermitian_2022,
  author  = {Yoshida, Tsuneya and Mizoguchi, Tomonari and Hatsugai, Yasuhiro},
  title   = {Non-{H}ermitian topology in rock--paper--scissors games},
  journal = {Sci. Rep.},
  volume  = {12},
  pages   = {560},
  year    = {2022},
  doi     = {10.1038/s41598-021-04178-8}
}

@article{umer_topologically_2022,
  author  = {Umer, Muhammad and Gong, Jiangbin},
  title   = {Topologically protected dynamics in three-dimensional nonlinear antisymmetric {L}otka--{V}olterra systems},
  journal = {Phys. Rev. B},
  volume  = {106},
  pages   = {L241403},
  year    = {2022},
  doi     = {10.1103/physrevb.106.l241403}
}

@article{zhang_emergent_2023,
  author  = {Zhang, Tengzhou and Cai, Zi},
  title   = {Emergent non-{H}ermitian physics in a generalized {L}otka--{V}olterra model},
  journal = {Phys. Rev. B},
  volume  = {108},
  pages   = {104304},
  year    = {2023},
  doi     = {10.1103/physrevb.108.104304}
}

@article{liang_edge_2026,
  author  = {Liang, Jinfeng and Dai, Qionglin and Cheng, Haoxin and Li, Haihong and Yang, Junzhong},
  title   = {Edge burst in population dynamics with rock-paper-scissors interactions},
  journal = {Front. Phys.},
  volume  = {21},
  pages   = {042202},
  year    = {2026},
  doi     = {10.15302/frontphys.2026.042202}
}

@article{sone_hermitian_2026,
  author  = {Sone, Kazuki and Yokomizo, Kazuki and Kawaguchi, Kyogo and Ashida, Yuto},
  title   = {{H}ermitian and non-{H}ermitian topology in active matter},
  journal = {Rep. Prog. Phys.},
  volume  = {89},
  pages   = {016501},
  year    = {2026},
  doi     = {10.1088/1361-6633/ae2ee5}
}

@article{knebelTopologicalPhaseTransition2020a,
  author  = {Knebel, Johannes and Geiger, Philipp M. and Frey, Erwin},
  title   = {Topological Phase Transition in Coupled Rock-Paper-Scissors Cycles},
  journal = {Phys. Rev. Lett.},
  volume  = {125},
  pages   = {258301},
  year    = {2020},
  doi     = {10.1103/PhysRevLett.125.258301}
}

@article{bender_real_1998,
  author  = {Bender, Carl M. and Boettcher, Stefan},
  title   = {Real Spectra in Non-Hermitian {H}amiltonians Having $\mathcal{PT}$ Symmetry},
  journal = {Phys. Rev. Lett.},
  volume  = {80},
  pages   = {5243},
  year    = {1998},
  doi     = {10.1103/PhysRevLett.80.5243}
}

@article{ruter_observation_2010,
  author  = {R{\"u}ter, Christian E. and Makris, Konstantinos G. and El-Ganainy, Ramy and Christodoulides, Demetrios N. and Segev, Mordechai and Kip, Detlef},
  title   = {Observation of parity--time symmetry in optics},
  journal = {Nat. Phys.},
  volume  = {6},
  pages   = {192},
  year    = {2010},
  doi     = {10.1038/nphys1515}
}

@article{regensburger_paritytime_2012,
  author  = {Regensburger, Alois and Bersch, Christoph and Miri, Mohammad-Ali and Onishchukov, Georgy and Christodoulides, Demetrios N. and Peschel, Ulf},
  title   = {Parity--time synthetic photonic lattices},
  journal = {Nature},
  volume  = {488},
  pages   = {167},
  year    = {2012},
  doi     = {10.1038/nature11298}
}

@article{elganainy_nonhermitian_2018,
  author  = {El-Ganainy, Ramy and Makris, Konstantinos G. and Khajavikhan, Mercedeh and Musslimani, Ziad H. and Rotter, Stefan and Christodoulides, Demetrios N.},
  title   = {Non-Hermitian physics and {PT} symmetry},
  journal = {Nat. Phys.},
  volume  = {14},
  pages   = {11},
  year    = {2018},
  doi     = {10.1038/nphys4323}
}

@article{miri_exceptional_2019,
  author  = {Miri, Mohammad-Ali and Al{\`u}, Andrea},
  title   = {Exceptional points in optics and photonics},
  journal = {Science},
  volume  = {363},
  pages   = {eaar7709},
  year    = {2019},
  doi     = {10.1126/science.aar7709}
}

@article{ozdemir_paritytime_2019,
  author  = {{\"O}zdemir, {\c{S}}. K. and Rotter, S. and Nori, F. and Yang, L.},
  title   = {Parity--time symmetry and exceptional points in photonics},
  journal = {Nat. Mater.},
  volume  = {18},
  pages   = {783},
  year    = {2019},
  doi     = {10.1038/s41563-019-0304-9}
}

@article{ashida_nonhermitian_2020,
  author  = {Ashida, Yuto and Gong, Zongping and Ueda, Masahito},
  title   = {Non-Hermitian physics},
  journal = {Adv. Phys.},
  volume  = {69},
  pages   = {249},
  year    = {2020},
  doi     = {10.1080/00018732.2021.1876991}
}

@article{bergholtz_exceptional_2021,
  author  = {Bergholtz, Emil J. and Budich, Jan Carl and Kunst, Flore K.},
  title   = {Exceptional topology of non-Hermitian systems},
  journal = {Rev. Mod. Phys.},
  volume  = {93},
  pages   = {015005},
  year    = {2021},
  doi     = {10.1103/RevModPhys.93.015005}
}

@article{okuma_nonhermitian_2023,
  author  = {Okuma, Nobuyuki and Sato, Masatoshi},
  title   = {Non-{H}ermitian topological phenomena: {A} review},
  journal = {Annu. Rev. Condens. Matter Phys.},
  volume  = {14},
  pages   = {83},
  year    = {2023},
  doi     = {10.1146/annurev-conmatphys-040521-033133}
}

@article{meng_exceptional_2024,
  author  = {Meng, Haiyu and Ang, Yee Sin and Lee, Ching Hua},
  title   = {Exceptional points in non-{H}ermitian systems: {A}pplications and recent developments},
  journal = {Appl. Phys. Lett.},
  volume  = {124},
  pages   = {060502},
  year    = {2024},
  doi     = {10.1063/5.0183826}
}

@article{hatano_localization_1996,
  author  = {Hatano, Naomichi and Nelson, David R.},
  title   = {Localization Transitions in Non-Hermitian Quantum Mechanics},
  journal = {Phys. Rev. Lett.},
  volume  = {77},
  pages   = {570},
  year    = {1996},
  doi     = {10.1103/PhysRevLett.77.570}
}

@article{hatano_vortex_1997,
  author  = {Hatano, Naomichi and Nelson, David R.},
  title   = {Vortex pinning and non-Hermitian quantum mechanics},
  journal = {Phys. Rev. B},
  volume  = {56},
  pages   = {8651},
  year    = {1997},
  doi     = {10.1103/PhysRevB.56.8651}
}

@article{yao_edge_2018,
  author  = {Yao, Shunyu and Wang, Zhong},
  title   = {Edge States and Topological Invariants of Non-Hermitian Systems},
  journal = {Phys. Rev. Lett.},
  volume  = {121},
  pages   = {086803},
  year    = {2018},
  doi     = {10.1103/PhysRevLett.121.086803}
}

@article{kunst_biorthogonal_2018,
  author  = {Kunst, Flore K. and Edvardsson, Elisabet and Budich, Jan Carl and Bergholtz, Emil J.},
  title   = {Biorthogonal Bulk-Boundary Correspondence in Non-Hermitian Systems},
  journal = {Phys. Rev. Lett.},
  volume  = {121},
  pages   = {026808},
  year    = {2018},
  doi     = {10.1103/PhysRevLett.121.026808}
}

@article{lee_anatomy_2019,
  author  = {Lee, Ching Hua and Thomale, Ronny},
  title   = {Anatomy of skin modes and topology in non-Hermitian systems},
  journal = {Phys. Rev. B},
  volume  = {99},
  pages   = {201103},
  year    = {2019},
  doi     = {10.1103/PhysRevB.99.201103}
}

@article{yokomizo_nonbloch_2019,
  author  = {Yokomizo, Kazuki and Murakami, Shuichi},
  title   = {Non-{B}loch Band Theory of Non-Hermitian Systems},
  journal = {Phys. Rev. Lett.},
  volume  = {123},
  pages   = {066404},
  year    = {2019},
  doi     = {10.1103/PhysRevLett.123.066404}
}

@article{okuma_topological_2020,
  author  = {Okuma, Nobuyuki and Kawabata, Kohei and Shiozaki, Ken and Sato, Masatoshi},
  title   = {Topological Origin of Non-Hermitian Skin Effects},
  journal = {Phys. Rev. Lett.},
  volume  = {124},
  pages   = {086801},
  year    = {2020},
  doi     = {10.1103/PhysRevLett.124.086801}
}

@article{zhang_correspondence_2020,
  author  = {Zhang, Kai and Yang, Zhesen and Fang, Chen},
  title   = {Correspondence between Winding Numbers and Skin Modes in Non-Hermitian Systems},
  journal = {Phys. Rev. Lett.},
  volume  = {125},
  pages   = {126402},
  year    = {2020},
  doi     = {10.1103/PhysRevLett.125.126402}
}

@article{li_critical_2020,
  author  = {Li, Linhu and Lee, Ching Hua and Mu, Sen and Gong, Jiangbin},
  title   = {Critical non-Hermitian skin effect},
  journal = {Nat. Commun.},
  volume  = {11},
  pages   = {5491},
  year    = {2020},
  doi     = {10.1038/s41467-020-18917-4}
}

@article{li_impurity_2021,
  author  = {Li, Linhu and Lee, Ching Hua and Gong, Jiangbin},
  title   = {Impurity induced scale-free localization},
  journal = {Commun. Phys.},
  volume  = {4},
  pages   = {42},
  year    = {2021},
  doi     = {10.1038/s42005-021-00547-x}
}

@article{lin_topological_2023,
  author  = {Lin, Rijia and Tai, Tommy and Li, Linhu and Lee, Ching Hua},
  title   = {Topological non-Hermitian skin effect},
  journal = {Front. Phys.},
  volume  = {18},
  pages   = {53605},
  year    = {2023},
  doi     = {10.1007/s11467-023-1309-z}
}

@article{zhang_review_2022,
  author  = {Zhang, Xiujuan and Zhang, Tian and Lu, Ming-Hui and Chen, Yan-Feng},
  title   = {A review on non-{H}ermitian skin effect},
  journal = {Adv. Phys. X},
  volume  = {7},
  pages   = {2109431},
  year    = {2022},
  doi     = {10.1080/23746149.2022.2109431}
}

@article{wang_amoeba_2024,
  author  = {Wang, Hong-Yi and Song, Fei and Wang, Zhong},
  title   = {Amoeba formulation of non-{B}loch band theory in arbitrary dimensions},
  journal = {Phys. Rev. X},
  volume  = {14},
  pages   = {021011},
  year    = {2024},
  doi     = {10.1103/physrevx.14.021011}
}

@article{gohsrich_nonhermitian_2025,
  author  = {Gohsrich, Julius T. and Banerjee, Ayan and Kunst, Flore K.},
  title   = {The non-{H}ermitian skin effect: {A} perspective},
  journal = {Europhys. Lett.},
  volume  = {150},
  pages   = {60001},
  year    = {2025},
  doi     = {10.1209/0295-5075/addf77}
}

@article{gong_topological_2018,
  author  = {Gong, Zongping and Ashida, Yuto and Kawabata, Kohei and Takasan, Kazuaki and Higashikawa, Sho and Ueda, Masahito},
  title   = {Topological Phases of Non-Hermitian Systems},
  journal = {Phys. Rev. X},
  volume  = {8},
  pages   = {031079},
  year    = {2018},
  doi     = {10.1103/PhysRevX.8.031079}
}

@article{kawabata_symmetry_2019,
  author  = {Kawabata, Kohei and Shiozaki, Ken and Ueda, Masahito and Sato, Masatoshi},
  title   = {Symmetry and Topology in Non-Hermitian Physics},
  journal = {Phys. Rev. X},
  volume  = {9},
  pages   = {041015},
  year    = {2019},
  doi     = {10.1103/PhysRevX.9.041015}
}

@article{li_geometric_2019,
  author  = {Li, Linhu and Lee, Ching Hua and Gong, Jiangbin},
  title   = {Geometric classification of non-Hermitian topological systems through the singularity ring},
  journal = {Phys. Rev. B},
  volume  = {100},
  pages   = {075403},
  year    = {2019},
  doi     = {10.1103/PhysRevB.100.075403}
}

@article{tai_zoology_2023,
  author  = {Tai, Tommy and Lee, Ching Hua},
  title   = {Zoology of non-Hermitian spectra and their graph topology},
  journal = {Phys. Rev. B},
  volume  = {107},
  pages   = {L220301},
  year    = {2023},
  doi     = {10.1103/PhysRevB.107.L220301}
}

@article{li_pseudogaps_2022,
  author  = {Li, Linhu and Lee, Ching Hua},
  title   = {Non-Hermitian pseudo-gaps},
  journal = {Sci. Bull.},
  volume  = {67},
  pages   = {685},
  year    = {2022},
  url     = {https://www.sciencedirect.com/science/article/pii/S2095927322000172}
}

@article{yang_designing_2022,
  author  = {Yang, Russell and Tan, Jun Wei and Tai, Tommy and Koh, Jin Ming and Li, Linhu and Longhi, Stefano and Lee, Ching Hua},
  title   = {Designing non-Hermitian real spectra through electrostatics},
  journal = {Sci. Bull.},
  volume  = {67},
  pages   = {1865},
  year    = {2022},
  url     = {https://www.sciencedirect.com/science/article/pii/S2095927322003504}
}

@article{lee_hybrid_2019,
  author  = {Lee, Ching Hua and Li, Linhu and Gong, Jiangbin},
  title   = {Hybrid Higher-Order Skin-Topological Modes in Nonreciprocal Systems},
  journal = {Phys. Rev. Lett.},
  volume  = {123},
  pages   = {016805},
  year    = {2019},
  doi     = {10.1103/PhysRevLett.123.016805}
}

@article{zou_observation_2021,
  author  = {Zou, Deyuan and Chen, Tian and He, Wenjing and Bao, Jiacheng and Lee, Ching Hua and Sun, Houjun and Zhang, Xiangdong},
  title   = {Observation of hybrid higher-order skin-topological effect in non-Hermitian topolectrical circuits},
  journal = {Nat. Commun.},
  volume  = {12},
  pages   = {7201},
  year    = {2021},
  doi     = {10.1038/s41467-021-26414-5}
}

@article{lee_unraveling_2020,
  author  = {Lee, Ching Hua and Li, Linhu and Thomale, Ronny and Gong, Jiangbin},
  title   = {Unraveling non-Hermitian pumping: Emergent spectral singularities and anomalous responses},
  journal = {Phys. Rev. B},
  volume  = {102},
  pages   = {085151},
  year    = {2020},
  doi     = {10.1103/PhysRevB.102.085151}
}

@article{li_quantized_2021,
  author  = {Li, Linhu and Mu, Sen and Lee, Ching Hua and Gong, Jiangbin},
  title   = {Quantized classical response from spectral winding topology},
  journal = {Nat. Commun.},
  volume  = {12},
  pages   = {5294},
  year    = {2021},
  doi     = {10.1038/s41467-021-25626-z}
}

@article{lee_ultrafast_2020,
  author  = {Lee, Ching Hua and Longhi, Stefano},
  title   = {Ultrafast and anharmonic {R}abi oscillations between non-{B}loch bands},
  journal = {Commun. Phys.},
  volume  = {3},
  pages   = {147},
  year    = {2020},
  doi     = {10.1038/s42005-020-00417-y}
}

@article{lee_exceptional_2022,
  author  = {Lee, Ching Hua},
  title   = {Exceptional Bound States and Negative Entanglement Entropy},
  journal = {Phys. Rev. Lett.},
  volume  = {128},
  pages   = {010402},
  year    = {2022},
  doi     = {10.1103/PhysRevLett.128.010402}
}

@article{qin_kinked_2024,
  author  = {Qin, Fang and Shen, Ruizhe and Li, Linhu and Lee, Ching Hua},
  title   = {Kinked linear response from non-Hermitian pumping},
  journal = {Phys. Rev. A},
  volume  = {109},
  pages   = {053311},
  year    = {2024},
  doi     = {10.1103/PhysRevA.109.053311}
}

@article{xiao_observation_2024,
  author  = {Xiao, Lei and Xue, Wen-Tan and Song, Fei and Hu, Yu-Min and Yi, Wei and Wang, Zhong and Xue, Peng},
  title   = {Observation of non-{H}ermitian edge burst in quantum dynamics},
  journal = {Phys. Rev. Lett.},
  volume  = {133},
  pages   = {070801},
  year    = {2024},
  doi     = {10.1103/physrevlett.133.070801}
}

@article{yang_reversing_2026,
  author  = {Yang, Mengjie and Lee, Ching Hua},
  title   = {Reversing non-{H}ermitian skin accumulation with a non-local transverse switch},
  journal = {Commun. Phys.},
  volume  = {9},
  pages   = {210},
  year    = {2026},
  doi     = {10.1038/s42005-026-02608-5}
}

@article{mu_emergent_2020,
  author  = {Mu, Sen and Lee, Ching Hua and Li, Linhu and Gong, Jiangbin},
  title   = {Emergent Fermi surface in a many-body non-Hermitian fermionic chain},
  journal = {Phys. Rev. B},
  volume  = {102},
  pages   = {081115},
  year    = {2020},
  doi     = {10.1103/PhysRevB.102.081115}
}

@article{lee_manybody_2021,
  author  = {Lee, Ching Hua},
  title   = {Many-body topological and skin states without open boundaries},
  journal = {Phys. Rev. B},
  volume  = {104},
  pages   = {195102},
  year    = {2021},
  doi     = {10.1103/PhysRevB.104.195102}
}

@article{shen_nonhermitian_2022,
  author  = {Shen, Ruizhe and Lee, Ching Hua},
  title   = {Non-Hermitian skin clusters from strong interactions},
  journal = {Commun. Phys.},
  volume  = {5},
  pages   = {238},
  year    = {2022},
  doi     = {10.1038/s42005-022-01015-w}
}

@article{qin_dynamical_2025,
  author  = {Qin, Yi and Lee, Ching Hua and Li, Linhu},
  title   = {Dynamical suppression of many-body non-Hermitian skin effect in anyonic systems},
  journal = {Commun. Phys.},
  volume  = {8},
  pages   = {18},
  year    = {2025},
  doi     = {10.1038/s42005-025-01935-3}
}

@article{weidemann_topological_2020,
  author  = {Weidemann, Sebastian and Kremer, Mark and Helbig, Tobias and Hofmann, Tobias and Stegmaier, Alexander and Greiter, Martin and Thomale, Ronny and Szameit, Alexander},
  title   = {Topological funneling of light},
  journal = {Science},
  volume  = {368},
  pages   = {311},
  year    = {2020},
  doi     = {10.1126/science.aaz8727}
}

@article{xiao_nonhermitian_2020,
  author  = {Xiao, Lei and Deng, Tianshu and Wang, Kunkun and Zhu, Gaoyan and Wang, Zhong and Yi, Wei and Xue, Peng},
  title   = {Non-Hermitian bulk--boundary correspondence in quantum dynamics},
  journal = {Nat. Phys.},
  volume  = {16},
  pages   = {761},
  year    = {2020},
  doi     = {10.1038/s41567-020-0836-6}
}

@article{brandenbourger_nonreciprocal_2019,
  author  = {Brandenbourger, Martin and Locsin, Xander and Lerner, Edan and Coulais, Corentin},
  title   = {Non-reciprocal robotic metamaterials},
  journal = {Nat. Commun.},
  volume  = {10},
  pages   = {4608},
  year    = {2019},
  doi     = {10.1038/s41467-019-12599-3}
}

@article{ghatak_observation_2020,
  author  = {Ghatak, Ananya and Brandenbourger, Martin and {van Wezel}, Jasper and Coulais, Corentin},
  title   = {Observation of non-Hermitian topology and its bulk--edge correspondence in an active mechanical metamaterial},
  journal = {Proc. Natl. Acad. Sci. U.S.A.},
  volume  = {117},
  pages   = {29561},
  year    = {2020},
  doi     = {10.1073/pnas.2010580117}
}

@article{helbig_generalized_2020,
  author  = {Helbig, T. and Hofmann, T. and Imhof, S. and Abdelghany, M. and Kiessling, T. and Molenkamp, L. W. and Lee, C. H. and Szameit, A. and Greiter, M. and Thomale, R.},
  title   = {Generalized bulk--boundary correspondence in non-Hermitian topolectrical circuits},
  journal = {Nat. Phys.},
  volume  = {16},
  pages   = {747},
  year    = {2020},
  doi     = {10.1038/s41567-020-0922-9}
}

@article{hofmann_reciprocal_2020,
  author  = {Hofmann, Tobias and Helbig, Tobias and Schindler, Frank and Salgo, Nora and Brzezi{\'n}ska, Marta and Greiter, Martin and Kiessling, Tobias and Wolf, David and Vollhardt, Achim and Kaba{\v{s}}i, Anton and Lee, Ching Hua and Bilu{\v{s}}i{\'c}, Ante and Thomale, Ronny and Neupert, Titus},
  title   = {Reciprocal skin effect and its realization in a topolectrical circuit},
  journal = {Phys. Rev. Res.},
  volume  = {2},
  pages   = {023265},
  year    = {2020},
  doi     = {10.1103/PhysRevResearch.2.023265}
}

@article{stegmaier_topological_2021,
  author  = {Stegmaier, Alexander and Imhof, Stefan and Helbig, Tobias and Hofmann, Tobias and Lee, Ching Hua and Kremer, Mark and Fritzsche, Alexander and Feichtner, Thorsten and Klembt, Sebastian and H{\"o}fling, Sven and Boettcher, Igor and Fulga, Ion Cosma and Ma, Libo and Schmidt, Oliver G. and Greiter, Martin and Kiessling, Tobias and Szameit, Alexander and Thomale, Ronny},
  title   = {Topological Defect Engineering and $\mathcal{PT}$ Symmetry in Non-Hermitian Electrical Circuits},
  journal = {Phys. Rev. Lett.},
  volume  = {126},
  pages   = {215302},
  year    = {2021},
  doi     = {10.1103/PhysRevLett.126.215302}
}

@article{zhang_acoustic_2021,
  author  = {Zhang, Li and others},
  title   = {Acoustic non-{H}ermitian skin effect from twisted winding topology},
  journal = {Nat. Commun.},
  volume  = {12},
  pages   = {6297},
  year    = {2021},
  doi     = {10.1038/s41467-021-26619-8}
}

@article{li_topological_2020,
  author  = {Li, Linhu and Lee, Ching Hua and Gong, Jiangbin},
  title   = {Topological Switch for Non-Hermitian Skin Effect in Cold-Atom Systems with Loss},
  journal = {Phys. Rev. Lett.},
  volume  = {124},
  pages   = {250402},
  year    = {2020},
  doi     = {10.1103/PhysRevLett.124.250402}
}

@article{lei_activating_2024,
  author  = {Lei, Zhoutao and Lee, Ching Hua and Li, Linhu},
  title   = {Activating non-Hermitian skin modes by parity-time symmetry breaking},
  journal = {Commun. Phys.},
  volume  = {7},
  pages   = {100},
  year    = {2024},
  doi     = {10.1038/s42005-024-01591-z}
}

@article{liang_dynamic_2022,
  author  = {Liang, Qian and Xie, Dizhou and Dong, Zhaoli and Li, Haowei and Li, Hang and Gadway, Bryce and Yi, Wei and Yan, Bo},
  title   = {Dynamic signatures of non-{H}ermitian skin effect and topology in ultracold atoms},
  journal = {Phys. Rev. Lett.},
  volume  = {129},
  pages   = {070401},
  year    = {2022},
  doi     = {10.1103/physrevlett.129.070401}
}

@article{zhao_twodimensional_2025,
  author  = {Zhao, Entong and Wang, Zhiyuan and He, Chengdong and Poon, Ting Fung Jeffrey and Pak, Ka Kwan and Liu, Yu-Jun and Ren, Peng and Liu, Xiong-Jun and Jo, Gyu-Boong},
  title   = {Two-dimensional non-{H}ermitian skin effect in an ultracold {F}ermi gas},
  journal = {Nature},
  volume  = {637},
  pages   = {565},
  year    = {2025},
  doi     = {10.1038/s41586-024-08347-3}
}

@article{shen_observation_2025,
  author  = {Shen, Ruizhe and Chen, Tianqi and Yang, Bo and Lee, Ching Hua},
  title   = {Observation of the non-{H}ermitian skin effect and {F}ermi skin on a digital quantum computer},
  journal = {Nat. Commun.},
  volume  = {16},
  pages   = {1340},
  year    = {2025},
  doi     = {10.1038/s41467-025-55953-4}
}

@article{yuce_nonlinear_2021,
  author  = {Yuce, Cem},
  title   = {Nonlinear non-{H}ermitian skin effect},
  journal = {Phys. Lett. A},
  volume  = {408},
  pages   = {127484},
  year    = {2021},
  doi     = {10.1016/j.physleta.2021.127484}
}

@article{ezawa_dynamical_2022,
  author  = {Ezawa, Motohiko},
  title   = {Dynamical nonlinear higher-order non-{H}ermitian skin effects and topological trap-skin phase},
  journal = {Phys. Rev. B},
  volume  = {105},
  pages   = {125421},
  year    = {2022},
  doi     = {10.1103/physrevb.105.125421}
}

@article{manda_skin_2024,
  author  = {Many Manda, Bertin and Carretero-Gonz{\'a}lez, Ricardo and Kevrekidis, Panayotis G. and Achilleos, Vassos},
  title   = {Skin modes in a nonlinear {H}atano--{N}elson model},
  journal = {Phys. Rev. B},
  volume  = {109},
  pages   = {094308},
  year    = {2024},
  doi     = {10.1103/physrevb.109.094308}
}

@article{longhi_modulational_2025,
  author  = {Longhi, Stefano},
  title   = {Modulational instability and dynamical growth blockade in the nonlinear {H}atano--{N}elson model},
  journal = {Adv. Phys. Res.},
  volume  = {4},
  pages   = {2400154},
  year    = {2025},
  doi     = {10.1002/apxr.202400154}
}

@article{kawabata_hopf_2025,
  author  = {Kawabata, Kohei and Nakamura, Daichi},
  title   = {{H}opf bifurcation of nonlinear non-{H}ermitian skin effect},
  journal = {Phys. Rev. Lett.},
  volume  = {135},
  pages   = {126610},
  year    = {2025},
  doi     = {10.1103/vxgf-59xt}
}

@article{wang_nonlinear_2025,
  author  = {Wang, Shulin and Wang, Bing and Liu, Chenyu and Qin, Chengzhi and Zhao, Lange and Liu, Weiwei and Longhi, Stefano and Lu, Peixiang},
  title   = {Nonlinear non-{H}ermitian skin effect and skin solitons in temporal photonic feedforward lattices},
  journal = {Phys. Rev. Lett.},
  volume  = {134},
  pages   = {243805},
  year    = {2025},
  doi     = {10.1103/physrevlett.134.243805}
}

@article{wu_observation_2026,
  author  = {Wu, Junyao and Shen, Rui-Chang and Zhang, Li and Chen, Fujia and Wang, Bingbing and Chen, Hongsheng and Yang, Yihao and Xue, Haoran},
  title   = {Observation of localization reversal and harmonic generation in nonlinear non-{H}ermitian skin effect},
  journal = {Nat. Commun.},
  volume  = {17},
  pages   = {8028},
  year    = {2026},
  doi     = {10.1038/s41467-026-74610-y}
}

@article{li_solitons_2026,
  author  = {Li, Shanyue and Hu, Mengying and Lin, Jing and Fang, Chen and Tao, Zhensheng and Ding, Kun},
  title   = {Solitons mediated by skin-mode localization and band nonreciprocity},
  journal = {Natl. Sci. Rev.},
  volume  = {13},
  pages   = {nwag381},
  year    = {2026},
  doi     = {10.1093/nsr/nwag381}
}

@article{kokkinakis_selftrapping_2026,
  author  = {Kokkinakis, Emmanouil T. and Komis, Ioannis and Makris, Konstantinos G.},
  title   = {Self-trapping and skin solitons in two-dimensional non-{H}ermitian lattices},
  journal = {Commun. Phys.},
  volume  = {9},
  pages   = {22},
  year    = {2026},
  doi     = {10.1038/s42005-025-02418-1}
}

@article{manda_crossovers_2026,
  author  = {Many Manda, Bertin and Achilleos, Vassos},
  title   = {Crossovers from nonlinear wave-packet acceleration to wave-mixing and self-trapping in the {H}atano--{N}elson model},
  journal = {Phys. Rev. B},
  volume  = {114},
  pages   = {214302},
  year    = {2026},
  doi     = {10.1103/m8bb-hd9n}
}

@article{veenstra_nonreciprocal_2024,
  author  = {Veenstra, Jonas and Gamayun, Oleksandr and Guo, Xiaofei and Sarvi, Anahita and Ventura Meinersen, Chris and Coulais, Corentin},
  title   = {Non-reciprocal topological solitons in active metamaterials},
  journal = {Nature},
  volume  = {627},
  pages   = {528},
  year    = {2024},
  doi     = {10.1038/s41586-024-07097-6}
}

@article{jana_harnessing_2025,
  author  = {Jana, Sayan and Many Manda, Bertin and Achilleos, Vassos and Frantzeskakis, Dimitrios J. and Sirota, Lea},
  title   = {Harnessing nonlinearity to tame wave dynamics in nonreciprocal active systems},
  journal = {Phys. Rev. Appl.},
  volume  = {24},
  pages   = {L041005},
  year    = {2025},
  doi     = {10.1103/zkxs-24kn}
}

@article{kitaev_faulttolerant_2003,
  author  = {Kitaev, A. Yu.},
  title   = {Fault-tolerant quantum computation by anyons},
  journal = {Ann. Phys.},
  volume  = {303},
  pages   = {2},
  year    = {2003},
  doi     = {10.1016/S0003-4916(02)00018-0}
}

@article{freedman_topological_2003,
  author  = {Freedman, Michael and Kitaev, Alexei and Larsen, Michael and Wang, Zhenghan},
  title   = {Topological quantum computation},
  journal = {Bull. Amer. Math. Soc.},
  volume  = {40},
  pages   = {31},
  year    = {2003},
  url     = {https://arxiv.org/abs/quant-ph/0101025}
}

@article{kitaev_anyons_2006,
  author  = {Kitaev, Alexei},
  title   = {Anyons in an exactly solved model and beyond},
  journal = {Ann. Phys.},
  volume  = {321},
  pages   = {2},
  year    = {2006},
  doi     = {10.1016/j.aop.2005.10.005}
}

@article{nayak_nonabelian_2008,
  author  = {Nayak, Chetan and Simon, Steven H. and Stern, Ady and Freedman, Michael and {Das Sarma}, Sankar},
  title   = {Non-{A}belian anyons and topological quantum computation},
  journal = {Rev. Mod. Phys.},
  volume  = {80},
  pages   = {1083},
  year    = {2008},
  doi     = {10.1103/RevModPhys.80.1083}
}

@article{dassarma_majorana_2015,
  author  = {{Das Sarma}, Sankar and Freedman, Michael and Nayak, Chetan},
  title   = {Majorana zero modes and topological quantum computation},
  journal = {npj Quantum Inf.},
  volume  = {1},
  pages   = {15001},
  year    = {2015},
  doi     = {10.1038/npjqi.2015.1}
}

@article{andersen_nonabelian_2023,
  author  = {Andersen, Trond I. and others},
  title   = {Non-{A}belian braiding of graph vertices in a superconducting processor},
  journal = {Nature},
  volume  = {618},
  pages   = {264},
  year    = {2023},
  doi     = {10.1038/s41586-023-05954-4}
}

@article{xu_nonabelian_2024,
  author  = {Xu, Shibo and others},
  title   = {Non-{A}belian braiding of {F}ibonacci anyons with a superconducting processor},
  journal = {Nat. Phys.},
  volume  = {20},
  pages   = {1469},
  year    = {2024},
  doi     = {10.1038/s41567-024-02529-6}
}

@article{iqbal_nonabelian_2024,
  author  = {Iqbal, Mohsin and others},
  title   = {Non-{A}belian topological order and anyons on a trapped-ion processor},
  journal = {Nature},
  volume  = {626},
  pages   = {505},
  year    = {2024},
  doi     = {10.1038/s41586-023-06934-4}
}

@article{zhang_nonabelian_2022,
  author  = {Zhang, Xu-Lin and Yu, Feng and Chen, Zhi-Guo and Tian, Zhen-Nan and Chen, Qi-Dai and Sun, Hong-Bo and Ma, Guancong},
  title   = {Non-{A}belian braiding on photonic chips},
  journal = {Nat. Photon.},
  volume  = {16},
  pages   = {390},
  year    = {2022},
  doi     = {10.1038/s41566-022-00976-2}
}

@article{chen_classical_2022,
  author  = {Chen, Ze-Guo and Zhang, Ruo-Yang and Chan, C. T. and Ma, Guancong},
  title   = {Classical non-{A}belian braiding of acoustic modes},
  journal = {Nat. Phys.},
  volume  = {18},
  pages   = {179},
  year    = {2022},
  doi     = {10.1038/s41567-021-01431-9}
}

@article{yang_nonabelian_2024,
  author  = {Yang, Yi and Yang, Biao and Ma, Guancong and Li, Jensen and Zhang, Shuang and Chan, C. T.},
  title   = {Non-{A}belian physics in light and sound},
  journal = {Science},
  volume  = {383},
  pages   = {eadf9621},
  year    = {2024},
  doi     = {10.1126/science.adf9621}
}

@article{witten_quantum_1989,
  author  = {Witten, Edward},
  title   = {Quantum field theory and the {J}ones polynomial},
  journal = {Commun. Math. Phys.},
  volume  = {121},
  pages   = {351},
  year    = {1989},
  doi     = {10.1007/BF01217730}
}

@book{atiyahGeometryPhysicsKnots1993,
  author    = {Atiyah, Michael F.},
  title     = {The Geometry and Physics of Knots},
  publisher = {Cambridge University Press},
  address   = {Cambridge},
  year      = {1993}
}

@book{kauffman_knots_2001,
  author    = {Kauffman, Louis H.},
  title     = {Knots and Physics},
  edition   = {3},
  publisher = {World Scientific},
  address   = {Singapore},
  year      = {2001}
}

@article{li_realistic_2018,
  author  = {Li, Linhu and Lee, Ching Hua and Gong, Jiangbin},
  title   = {Realistic {F}loquet Semimetal with Exotic Topological Linkages between Arbitrarily Many Nodal Loops},
  journal = {Phys. Rev. Lett.},
  volume  = {121},
  pages   = {036401},
  year    = {2018},
  doi     = {10.1103/PhysRevLett.121.036401}
}

@article{li_seifert_2019,
  author  = {Li, Linhu and Lee, Ching Hua and Gong, Jiangbin},
  title   = {Emergence and full {3D}-imaging of nodal boundary {S}eifert surfaces in {4D} topological matter},
  journal = {Commun. Phys.},
  volume  = {2},
  pages   = {135},
  year    = {2019},
  doi     = {10.1038/s42005-019-0235-4}
}

@article{lee_imaging_2020,
  author  = {Lee, Ching Hua and Sutrisno, Amanda and Hofmann, Tobias and Helbig, Tobias and Liu, Yuhan and Ang, Yee Sin and Ang, L. K. and Zhang, Xiao and Greiter, Martin and Thomale, Ronny},
  title   = {Imaging nodal knots in momentum space through topolectrical circuits},
  journal = {Nat. Commun.},
  volume  = {11},
  pages   = {4385},
  year    = {2020},
  doi     = {10.1038/s41467-020-17716-1}
}

@article{wang_topological_2021,
  author  = {Wang, Kai and Dutt, Avik and Wojcik, Charles C. and Fan, Shanhui},
  title   = {Topological complex-energy braiding of non-{H}ermitian bands},
  journal = {Nature},
  volume  = {598},
  pages   = {59},
  year    = {2021},
  doi     = {10.1038/s41586-021-03848-x}
}

@article{patil_measuring_2022,
  author  = {Patil, Yogesh S. S. and H{\"o}ller, Judith and Henry, Parker A. and Guria, Chitres and Zhang, Yiming and Jiang, Luyao and Kralj, Nenad and Read, Nicholas and Harris, Jack G. E.},
  title   = {Measuring the knot of non-{H}ermitian degeneracies and non-commuting braids},
  journal = {Nature},
  volume  = {607},
  pages   = {271},
  year    = {2022},
  doi     = {10.1038/s41586-022-04796-w}
}

@article{zhang_observation_2023,
  author  = {Zhang, Qicheng and Li, Yitong and Sun, Huanfa and Liu, Xun and Zhao, Luekai and Feng, Xiling and Fan, Xiying and Qiu, Chunyin},
  title   = {Observation of acoustic non-{H}ermitian {B}loch braids and associated topological phase transitions},
  journal = {Phys. Rev. Lett.},
  volume  = {130},
  pages   = {017201},
  year    = {2023},
  doi     = {10.1103/physrevlett.130.017201}
}

@article{guo_exceptional_2023,
  author  = {Guo, Cui-Xian and Chen, Shu and Ding, Kun and Hu, Haiping},
  title   = {Exceptional non-{A}belian topology in multiband non-{H}ermitian systems},
  journal = {Phys. Rev. Lett.},
  volume  = {130},
  pages   = {157201},
  year    = {2023},
  doi     = {10.1103/physrevlett.130.157201}
}

@article{watson_molecular_1953,
  author  = {Watson, James D. and Crick, Francis H. C.},
  title   = {Molecular Structure of Nucleic Acids: A Structure for Deoxyribose Nucleic Acid},
  journal = {Nature},
  volume  = {171},
  pages   = {737},
  year    = {1953},
  doi     = {10.1038/171737a0}
}

@article{zhirnov_nucleic_2016,
  author  = {Zhirnov, Victor and Zadegan, Reza M. and Sandhu, Gurtej S. and Church, George M. and Hughes, William L.},
  title   = {Nucleic acid memory},
  journal = {Nat. Mater.},
  volume  = {15},
  pages   = {366},
  year    = {2016},
  doi     = {10.1038/nmat4594}
}

@article{church_nextgeneration_2012,
  author  = {Church, George M. and Gao, Yuan and Kosuri, Sriram},
  title   = {Next-Generation Digital Information Storage in {DNA}},
  journal = {Science},
  volume  = {337},
  pages   = {1628},
  year    = {2012},
  doi     = {10.1126/science.1226355}
}

@article{goldman_towards_2013,
  author  = {Goldman, Nick and Bertone, Paul and Chen, Siyuan and Dessimoz, Christophe and LeProust, Emily M. and Sipos, Botond and Birney, Ewan},
  title   = {Towards practical, high-capacity, low-maintenance information storage in synthesized {DNA}},
  journal = {Nature},
  volume  = {494},
  pages   = {77},
  year    = {2013},
  doi     = {10.1038/nature11875}
}

@article{erlich_dna_2017,
  author  = {Erlich, Yaniv and Zielinski, Dina},
  title   = {{DNA} {F}ountain enables a robust and efficient storage architecture},
  journal = {Science},
  volume  = {355},
  pages   = {950},
  year    = {2017},
  doi     = {10.1126/science.aaj2038}
}

@article{ceze_molecular_2019,
  author  = {Ceze, Luis and Nivala, Jeff and Strauss, Karin},
  title   = {Molecular digital data storage using {DNA}},
  journal = {Nat. Rev. Genet.},
  volume  = {20},
  pages   = {456},
  year    = {2019},
  doi     = {10.1038/s41576-019-0125-3}
}

@article{meiser_synthetic_2022,
  author  = {Meiser, Linda C. and Nguyen, Bichlien H. and Chen, Yuan-Jyue and Nivala, Jeff and Strauss, Karin and Ceze, Luis and Grass, Robert N.},
  title   = {Synthetic {DNA} applications in information technology},
  journal = {Nat. Commun.},
  volume  = {13},
  pages   = {352},
  year    = {2022},
  doi     = {10.1038/s41467-021-27846-9}
}

@article{doricchi_emerging_2022,
  author  = {Doricchi, Andrea and others},
  title   = {Emerging approaches to {DNA} data storage: {C}hallenges and prospects},
  journal = {ACS Nano},
  volume  = {16},
  pages   = {17552},
  year    = {2022},
  doi     = {10.1021/acsnano.2c06748}
}

@article{zhang_parallel_2024,
  author  = {Zhang, Cheng and Wu, Ranfeng and Sun, Fajia and Lin, Yisheng and Liang, Yuan and Teng, Jiongjiong and Liu, Na and Ouyang, Qi and Qian, Long and Yan, Hao},
  title   = {Parallel molecular data storage by printing epigenetic bits on {DNA}},
  journal = {Nature},
  volume  = {634},
  pages   = {824},
  year    = {2024},
  doi     = {10.1038/s41586-024-08040-5}
}

@book{murray_mathematical_2004,
  author    = {Murray, James D.},
  title     = {Mathematical Biology I: An Introduction},
  publisher = {Springer},
  address   = {Berlin, Heidelberg},
  year      = {2004}
}

@article{artin_theory_1947,
  author  = {Artin, Emil},
  title   = {Theory of Braids},
  journal = {Ann. Math.},
  volume  = {48},
  pages   = {101},
  year    = {1947},
  doi     = {10.2307/1969218}
}

@book{birman_braids_1974,
  author    = {Birman, Joan S.},
  title     = {Braids, Links, and Mapping Class Groups},
  series    = {Annals of Mathematics Studies},
  number    = {82},
  publisher = {Princeton University Press},
  address   = {Princeton},
  year      = {1974}
}

@book{kassel_braid_2008,
  author    = {Kassel, Christian and Turaev, Vladimir},
  title     = {Braid Groups},
  series    = {Graduate Texts in Mathematics},
  number    = {247},
  publisher = {Springer},
  address   = {New York},
  year      = {2008}
}

@article{alexander_topological_1928,
  author  = {Alexander, James W.},
  title   = {Topological invariants of knots and links},
  journal = {Trans. Amer. Math. Soc.},
  volume  = {30},
  pages   = {275},
  year    = {1928},
  doi     = {10.1090/S0002-9947-1928-1501429-1}
}

@article{kozlovChaosLotkaVolterra2013,
  author  = {Kozlov, Vladimir and Vakulenko, Sergey},
  title   = {On chaos in {L}otka--{V}olterra systems: an analytical approach},
  journal = {Nonlinearity},
  volume  = {26},
  pages   = {2299},
  year    = {2013},
  doi     = {10.1088/0951-7715/26/8/2299}
}

@article{burau_uber_1936,
  author  = {Burau, Werner},
  title   = {{\"U}ber Zopfgruppen und gleichsinnig verdrillte Verkettungen},
  journal = {Abh. Math. Semin. Univ. Hambg.},
  volume  = {11},
  pages   = {179},
  year    = {1936},
  doi     = {10.1007/BF02940722}
}

@article{jones_polynomial_1985,
  author  = {Jones, Vaughan F. R.},
  title   = {A polynomial invariant for knots via von {N}eumann algebras},
  journal = {Bull. Amer. Math. Soc.},
  volume  = {12},
  pages   = {103},
  year    = {1985},
  url     = {https://projecteuclid.org/journals/bulletin-of-the-american-mathematical-society-new-series/volume-12/issue-1/A-polynomial-invariant-for-knots-via-von-Neumann-algebras/bams/1183552338.full}
}

@article{corless_lambertw_1996,
  author  = {Corless, Robert M. and Gonnet, Gaston H. and Hare, David E. G. and Jeffrey, David J. and Knuth, Donald E.},
  title   = {On the {L}ambert{W} function},
  journal = {Adv. Comput. Math.},
  volume  = {5},
  pages   = {329},
  year    = {1996},
  doi     = {10.1007/BF02124750}
}

@article{reichenbachCoexistenceExtinctionStochastic2006,
  author  = {Reichenbach, Tobias and Mobilia, Mauro and Frey, Erwin},
  title   = {Coexistence versus extinction in the stochastic cyclic {L}otka-{V}olterra model},
  journal = {Phys. Rev. E},
  volume  = {74},
  pages   = {051907},
  year    = {2006},
  doi     = {10.1103/PhysRevE.74.051907}
}

@article{kerr_local_2002,
  author  = {Kerr, Benjamin and Riley, Margaret A. and Feldman, Marcus W. and Bohannan, Brendan J. M.},
  title   = {Local dispersal promotes biodiversity in a real-life game of rock--paper--scissors},
  journal = {Nature},
  volume  = {418},
  pages   = {171},
  year    = {2002},
  doi     = {10.1038/nature00823}
}

@article{reichenbach_mobility_2007,
  author  = {Reichenbach, Tobias and Mobilia, Mauro and Frey, Erwin},
  title   = {Mobility promotes and jeopardizes biodiversity in rock--paper--scissors games},
  journal = {Nature},
  volume  = {448},
  pages   = {1046},
  year    = {2007},
  doi     = {10.1038/nature06095}
}

@article{frey_evolutionary_2010,
  author  = {Frey, Erwin},
  title   = {Evolutionary game theory: Theoretical concepts and applications to microbial communities},
  journal = {Physica A},
  volume  = {389},
  pages   = {4265},
  year    = {2010},
  url     = {https://www.sciencedirect.com/science/article/pii/S0378437110001743}
}

@article{lee_topolectrical_2018,
  author  = {Lee, Ching Hua and Imhof, Stefan and Berger, Christian and Bayer, Florian and Brehm, Johannes and Molenkamp, Laurens W. and Kiessling, Tobias and Thomale, Ronny},
  title   = {Topolectrical Circuits},
  journal = {Commun. Phys.},
  volume  = {1},
  pages   = {39},
  year    = {2018},
  doi     = {10.1038/s42005-018-0035-2}
}

@article{imhof_topolectrical_2018,
  author  = {Imhof, Stefan and Berger, Christian and Bayer, Florian and Brehm, Johannes and Molenkamp, Laurens W. and Kiessling, Tobias and Schindler, Frank and Lee, Ching Hua and Greiter, Martin and Neupert, Titus and Thomale, Ronny},
  title   = {Topolectrical-circuit realization of topological corner modes},
  journal = {Nat. Phys.},
  volume  = {14},
  pages   = {925},
  year    = {2018},
  doi     = {10.1038/s41567-018-0246-1}
}

@article{sahin_topolectrical_2025,
  author  = {Sahin, Haydar and Jalil, Mansoor B. A. and Lee, Ching Hua},
  title   = {Topolectrical circuits---{R}ecent experimental advances and developments},
  journal = {APL Electron. Devices},
  volume  = {1},
  pages   = {021503},
  year    = {2025},
  doi     = {10.1063/5.0265293}
}

@article{zhang_electrical_2023,
  author  = {Zhang, Hanxu and Chen, Tian and Li, Linhu and Lee, Ching Hua and Zhang, Xiangdong},
  title   = {Electrical circuit realization of topological switching for the non-Hermitian skin effect},
  journal = {Phys. Rev. B},
  volume  = {107},
  pages   = {085426},
  year    = {2023},
  doi     = {10.1103/PhysRevB.107.085426}
}

@article{kotwal_active_2021,
  author  = {Kotwal, Tejas and Moseley, Fischer and Stegmaier, Alexander and Imhof, Stefan and Brand, Hauke and Kie{\ss}ling, Tobias and Thomale, Ronny and Ronellenfitsch, Henrik and Dunkel, J{\"o}rn},
  title   = {Active topolectrical circuits},
  journal = {Proc. Natl. Acad. Sci. U.S.A.},
  volume  = {118},
  pages   = {e2106411118},
  year    = {2021},
  doi     = {10.1073/pnas.2106411118}
}

@article{hohmann_observation_2023,
  author  = {Hohmann, Hendrik and others},
  title   = {Observation of cnoidal wave localization in nonlinear topolectric circuits},
  journal = {Phys. Rev. Res.},
  volume  = {5},
  pages   = {L012041},
  year    = {2023},
  doi     = {10.1103/physrevresearch.5.l012041}
}

@article{koh_simulation_2022,
  author  = {Koh, Jin Ming and Tai, Tommy and Lee, Ching Hua},
  title   = {Simulation of Interaction-Induced Chiral Topological Dynamics on a Digital Quantum Computer},
  journal = {Phys. Rev. Lett.},
  volume  = {129},
  pages   = {140502},
  year    = {2022},
  doi     = {10.1103/PhysRevLett.129.140502}
}

@article{koh_realization_2024,
  author  = {Koh, Jin Ming and Tai, Tommy and Lee, Ching Hua},
  title   = {Realization of higher-order topological lattices on a quantum computer},
  journal = {Nat. Commun.},
  volume  = {15},
  pages   = {5807},
  year    = {2024},
  doi     = {10.1038/s41467-024-49648-5}
}

@article{moser_three_1975,
  author  = {Moser, J{\"u}rgen},
  title   = {Three integrable {H}amiltonian systems connected with isospectral deformations},
  journal = {Adv. Math.},
  volume  = {16},
  pages   = {197},
  year    = {1975},
  doi     = {10.1016/0001-8708(75)90151-6}
}

    \onecolumngrid
    \appendix

    \newpage
    \pagebreak

    \section*{Supplementary Material}

    \setcounter{figure}{0}
    \renewcommand{\thefigure}{S\arabic{figure}}

This Supplementary Material contains the complete derivations behind the results stated in the main text and condensed in the Methods.

\medskip
\noindent\textbf{Appendix~\ref{A1:hermitian_soliton}} derives the Hermitian propagation law of an isolated soliton, namely the two-site reduction, the logistic propagation, the velocity, the single-site temporal profile and the relation to the Toda lattice (Sec.~\ref{subsection:spinless_soliton_solutions}, Eqs.~(\ref{eqn:logistic_main})--(\ref{eqn:pulse_profile_main}); Methods~\ref{subsec:M-propagation}).

\noindent\textbf{Appendix~\ref{app:nonhermitian_soliton}} derives the curved soliton worldline under non-Hermiticity, namely the exponential amplitude accumulation, the trajectory equation, its implicit and Lambert-$W$ solutions, its limiting regimes and its sensitivity (Sec.~\ref{subsection:non_herm}, Eqs.~(\ref{eqn:NHSE_main})--(\ref{eqn:NH_ODE}); Methods~\ref{subsec:M-NH}).

\noindent\textbf{Appendix~\ref{app:spinful}} treats multi-component systems, namely the operator form of the nH-ALVE, the channel decoupling and component velocities, the explicit $|S|=1/2$, $1$ and $3/2$ constructions, the component-dependent gains, the conditions for stable braiding and the Alexander polynomial from the Burau representation (Secs.~\ref{subsec:nH-ALVE}, \ref{subsec:internal}, \ref{subsection:non_herm}, \ref{subsec:braids}; Eqs.~(\ref{eqn:ALVE}), (\ref{eqn:component_velocity_main}), (\ref{eqn:alex_example}); Methods~\ref{subsec:M-spin}, \ref{subsec:M-imprint}, \ref{subsec:M-readout}).

\noindent\textbf{Appendix~\ref{appendix:protocol}} gives the read-out protocol, namely the digitized read-out, the local background estimate, the memory word, the decoding map and the braid-word reconstruction for $q$ components (Sec.~\ref{subsec:readout}, Eqs.~(\ref{eqn:readout_deviation})--(\ref{eqn:digitized_memory}); Methods~\ref{subsec:M-readout}).

\noindent\textbf{Appendix~\ref{appendix:ageing}} bounds the lattice ageing, namely the linearized transport of the written imprints, the energy bound on non-linear corrections, the multi-component and non-Hermitian extensions and the sufficient conditions for read-out (Sec.~\ref{subsec:signals}, Eq.~(\ref{eqn:ageing_ratio_main}); Methods~\ref{subsec:M-ageing}).

\noindent\textbf{Appendix~\ref{appendix:generation}} traces the origin of the collision imprint, namely the single-soliton wake and its non-Hermitian offset, the spinless collisions, the spin-dependent collision imprint and its sign, the three- and four-strand examples and the non-Hermitian corrections (Secs.~\ref{subsubsec:imprint}, \ref{subsec:signals}; Eq.~(\ref{eqn:sig_scale_main}); Methods~\ref{subsec:M-imprint}).
\medskip

\section{Hermitian soliton propagation from a two-site propagation}
\label{A1:hermitian_soliton}
This appendix derives the propagation law of an isolated soliton in Sec.~\ref{subsection:spinless_soliton_solutions} of the main text (Eqs.~(\ref{eqn:logistic_main})--(\ref{eqn:pulse_profile_main})), of which Methods~\ref{subsec:M-propagation} gives a condensed account. The Hermitian spinless limit corresponds to $|S|=0$ (a single component, $2|S|+1=1$) and $\va{a}=\vb{0}$, so that the field on each lattice site is a scalar amplitude $\psi_n(t)$ and the only remaining nearest-neighbour coupling is $r$. Note that the aim here is not to construct the full inverse-scattering solution of the Volterra chain, which has been comprehensively studied by Moser \cite{moser_three_1975} and Kac \cite{kac_explicitly_1975}, but rather to derive the effective propagation law relevant for the localized initial conditions used in the main text, and to show that the resulting soliton profile has a closed-form description.

\subsection{Scalar Volterra limit of the nH-ALVE}
\label{app:eom}

For a single degree of freedom per site, the state evolution in Eq.~(\ref{eqn:ALVE}) reduces to the nearest-neighbour Hermitian ALVE
\begin{equation}
\dot{\psi}_n = r\,\psi_n\!\left(\psi_{n-1} - \psi_{n+1}\right)
\label{eq:ALVE_scalar}
\end{equation}
where a positive right-moving sign convention is used. Eq.~(\ref{eq:ALVE_scalar}) follows from Eq.~(\ref{eqn:ALVE}) upon setting $|S|=0$ and $\va{a}=\vb{0}$, or equivalently from Eq.~(\ref{eqn:ALVE_scalar}) with $a=0$. The spin matrices then reduce to a scalar absorbed into $r$, and the evolution operator $\vu{H} = \vu{h}^{T}-\vu{h}$ of Eq.~(\ref{eqn:hamiltonian}) (Appendix~\ref{app:vector_eom}) has matrix elements
\begin{equation}
H_{nm} = r\bigl(\delta_{m,n-1} - \delta_{m,n+1}\bigr)
\label{eq:H_scalar}
\end{equation}
so that Eq.~(\ref{eq:ALVE_scalar}) constitutes the Volterra reduction of the full nH-ALVE.

Two properties of Eq.~(\ref{eq:ALVE_scalar}) are central to what follows. The non-linear prefactor $\psi_n$ on the right-hand side ensures that an initially unoccupied site ($\psi_n = 0$) remains unoccupied for all time, such that the background field $\varepsilon > 0$ introduced below is a physical necessity for soliton propagation. In the Hermitian limit ($\vu{H}$ anti-symmetric), Eq.~(\ref{eq:ALVE_scalar}) moreover conserves the Manakov integral $\mathcal{M} = \sum_n \ln \psi_n$ (derived in Appendix~\ref{subsec:sig-single}, Eq.~(\ref{eqn:F-Manakov})), which endows the soliton with a well-defined notion of dynamical stability.

\subsection{Soliton population shock on a uniform background}
\label{app:IC}

We consider a semi-infinite open chain ($n = 1, 2, 3, \ldots$) initialised by a single large excitation on a small uniform background,
\begin{equation}
\psi_n(0) =
\begin{cases}
A & n = 1\\
\varepsilon & n > 1
\end{cases}
\qquad A \gg \varepsilon > 0, ~ \varepsilon \ll 1
\label{eq:IC}
\end{equation}
The condition $A \gg \varepsilon$ ensures that the dynamics are dominated by the solitary excitation rather than by the chaotic interactions that emerge when neighbouring sites carry comparable amplitude. This separation of scales defines the regime in which the soliton description is applicable, and is quantified by the logarithmic ratio $\tau \equiv \ln(A/\varepsilon)$, which we shall use as a shorthand throughout the appendices (the main text writes $\ln(A/\varepsilon)$ explicitly). In practice, with $r$ set to unity, a background of $\varepsilon \lesssim 10^{-4}$ comfortably suffices for solitons of amplitude $A = O(1)$.

\subsection{Logistic propagation from two-site mass conservation}
\label{app:twosite}

Underlying the velocity formula is the local transfer of population from one site to the next, which constitutes an exactly solvable two-site problem. Suppose that at the reference time $t_n$ the peak of the soliton occupies site~$n$, so that the boundary conditions on the front read
\begin{equation}
\psi_n(t_n) = A, \qquad \psi_{n+1}(t_n) = \varepsilon
\label{eq:front_BC}
\end{equation}
During the interval in which population transfers from site~$n$ to site~$n+1$, the sites immediately behind and ahead of the active pair remain at the background level,
\begin{equation}
\psi_{n-1},\;\psi_{n+2} = O(\varepsilon)
\label{eq:far_field}
\end{equation}
so that Eq.~(\ref{eq:ALVE_scalar}) applied to the two active sites yields, to leading order in $\varepsilon/A$,
\begin{align}
\dot{\psi}_n &\simeq -r\,\psi_n\,\psi_{n+1} \label{eq:site_n_decay}\\
\dot{\psi}_{n+1} &\simeq \phantom{-}r\,\psi_n\,\psi_{n+1} \label{eq:site_n1_growth}
\end{align}
A direct consequence of Eqs.~(\ref{eq:site_n_decay})--(\ref{eq:site_n1_growth}) is the conservation of the two-site mass during a single propagation event. Defining
\begin{equation}
M_n \equiv \psi_n + \psi_{n+1}
\label{eq:two_site_mass}
\end{equation}
one obtains
\begin{equation}
\dot{M}_n = \dot{\psi}_n + \dot{\psi}_{n+1} \simeq 0
\label{eq:mass_cons}
\end{equation}
which, together with the boundary conditions in Eq.~(\ref{eq:front_BC}), yields $M_n = A + \varepsilon$.

\begin{figure}[htb]
    \centering
    \includegraphics[width=0.85\linewidth]{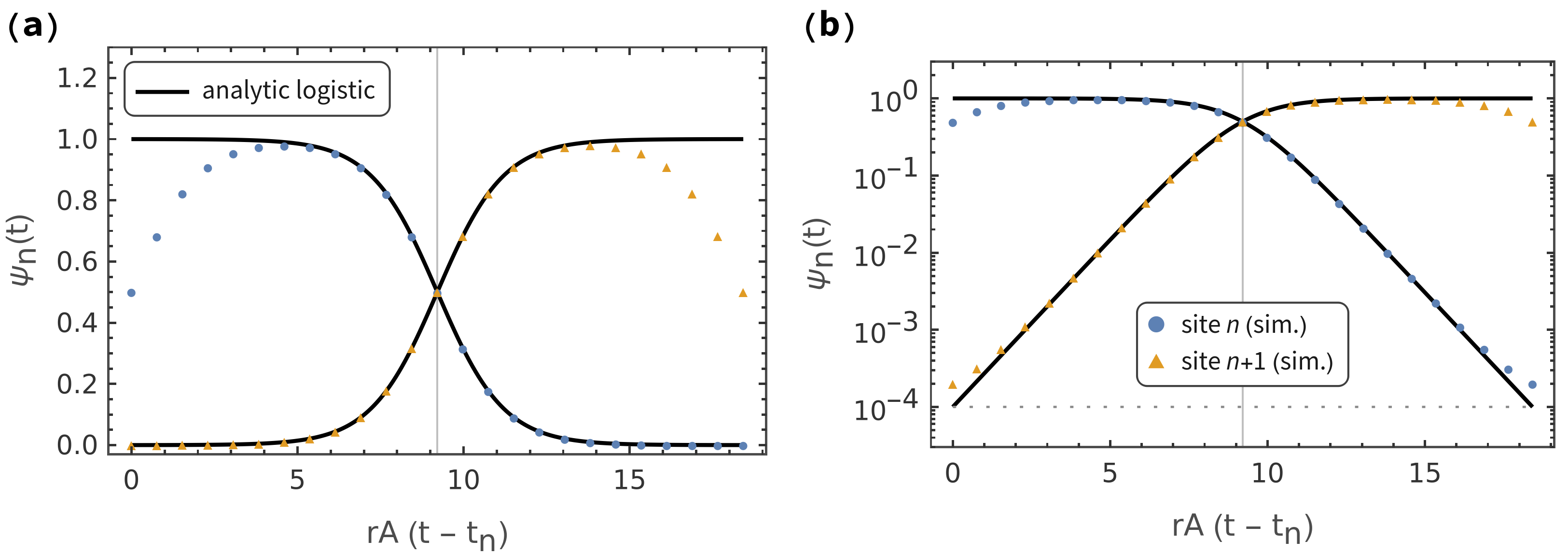}
    \caption{\textbf{The logistic profiles of Eqs.~(\ref{eq:psi_n1_explicit}) and (\ref{eq:psi_n_explicit}) reproduce a simulated two-site propagation.} Scalar Hermitian ALVE (Eq.~(\ref{eq:ALVE_scalar})) with $r=1$, $A=1$, $\varepsilon=10^{-4}$ ($\tau=9.21$) on $N=40$ sites, soliton launched on site 1 according to Eq.~(\ref{eq:IC}); the propagation from site $n=15$ to site $n+1=16$ is shown on (a) linear and (b) logarithmic scales. Markers: simulation (subsampled; circles site $n$, triangles site $n+1$). Lines: Eqs.~(\ref{eq:psi_n_explicit}) and (\ref{eq:psi_n1_explicit}) (black), with the single reference time $t_n$ fixed by the midpoint condition of Eq.~(\ref{eq:propagation_def}), $t_n = t_{\mathrm{cross}}-\Delta t$, and nothing fitted. The vertical line marks the crossing at $rA\,\Delta t = \tau$ (Eq.~(\ref{eq:Delta_t})). Across the propagation proper, spanning four orders of magnitude in amplitude on both sites, the analytic profiles agree with the simulation to $0.24\%$. The departures at the edges of the window are the neighbouring propagations: site $n$ is itself being filled near $rA(t-t_n)=0$ and site $n+1$ is being emptied near $rA(t-t_n)=2\tau$, so that each site carries the amplitude $A$ for a single propagation time, which is the flat-top profile of Eq.~(\ref{eq:pulse_profile}).
    \label{fig:S1}}
\end{figure}

Substituting $\psi_n = M_n - \psi_{n+1}$ into Eq.~(\ref{eq:site_n1_growth}) produces the logistic equation
\begin{equation}
\dot{\psi}_{n+1} = r\,\psi_{n+1}\bigl(M_n - \psi_{n+1}\bigr)
\label{eq:logistic_ODE}
\end{equation}
Its exact solution, subject to $\psi_{n+1}(t_n) = \varepsilon$, is the well-known logistic function \cite{murray_mathematical_2004, drazin_solitons_2002}
\begin{equation}
\psi_{n+1}(t) = \frac{M_n}{1 + \left(\dfrac{M_n}{\varepsilon} - 1\right)\exp\!\bigl[-rM_n(t-t_n)\bigr]}
\label{eq:logistic_exact}
\end{equation}
Inserting $M_n = A + \varepsilon$ yields the explicit expressions
\begin{align}
\psi_{n+1}(t) &= \frac{A + \varepsilon}{1 + \left(\dfrac{A}{\varepsilon}\right)\exp\!\bigl[-r(A+\varepsilon)(t-t_n)\bigr]} \label{eq:psi_n1_explicit}\\[6pt]
\psi_n(t) &= \frac{A + \varepsilon}{1 + \left(\dfrac{\varepsilon}{A}\right)\exp\!\bigl[r(A+\varepsilon)(t-t_n)\bigr]} \label{eq:psi_n_explicit}
\end{align}
where the second expression follows from $\psi_n = M_n - \psi_{n+1}$. These results establish the Fermi--Dirac or logistic character of the local front transfer, in which $\psi_{n+1}$ rises as a sigmoid from~$\varepsilon$ to~$A$ while $\psi_n$ falls from~$A$ to~$\varepsilon$ over the same interval, at the characteristic rate $\gamma \equiv rM_n = r(A + \varepsilon)$. Fig.~\ref{fig:S1} compares Eqs.~(\ref{eq:psi_n1_explicit})--(\ref{eq:psi_n_explicit}) with a direct simulation of Eq.~(\ref{eq:ALVE_scalar}).

\subsection{Soliton velocity from the propagation time}
\label{app:velocity}

The propagation time $\Delta t$ is defined as the moment at which the front is centred between the two sites, i.e.,
\begin{equation}
\psi_n(t_n + \Delta t) = \psi_{n+1}(t_n + \Delta t) = \frac{M_n}{2}
\label{eq:propagation_def}
\end{equation}
Applying Eq.~(\ref{eq:psi_n1_explicit}) to this condition gives
\begin{equation}
\left(\frac{A}{\varepsilon}\right)e^{-r(A+\varepsilon)\,\Delta t} = 1
\label{eq:propagation_condition}
\end{equation}
from which it follows that
\begin{equation}
\Delta t = \frac{\ln(A/\varepsilon)}{r(A + \varepsilon)} = \frac{\tau}{\gamma}
\label{eq:Delta_t}
\end{equation}
Since the soliton advances by one lattice spacing during each transfer event and the process is translationally invariant throughout the lattice, the propagation velocity is
\begin{equation}
\boxed{
v = \frac{1}{\Delta t} = \frac{r(A + \varepsilon)}{\tau} = \frac{Ar}{\tau}\left[1 + O\!\left(\frac{\varepsilon}{A}\right)\right]
}
\label{eq:velocity}
\end{equation}
In the experimentally relevant regime $\varepsilon \ll A$, this reduces to the formula in the main text (Eq.~(\ref{eqn:soliton_velocity})),
\begin{equation}
v \simeq \frac{Ar}{\ln(A/\varepsilon)}
\label{eq:velocity_approx}
\end{equation}

\begin{figure}[htb]
    \centering
    \includegraphics[width=0.5\linewidth]{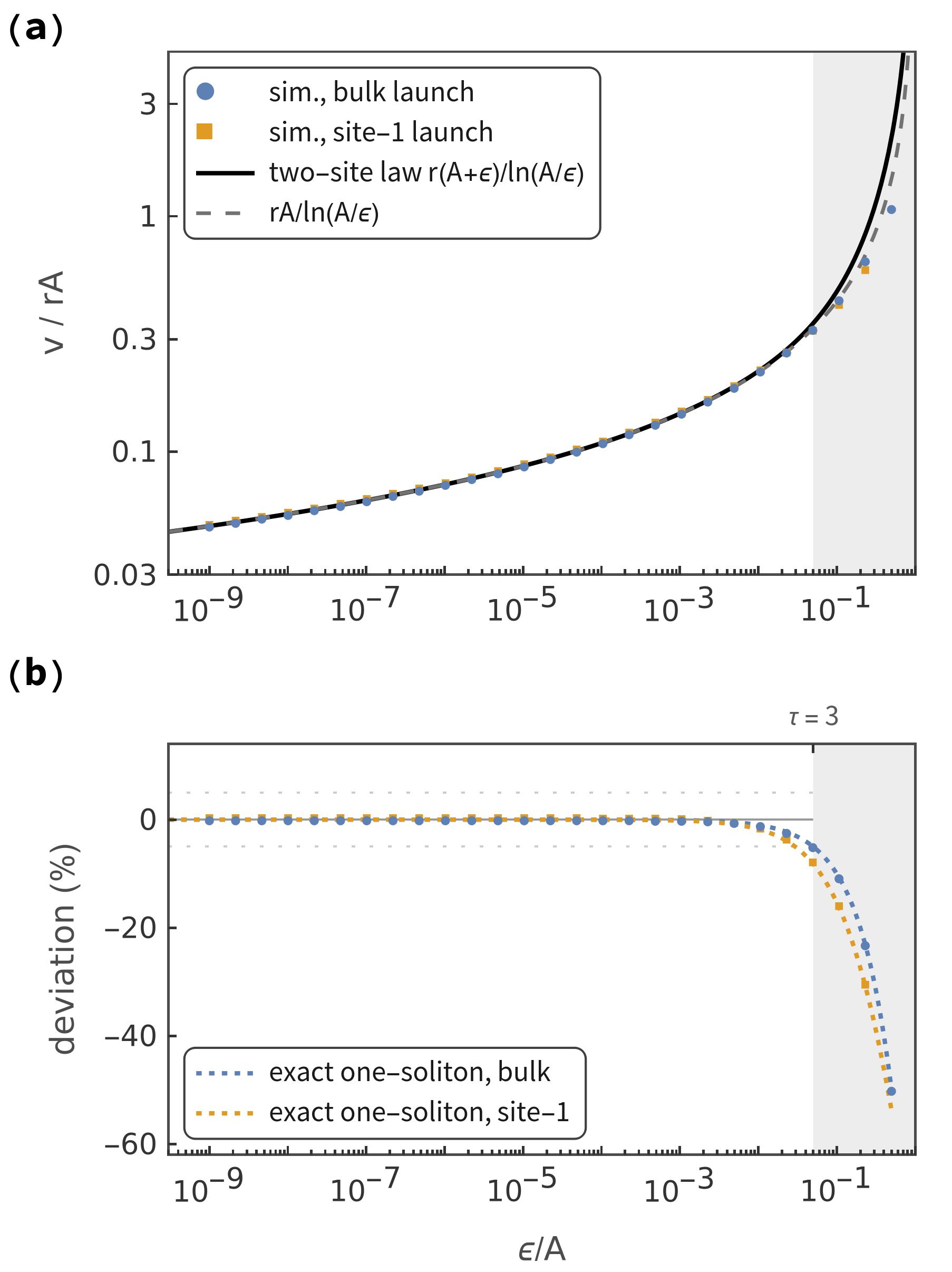}
    \caption{\textbf{The velocity law of Eqs.~(\ref{eq:velocity}) and (\ref{eq:velocity_approx}) holds until the continuum crossover.} Soliton velocity measured from simulations of Eq.~(\ref{eq:ALVE_scalar}) ($r=1$, $A=1$) as the inverse mean propagation time over 25 consecutive bulk propagations, for 27 values of $\varepsilon/A$ between $10^{-9}$ and $0.5$ and two launch protocols: the soliton prepared on site 1 as in Eq.~(\ref{eq:IC}) (orange squares), or prepared in the bulk of the chain (blue circles). \textbf{(a)} $v/rA$ against $\varepsilon/A$, with the two-site law of Eq.~(\ref{eq:velocity}) (solid) and its $A\gg\varepsilon$ form, Eq.~(\ref{eq:velocity_approx}) (dashed). \textbf{(b)} Relative deviation from Eq.~(\ref{eq:velocity}). The velocity is strictly constant in the bulk (spread of propagation times below $3\times10^{-9}$). The deviation stays below $1\%$ for $\varepsilon/A<5\times10^{-3}$ (site-1 launch) or $10^{-2}$ (bulk launch), and reaches $5\%$ at $\varepsilon/A\approx0.03$--$0.05$, i.e.\ $\tau\approx3$ (vertical lines mark $\tau=1,2,3$; shaded: $|\text{deviation}|>5\%$). This is the continuum crossover: once $\tau=O(1)$ the excitation spreads over several sites and the single propagation picture loses accuracy. The dotted curves are the velocities of the exact one-soliton solutions of the Volterra chain~\cite{kac_explicitly_1975,manakov_complete_1975} for the two launch protocols, which pass through every data point; the first-order correction in $\varepsilon/A$ to Eq.~(\ref{eq:velocity}) depends on the launch protocol, whereas the leading law of Eq.~(\ref{eq:velocity_approx}) does not.
    \label{fig:S2}}
\end{figure}

Three physically transparent features emerge from Eq.~(\ref{eq:velocity}), the first being that the soliton velocity increases monotonically with the prepared amplitude~$A$ at fixed~$r$ and~$\varepsilon$, so that higher-amplitude solitons propagate faster, which is the essential ingredient enabling soliton-soliton interactions as discussed in Sec.~\ref{subsection:spinless_soliton_solutions}. The background~$\varepsilon$ enters only through $\tau=\ln(A/\varepsilon)$, indicating that~$\varepsilon$ primarily sets the activation time for the next site rather than the overall rate of the propagation, and the velocity is hence robust to moderate variations in~$\varepsilon$. The identical repetition of the propagation process at every site implies a constant velocity and hence an asymptotically straight worldline in the $(n,t)$ plane, with the continuum trajectory $x_s(t) = x_0 + vt$, whereas curved trajectories require non-Hermiticity, as demonstrated in Appendix~\ref{app:nonhermitian_soliton}. The velocity law is tested against direct simulations over nine orders of magnitude of $\varepsilon/A$ in Fig.~\ref{fig:S2}, which also locates the onset of deviations at the continuum crossover $\tau = O(1)$.

\subsection{Flat-topped pulse profile and its $\mathrm{sech}^2$ limit}
\label{app:logistic}

The exact two-site solutions in Eqs.~(\ref{eq:psi_n1_explicit})--(\ref{eq:psi_n_explicit}) furnish the full temporal profile at each site. The amplitude on site~$n$ rises (via feeding from site~$n-1$, with rise midpoint~$t_n$) and subsequently falls (via feeding into site~$n+1$, with fall midpoint~$t_n+\Delta t$) through two successive logistic processes. Multiplying the corresponding rise and fall factors yields the single-site envelope
\begin{equation}
\psi_n(t) \approx \varepsilon+\frac{A}{\bigl[1+e^{-\gamma(t-t_n)}\bigr]\bigl[1+e^{\gamma(t-t_n-\Delta t)}\bigr]}
\label{eq:pulse_profile}
\end{equation}
which is the profile in the main text (Eq.~(\ref{eqn:pulse_profile_main})). The two midpoints are separated by $\Delta t = \tau/\gamma$, which exceeds the edge width $\gamma^{-1}$ by the large factor $\tau$. The pulse is therefore \emph{flat-topped}, consisting of a logistic rise of width $\gamma^{-1}$, a plateau at height $A$ of duration $\Delta t$, and a mirror-image logistic fall. Its full-width at half-maximum is
\begin{equation}
\Delta t_{\mathrm{FWHM}} = \Delta t\left[1 + O\!\left(\tau^{-1}\right)\right] \approx \frac{\tau}{rA}
\label{eq:FWHM}
\end{equation}
implying that higher-amplitude solitons are not only faster but also temporally narrower, a hallmark of non-linear dispersive balance. Spatially, at any instant essentially a single site carries an $O(A)$ amplitude, such that the soliton is strongly discrete, with a definite lattice position at all times.

\begin{figure}[htb]
    \centering
    \includegraphics[width=0.85\linewidth]{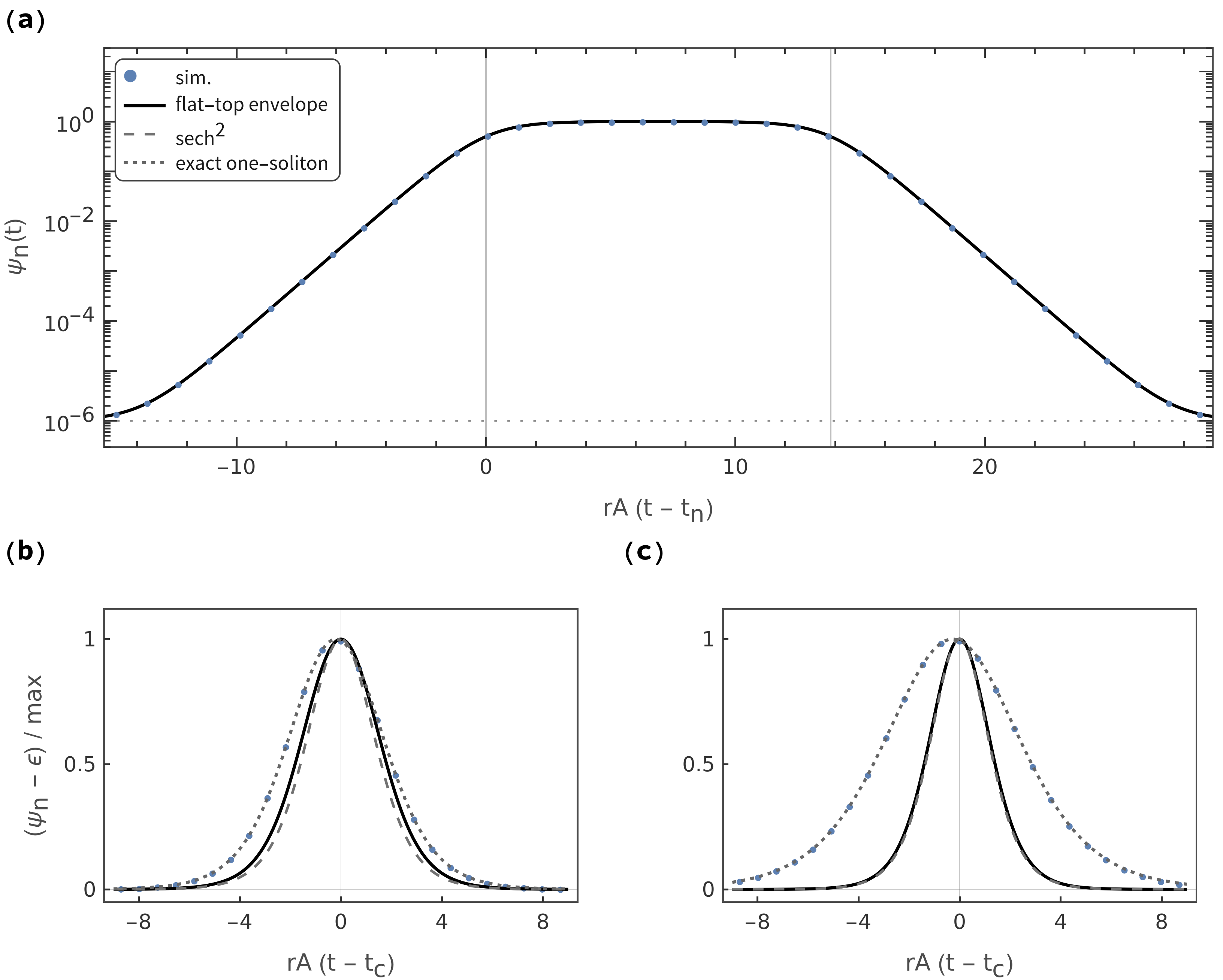}
    \caption{\textbf{The flat-topped profile of Eq.~(\ref{eq:pulse_profile}) is accurate in the strongly discrete regime and rounds into the $\mathrm{sech}^2$ form of Eq.~(\ref{eq:sech_identity}) at the continuum crossover.} Simulations of Eq.~(\ref{eq:ALVE_scalar}) with $r=1$, $A=1$ and the soliton launched on site 1 (Eq.~(\ref{eq:IC})); $t_n$ is fixed by the midpoint condition as in Fig.~\ref{fig:S1}, $\Delta t$ and $\gamma$ are taken from Eq.~(\ref{eq:Delta_t}) and the text, and nothing is fitted. \textbf{(a)} Strongly discrete regime, $\varepsilon/A=10^{-6}$ ($\tau=13.8$), site $n=15$: the simulated profile (markers) and Eq.~(\ref{eq:pulse_profile}) (line) agree to $4\times10^{-5}$ in relative terms over six orders of magnitude in amplitude, including the $\varepsilon$-level tails; the plateau of duration $\Delta t$ (arrow) and the full width at half maximum $0.999\,\Delta t$ confirm Eq.~(\ref{eq:FWHM}). \textbf{(b,c)} Moderate regime, $\varepsilon/A=0.1$ ($\tau=2.3$) and $0.3$ ($\tau=1.2$). Here the excitation extends over several sites and the single-site peak falls below $A$ ($0.54A$ and $0.42A$), so the background-subtracted profiles are shown normalized to their maxima: simulation (markers), Eq.~(\ref{eq:pulse_profile}) (solid), the pure $\mathrm{sech}^2[\gamma(t-t_c)/2]$ form of Eq.~(\ref{eq:sech_identity}) centred at the pulse centre $t_c$ (dashed), and the exact one-soliton profile of the Volterra chain~\cite{kac_explicitly_1975} (dotted). As $\tau$ decreases the pulse becomes rounded and $\mathrm{sech}^2$-like, as anticipated from Eq.~(\ref{eq:sech_identity}), but its width is set by the exact edge rate, which is smaller than $\gamma$ by $20\%$ (b) and $55\%$ (c); the flat-top envelope and the sech$^2$ form of the same $\gamma$ are correspondingly too narrow, and the exact profile interpolates between the two limits. The memory scheme operates in the regime of panel (a).
    \label{fig:S3}}
\end{figure}

The connection to classical soliton theory is recovered in the opposite limit, in which the two logistic midpoints coincide. When this occurs ($\Delta t \to 0$, i.e.\ $\tau = O(1)$), the identity
\begin{equation}
\frac{1}{1+e^{u}} \cdot \frac{1}{1+e^{-u}} = \frac{1}{4}\,\mathrm{sech}^2\!\left(\frac{u}{2}\right)
\label{eq:sech_identity}
\end{equation}
reduces the functional form of Eq.~(\ref{eq:pulse_profile}) to the familiar $\tfrac{A}{4}\,\mathrm{sech}^2[\gamma(t-t_n)/2]$ shape of the Korteweg--de Vries soliton family \cite{drazin_solitons_2002}, consistent with the known continuum limit of the Volterra chain \cite{toda_theory_1989}. Note that this statement concerns the shape only, since as $\tau$ decreases the excitation spreads over several sites, so that the single-site amplitude and width are no longer $A$ and $\gamma^{-1}$ but follow the amplitude--width--speed relations of the exact one-soliton solution of the chain (Fig.~\ref{fig:S3}(b,c)). The memory scheme of the main text operates in the opposite, strongly discrete regime $\tau \gg 1$, where Eq.~(\ref{eq:pulse_profile}) is accurate to better than $10^{-4}$ (Fig.~\ref{fig:S3}(a)) and the strong localization of the soliton sharpens the braiding imprints.

\subsection{propagation sequence and the conserved logarithmic sum}
\label{app:multisite}

Each successive site undergoes the same logistic transfer shifted in time by $\Delta t$, such that the crossover times are
\begin{equation}
t_n = t_1 + (n-1)\,\Delta t = t_1 + (n-1)\,\frac{\tau}{r(A+\varepsilon)}
\label{eq:crossover_times}
\end{equation}
which constitutes a global description of the passage of the soliton through the lattice. In the Hermitian limit, the conserved quantity takes the form
\begin{equation}
\sum_{n=1}^{\infty} \ln\psi_n(t) = \mathrm{const}
\label{eq:log_conservation}
\end{equation}
which is the analogue, for the Hermitian ALVE, of the Toda lattice invariant~\cite{toda_theory_1989}, and which is intentionally broken with the introduction of non-Hermiticity.

\subsection{Relation to the integrable Toda lattice}
\label{app:Toda}

The Hermitian ALVE (Eq.~(\ref{eq:ALVE_scalar})) is related, via the substitution $\psi_n = e^{q_n - q_{n+1}}$, to the Toda lattice~\cite{toda_theory_1989}
\begin{equation}
\ddot{q}_n = r^2\big(e^{q_{n-1} - q_n} - e^{q_n - q_{n+1}}\big)
\label{eq:Toda}
\end{equation}
a celebrated integrable system with exact multi-soliton solutions via inverse scattering~\cite{flaschka_toda_1974}. The introduction of non-Hermiticity ($a \neq 0$) breaks this integrability, since the asymmetric coupling cannot be accommodated. Nevertheless, this description remains accurate whenever the non-Hermiticity acts as a slow modulation in the quasi-static regime on the otherwise integrable dynamics, a condition satisfied when $a \ll r$, as we shall now investigate.

\section{Curved soliton worldlines from non-Hermiticity}
\label{app:nonhermitian_soliton}

This appendix derives the curved soliton trajectories of Sec.~\ref{subsection:non_herm} of the main text (Eqs.~(\ref{eqn:NHSE_main})--(\ref{eqn:NH_ODE})), of which Methods~\ref{subsec:M-NH} gives a condensed account. The central new ingredient is the exponential accumulation of the soliton amplitude as it traverses the lattice, arising from the asymmetric coupling structure. This position-dependent amplitude modifies the soliton velocity and produces curved worldlines, which is the non-linear Lotka--Volterra skin effect of the main text, a temporal, non-linear counterpart of the non-Hermitian skin effect (NHSE).

\subsection{Exponential amplitude accumulation from asymmetric couplings}
\label{app:NHSE_origin}

In the non-Hermitian extension, the evolution operator $\vu{H}$ (Eq.~(\ref{eqn:hamiltonian})) acquires an asymmetry between forward and backward couplings. For the spinless case ($|S| = 0$), this reduces to a non-linear analogue of the paradigmatic Hatano--Nelson model~\cite{hatano_localization_1996,hatano_vortex_1997}, namely
\begin{equation}
H_{nm} = r\,\delta_{m, n-1} - (r - a)\,\delta_{m, n+1}
\label{eq:HN_model}
\end{equation}
where $a$ is the non-Hermiticity parameter. The case $a = 0$ recovers the Hermitian limit (Eq.~(\ref{eq:H_scalar})), while $a \neq 0$ creates an imbalance between the gain each site receives from its left neighbour and the loss it suffers to its right neighbour.

The consequence for the soliton is derived from the two-site reduction of Appendix~\ref{app:twosite}. With the asymmetric couplings of Eq.~(\ref{eq:HN_model}), the propagation equations become
\begin{align}
\dot{\psi}_n &\simeq -(r-a)\,\psi_n\,\psi_{n+1} \label{eq:site_n_decay_NH}\\
\dot{\psi}_{n+1} &\simeq \phantom{-(}r\,\psi_n\,\psi_{n+1} \label{eq:site_n1_growth_NH}
\end{align}
so that the two-site mass $M_n = \psi_n + \psi_{n+1}$ is no longer conserved but obeys
\begin{equation}
\dot{M}_n = a\,\psi_n\,\psi_{n+1} \geq 0
\label{eq:mass_gain}
\end{equation}
Integrating over one propagation using $\int r\,\psi_n\psi_{n+1}\,\dd{t} = \int \dot{\psi}_{n+1}\,\dd{t} \approx A$ (from Eq.~(\ref{eq:site_n1_growth_NH})) gives the per-hop mass gain $\Delta M_n \approx (a/r)A$. Each propagation therefore multiplies the peak amplitude by $(1+a)$ to leading order in $a$. The exact two-site exchange, obtained by dividing Eq.~(\ref{eq:site_n_decay_NH}) by Eq.~(\ref{eq:site_n1_growth_NH}), gives $\mathrm{d}\psi_{n+1}/\mathrm{d}\psi_n = -r/(r-a)$ and hence the factor $r/(r-a) = (1-a)^{-1} = 1 + a + O(a^2)$ per hop. Starting from peak amplitude~$A$ at the initial position, the cumulative effect after $n_s$ sites is
\begin{equation}
A_{\mathrm{eff}}(n_s) = A\,(1+a)^{n_s} \approx A\,e^{\,a\,n_s}
\label{eq:NHSE_amplitude}
\end{equation}
This exponential growth (for $a > 0$) or suppression (for $a < 0$) is visible in Fig.~\ref{fig:2}(g) and is verified quantitatively in Fig.~\ref{fig:S4}(a), which also shows that the exact per-hop factor $(1-a)^{-1}$ is followed once $a\,n_s$ is no longer small. This growth is the direct non-linear counterpart of the exponential boundary accumulation of the linear NHSE \cite{yao_edge_2018,lee_anatomy_2019,okuma_topological_2020}. The same asymmetry-driven amplification acts here on a propagating excitation rather than on static eigenstates, which is why we refer to it as the non-linear Lotka--Volterra skin effect in the main text. Within population dynamics, Eq.~(\ref{eq:NHSE_amplitude}) reflects the fact that asymmetric inter-generational couplings (Fig.~\ref{fig:2}(f)) cause the population carried by the soliton to grow or decay systematically as it propagates through the chain.

\subsection{Trajectory equation from a position-dependent propagation time}
\label{app:NH_trajectory}

The Hermitian velocity law (Eq.~(\ref{eq:velocity})) depends on the soliton amplitude only through the local peak value. In the non-Hermitian case this peak value becomes position-dependent via Eq.~(\ref{eq:NHSE_amplitude}), i.e.,
\begin{equation}
A_{\mathrm{eff}}\big(x_s(t)\big) = A\,e^{\,a\,x_s(t)}
\label{eq:local_amplitude}
\end{equation}
Promoting the Hermitian velocity to an instantaneous velocity by the replacement $A \to A_{\mathrm{eff}}(x_s)$ in the two-site derivation of Appendix~\ref{app:twosite}, the local propagation time (Eq.~(\ref{eq:Delta_t})) becomes
\begin{equation}
\Delta t(x_s) = \frac{\ln\!\bigl(A_{\mathrm{eff}}(x_s)/\varepsilon\bigr)}{r\,A_{\mathrm{eff}}(x_s)} = \frac{a\,x_s + \tau}{r\,A\,e^{a\,x_s}}
\label{eq:Delta_t_NH}
\end{equation}
Identifying the instantaneous velocity with $\dot{x}_s = 1/\Delta t(x_s)$ yields the non-Hermitian trajectory equation
\begin{equation}
\boxed{
\frac{\mathrm{d}x_s}{\mathrm{d}t} = r\,\frac{A\,e^{\,a\,x_s(t)}}{a\,x_s(t) + \tau}
}
\label{eq:NH_trajectory}
\end{equation}
where we have recovered Eq.~(\ref{eqn:NH_ODE}) of the main text.

\subsection{Implicit and Lambert-$W$ solutions of the trajectory}
\label{app:implicit_solution}

Since Equation~(\ref{eq:NH_trajectory}) is separable, it can be rearranged into
\begin{equation}
rA\,\mathrm{d}t = (a\,x_s + \tau)\,e^{-a\,x_s}\,\mathrm{d}x_s
\label{eq:separated_form}
\end{equation}
whose right-hand side admits a closed-form antiderivative. Integrating from the initial condition $(t_0, x_0)$ to $(t, x_s(t))$ and evaluating by parts,
\begin{equation}
\int_{x_0}^{x_s} (a\xi + \tau)\,e^{-a\xi}\,\mathrm{d}\xi = \left[-\left(\xi + \frac{\tau+1}{a}\right)e^{-a\xi}\right]_{x_0}^{x_s}
\label{eq:integral_evaluated}
\end{equation}
one obtains the implicit trajectory
\begin{equation}
\boxed{
\left(x_s + \frac{\tau+1}{a}\right)e^{-a\,x_s} = \left(x_0 + \frac{\tau+1}{a}\right)e^{-a\,x_0} - (t - t_0)\,rA
}
\label{eq:implicit_trajectory}
\end{equation}
An explicit inversion proceeds by defining
\begin{equation}
C(t) \equiv \left(x_0 + \frac{\tau+1}{a}\right)e^{-a\,x_0} - (t - t_0)\,rA
\label{eq:C_of_t}
\end{equation}
setting $\beta = (\tau+1)/a$, and multiplying Eq.~(\ref{eq:implicit_trajectory}) by $-a\,e^{-a\beta}$ to cast it in the canonical form $w\,e^w = z$ with $w = -a(x_s + \beta)$. The result is
\begin{equation}
x_s(t) = \frac{-W_{-1}\!\left(-a\,e^{-(\tau+1)}\,C(t)\right) - \tau - 1}{a}
\label{eq:Lambert_W_solution}
\end{equation}
where $W$ denotes the Lambert-$W$ function~\cite{corless_lambertw_1996}, defined as the inverse of $w \mapsto w\,e^{w}$, i.e.\ $W(z)\,e^{W(z)} = z$. For real $z \in (-1/e, 0)$ this inverse has two real branches, the principal branch $W_0 \geq -1$ and the lower branch $W_{-1} \leq -1$. Since $w = -(a\,x_s + \tau + 1) < -1$ for every physical position ($a\,x_s + \tau > 0$), the lower branch $W_{-1}$ is the one that reproduces the initial condition $x_s(t_0) = x_0$ and evolves continuously from it, as indicated in Eq.~(\ref{eq:Lambert_W_solution}). For $a > 0$ the argument of $W_{-1}$ tends to $0^-$ as $C(t) \to 0$, where $x_s \to \infty$, such that the solution reaches infinity in the finite time $t^* = t_0 + C(t_0)/(rA)$, which is the super-exponential regime (iii) of Appendix~\ref{app:limits}. For $a < 0$ the argument reaches the branch point $-1/e$ exactly when $a\,x_s + \tau = 0$, i.e.\ when the decaying soliton has reached the background level and Eq.~(\ref{eq:NH_trajectory}) ceases to apply, and the solution is compared with simulations in Fig.~\ref{fig:S4}(b).

\subsection{Three regimes of the trajectory and their crossover}
\label{app:limits}

Three analytically tractable limits characterise the trajectory, which we now discuss in turn.

\emph{(i) Hermitian recovery} ($a \to 0$). Taking $a \to 0$ in Eq.~(\ref{eq:NH_trajectory}) recovers $\dot{x}_s \to rA/\tau = v_0$, so that the straight worldline $x_s(t) = x_0 + v_0 t$ is recovered.

\emph{(ii) Early times} ($a\,x_s \ll \tau$). Here the denominator is $\approx \tau$, so that $\dot{x}_s \approx v_0\,e^{a x_s}$, and while $a\,x_s \ll 1$ the exponential factor is also $\approx 1$ and the worldline is straight with velocity $v_0$. Beyond a distance of order $1/a$, however, the velocity grows exponentially with position, which is the curvature visible in Fig.~\ref{fig:2}(g).

\emph{(iii) Late times} ($a\,x_s \gg \tau$). The denominator is dominated by $a\,x_s$, giving
\begin{equation}
\dot{x}_s \approx \frac{rA}{a\,x_s}\,e^{a\,x_s}
\label{eq:late_time}
\end{equation}
Evidently, the exponential growth in the numerator overwhelms the linear growth in the denominator, giving rise to a super-exponential acceleration.

The transition between regimes~(ii) and~(iii) occurs at a characteristic position
\begin{equation}
x_{\mathrm{cross}} \sim \frac{\tau}{a} = \frac{1}{a}\ln\!\left(\frac{A}{\varepsilon}\right)
\label{eq:crossover}
\end{equation}
at which the non-Hermitian gain becomes comparable to the initial amplitude ratio, and which evaluates to $x_{\mathrm{cross}} \sim 92$ sites for typical parameters ($A = 1$, $\varepsilon = 10^{-4}$, $a = 0.1$).

That the soliton monotonically accelerates is confirmed by differentiating Eq.~(\ref{eq:NH_trajectory}), which gives
\begin{equation}
\frac{\mathrm{d}\dot{x}_s}{\mathrm{d}x_s} = a\,rA\,e^{a\,x_s}\,\frac{a\,x_s + \tau - 1}{(a\,x_s + \tau)^2}
\label{eq:acceleration}
\end{equation}
For $\tau > 1$, which is the relevant regime, the right-hand side is positive for all $x_s > 0$.

\subsection{Sensitivity to $a$ and regime of validity}
\label{app:sensitivity}

The trajectory equation~\ref{eq:NH_trajectory} inherits a pronounced sensitivity to~$a$ and~$\varepsilon$ from the exponential factor, a characteristic feature of non-Hermitian systems. Differentiating with respect to~$a$ at fixed~$x_s$ yields
\begin{equation}
\frac{\delta \dot{x}_s}{\dot{x}_s} \approx x_s\,\delta a - \frac{x_s\,\delta a}{a x_s + \tau}
\label{eq:sensitivity_a}
\end{equation}
so that the sensitivity grows linearly with position in the regime $a x_s \gg \tau$, which is reminiscent of the inherent sensitivity of the NHSE to boundary conditions and finite-size effects~\cite{okuma_topological_2020,zhang_correspondence_2020}. The background~$\varepsilon$, by contrast, enters only logarithmically, rendering the velocity robust to moderate variations.

\begin{figure}[htb]
    \centering
    \includegraphics[width=\linewidth]{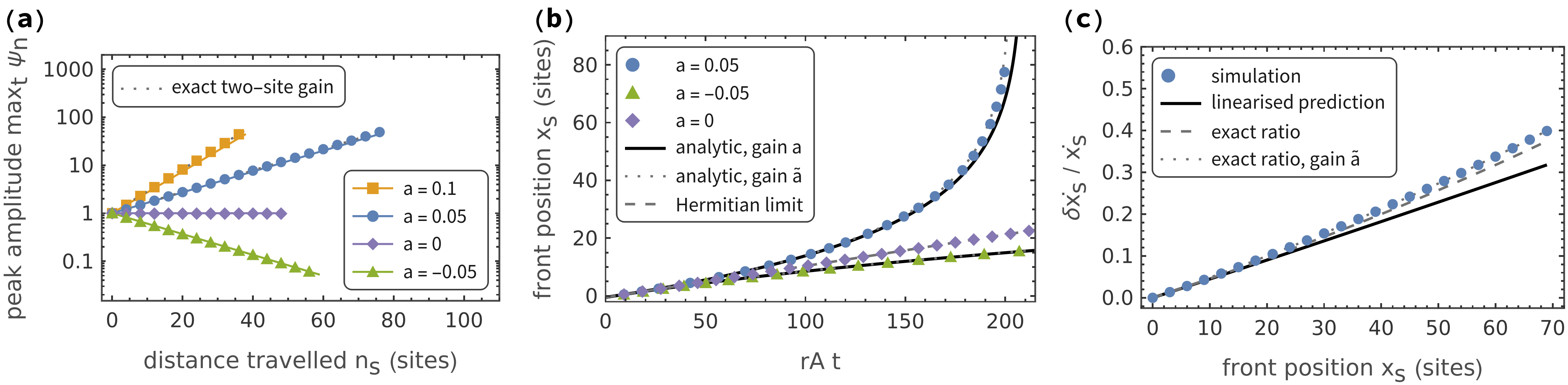}
    \caption{\textbf{Simulations follow the non-Hermitian amplitude law (Eq.~(\ref{eq:NHSE_amplitude})), the Lambert-$W$ trajectory (Eqs.~(\ref{eq:implicit_trajectory}) and (\ref{eq:Lambert_W_solution})) and the predicted sensitivity to $a$ (Eq.~(\ref{eq:sensitivity_a})).} Simulations of the scalar nH-ALVE, Eq.~(\ref{eq:HN_model}) with $r=1$, $A=1$ and $\varepsilon=10^{-4}$ ($\tau=9.21$), soliton launched on site 1. \textbf{(a)} Peak amplitude on each site against the distance travelled, for $a=0.1$, $0.05$ and $-0.05$ (markers, every third site), with Eq.~(\ref{eq:NHSE_amplitude}) (solid) and the exact two-site factor $A(1-a)^{-n_s}$ (dashed). The measured per-hop logarithmic gain is $0.0515$ for $a=0.05$ and $0.106$ for $a=0.1$, within $0.5\%$ of $-\ln(1-a)$; the leading-order law $e^{a n_s}$ falls $10\%$ below the simulation after 77 sites at $a=0.05$, an $O(a^2 n_s)$ effect. \textbf{(b)} Front position $x_s(t)$ (the front sits halfway between two sites at each propagation, so that $x_s = k - 1/2$ at the $k$-th propagation and $x_0=-1/2$ for the prepared state) against $rAt$ for $a=0.05$, $-0.05$ and $0$ (markers), with the Lambert-$W$ solution of Eq.~(\ref{eq:Lambert_W_solution}) on the branch $W_{-1}$ (solid), the same solution with the exact per-hop gain $a\to\tilde a\equiv-\ln(1-a)$ (dotted) and the Hermitian straight line $x_0+v_0 t$ (dashed). The arrival time at $x_s = 77.5$ is predicted to $1.7\%$ (solid) and $0.5\%$ (dotted); for $a=0.05$ the solution diverges at the finite time $rAt^* = 209$, and the Hermitian run has $v = 0.10856$ against $v_0 = rA/\tau = 0.10857$. \textbf{(c)} Fractional change of the instantaneous velocity at fixed position when $a=0.05$ is changed by $\delta a=0.005$ (markers), compared with the linearised prediction of Eq.~(\ref{eq:sensitivity_a}) (solid), the exact ratio of the velocities from Eq.~(\ref{eq:NH_trajectory}) (dashed) and the same with $a\to\tilde a$ (dotted). The linear growth of the sensitivity with position is reproduced; the shortfall of the linearised prediction (10\% at $x_s=20$, 25\% at $x_s=70$) is the expected $O((x_s\delta a)^2)$ linearisation error together with the $O(a)$ correction to the per-hop gain.
    \label{fig:S4}}
\end{figure}

The effective trajectory equation is reliable provided that the soliton remains well localized ($A_{\mathrm{eff}} \gg \varepsilon$), that the lattice is sufficiently large for boundary effects to be negligible, and that the non-Hermiticity satisfies $a \ll r$ so that the amplitude changes slowly over each hopping event. Fig.~\ref{fig:S4} tests the amplitude law (Eq.~(\ref{eq:NHSE_amplitude})), the trajectory (Eqs.~(\ref{eq:implicit_trajectory}) and (\ref{eq:Lambert_W_solution})) and the sensitivity (Eq.~(\ref{eq:sensitivity_a})) against direct simulations.

\section{Soliton strands and braid generators from internal components}
\label{app:spinful}

This appendix supports the multi-component model of Sec.~\ref{subsec:nH-ALVE} and the component-resolved propagation of Sec.~\ref{subsec:internal} (Eqs.~(\ref{eqn:ALVE}) and (\ref{eqn:component_velocity_main})), and supplies the braid-group machinery used in Sec.~\ref{subsec:braids}. While the preceding two appendices treated the single-component limit $|S| = 0$, in which each lattice site hosts a single scalar amplitude, we now develop the analytic theory for soliton propagation in the presence of internal degrees of freedom ($|S|>0$). We do so first in the Hermitian limit and then with non-Hermiticity, with the results underpinning the braiding dynamics of Sec.~\ref{subsec:braids}.

\subsection{Operator form of the nH-ALVE}
\label{app:vector_eom}

For $|S| > 0$, each lattice site~$n$ carries a $(2|S|+1)$-component state vector $\bm{\psi}_n(t)$ with components $\psi_{n,\alpha}$ ($\alpha = 1, \ldots, 2|S|+1$). The nH-ALVE of the main text (Eq.~(\ref{eqn:ALVE})) reads, in component-resolved form,
\begin{equation}
\dot{\psi}_{n,\alpha} = \psi_{n,\alpha} \sum_{\beta} \Bigl[
r\,(\va{d}\cdot\hat{\va{S}})_{\alpha\beta}\,\psi_{n-1,\beta}
- r\,\bigl((\va{d}-\va{a})\cdot\hat{\va{S}}\bigr)_{\alpha\beta}\,\psi_{n+1,\beta}
\Bigr]
\label{eq:spinful_eom}
\end{equation}
where $(\va{d}\cdot\hat{\va{S}})_{\alpha\beta}$ denotes the $(\alpha,\beta)$ matrix element of the spin coupling and the sum over~$\beta$ runs from~$1$ to~$2|S|+1$. Since it is convenient to collect all couplings into a single evolution operator, we write $\dot{\psi}_{n,\alpha} = \psi_{n,\alpha}[\vu{H}\bm{\psi}]_{n,\alpha}$ with $[\vu{H}\bm{\psi}]_{n,\alpha} \equiv \sum_{m,\beta} H^{(\alpha\beta)}_{nm}\psi_{m,\beta}$, where the real $N(2|S|+1) \times N(2|S|+1)$ matrix $\vu{H}$ has the block structure
\begin{equation} \label{eqn:hamiltonian}
    \vu{H} = \vu{h}^{T} \otimes [\va{d} \cdot \hat{\va{S}}] - \vu{h} \otimes [(\va{d}-\va{a}) \cdot \hat{\va{S}}]
\end{equation}
where $\vu{h}$ is the $N \times N$ uni-directional hopping matrix with entries $h_{n,n+1} = r$ and zero otherwise. Physically, $\vu{h}^{T}$ feeds each site from its left neighbour with the full coupling $\va{d}\cdot\hat{\va{S}}$, while $\vu{h}$ drains it into its right neighbour with the depleted coupling $(\va{d}-\va{a})\cdot\hat{\va{S}}$. In the Hermitian limit $\va{a} = \vb{0}$, the forward and backward couplings are both given by $\va{d}\cdot\hat{\va{S}}$, $\vu{H} = (\vu{h}^T - \vu{h}) \otimes [\va{d}\cdot\hat{\va{S}}]$ is real anti-symmetric, and Eq.~(\ref{eq:spinful_eom}) conserves the component-wise Manakov integrals $\mathcal{M}_\alpha = \sum_n \ln\psi_{n,\alpha}$. Taking the logarithmic derivative and summing over $n$, the right-hand side telescopes for each fixed $\beta$, exactly as in the scalar case (cf.\ Appendix~\ref{subsec:sig-single}).

Equation~(\ref{eq:spinful_eom}) differs from the scalar case in the structure of its couplings. While the multiplicative prefactor remains the local amplitude $\psi_{n,\alpha}$ of the component being evolved, preserving the property that initially unoccupied channels remain empty, the coupling to neighbouring sites now involves the matrix $\va{d}\cdot\hat{\va{S}}$, which generically mixes the internal components. As such, a soliton initialised in a single spin channel can generate population in other channels during propagation.

\subsection{Component-resolved velocities from channel decoupling}
\label{app:diagonal}
\label{app:component_velocity}

Analytic progress requires identifying the regime in which the spin channels decouple to leading order. Note that this decoupling takes place in the component basis, being a consequence of the multiplicative structure of Eq.~(\ref{eq:spinful_eom}) rather than of the eigenvalues of $\va{d}\cdot\hat{\va{S}}$. Consider a soliton of amplitude $A_\alpha$ prepared in component $\alpha$, with every other component at the background level $\varepsilon$. Taking the logarithmic derivative of Eq.~(\ref{eq:spinful_eom}) for a component $\beta \neq \alpha$ (Hermitian limit),
\begin{equation}
\dv{t}\ln\psi_{n,\beta} = r\sum_{\gamma}(\va{d}\cdot\hat{\va{S}})_{\beta\gamma}\bigl(\psi_{n-1,\gamma}-\psi_{n+1,\gamma}\bigr)
\label{eq:log_drive_beta}
\end{equation}
shows that an unoccupied component can only grow by the exponential of the time-integrated drive it receives. The drive from the soliton, $r(\va{d}\cdot\hat{\va{S}})_{\beta\alpha}(\psi_{n-1,\alpha}-\psi_{n+1,\alpha})$, is positive while the soliton occupies site $n-1$ and negative while it occupies site $n+1$. Each phase lasts one site propagation time, $\Delta t_\alpha = \ln(A_\alpha/\varepsilon)/[r (\va{d}\cdot\hat{\va{S}})_{\alpha\alpha} A_\alpha]$ by Eq.~(\ref{eq:Delta_t}), so that the integrated drive first rises to
\begin{equation}
\kappa_{\beta\alpha} \equiv r\,(\va{d}\cdot\hat{\va{S}})_{\beta\alpha}\,A_\alpha\,\Delta t_\alpha = \frac{(\va{d}\cdot\hat{\va{S}})_{\beta\alpha}}{(\va{d}\cdot\hat{\va{S}})_{\alpha\alpha}}\,\ln\frac{A_\alpha}{\varepsilon}
\label{eq:excursion_exponent}
\end{equation}
and then returns to zero. Component $\beta$ therefore undergoes a transient excursion from $\varepsilon$ up to $\varepsilon\,e^{\kappa_{\beta\alpha}}$ and back, which is the intra-generational dynamics of Fig.~\ref{fig:2}(d,e), and the background of the unoccupied component is restored once the soliton has passed. The soliton itself remains in component $\alpha$ and obeys the scalar ALVE with $r$ replaced by the diagonal element $r(\va{d}\cdot\hat{\va{S}})_{\alpha\alpha}$,
\begin{equation}
\dot{\psi}_{n,\alpha} \simeq r\,(\va{d}\cdot\hat{\va{S}})_{\alpha\alpha}\,\psi_{n,\alpha}\bigl(\psi_{n-1,\alpha} - \psi_{n+1,\alpha}\bigr)
\label{eq:diagonal_ALVE}
\end{equation}
up to the $O(\varepsilon e^{\kappa_{\beta\alpha}}/A_\alpha)$ feedback of the transient excursion. For $\va{d} = (d_x,0,d_z)^T$ in the standard angular-momentum representation, $(\va{d}\cdot\hat{\va{S}})_{\alpha\alpha} = d_z m_\alpha$ with $m_\alpha$ the spin projection of component $\alpha$, and the only non-zero off-diagonal elements are $d_x(\hat{S}_x)_{\beta\alpha}$ between adjacent components. The decoupling is therefore controlled by the ratio $d_x/d_z$, since the excursion exponent is $\kappa \simeq (d_x/d_z)\ln(A_\alpha/\varepsilon)$ up to the $O(1)$ matrix elements of $\hat{S}_x$, and the channels decouple while $d_x \lesssim d_z$. For $d_x \gtrsim d_z$ the excursion reaches the soliton amplitude, $\varepsilon e^{\kappa} \gtrsim A_\alpha$, and a soliton in one component continuously excites its neighbours, which is the regime in which collisions become drastically inelastic. Numerically, for $|S| = 1/2$, $A = 1$, $\varepsilon = 10^{-5}$ and $d_z = 0.2$, a spin-up soliton propagates at $v = 0.0174$, $0.0174$ and $0.0179$ for $d_x = 0.05$, $0.1$ and $0.2$ respectively, against $r d_z A/\ln(A/\varepsilon) = 0.0174$, while the maximal spin-down excursion is $1.8\times10^{-4}$, $3.2\times10^{-3}$ and $0.50$, in agreement with $\varepsilon e^{\kappa} = \varepsilon (A/\varepsilon)^{d_x/d_z}$ (to within a factor of two for the largest excursion, where the drive saturates).

Applying the two-site logistic analysis of Appendix~\ref{app:twosite} to the decoupled channel, Eq.~(\ref{eq:diagonal_ALVE}), one obtains the velocity of a soliton in component~$\alpha$ as
\begin{equation}
v_\alpha = \frac{r\,d_z\,m_\alpha\,A_\alpha}{\ln(A_\alpha/\varepsilon)}
\label{eq:component_velocity}
\end{equation}
where $A_\alpha = \psi_{n_0,\alpha}(0)$ is the amplitude prepared in component~$\alpha$ at the launch site $n_0$, which is Eq.~(\ref{eqn:component_velocity_main}) of the main text. Distinct components generically propagate at different velocities, since both~$m_\alpha$ and~$A_\alpha$ may differ between components, and this velocity mismatch is the fundamental mechanism that enables solitons carrying different internal labels to meet and interact. Since components with negative spin projection~$m_\alpha < 0$ support left-moving solitons while positive projections yield right-moving ones, the propagation direction is set by the component.

This decoupling is an approximation that is valid between soliton--soliton interactions, when the population in each channel is dominated by a single peak well separated from the background. At collision points, where two solitons occupy the same or adjacent sites, the off-diagonal elements of $\va{d}\cdot\hat{\va{S}}$ mediate inter-channel population transfer, which breaks this decoupling and is responsible for the inelastic scattering observed in Fig.~\ref{fig:3}(b) of the main text.

\subsection{Counter-propagating strands for $|S| = 1/2$}
\label{app:spin_half}

As the simplest example with internal components, consider $|S| = 1/2$, where each site hosts a two-component population vector $\bm{\psi}_n = (\psi_{n,\uparrow}, \psi_{n,\downarrow})^T$ and the spin operators are the Pauli matrices $\hat{\va{S}} \equiv \va{\boldsymbol{\sigma}}$. With $\va{d} = (d_x, 0, d_z)^T$ (recalling from the main text that $d_y = 0$), the coupling matrix is
\begin{equation}
\va{d}\cdot\va{\boldsymbol{\sigma}} = d_x\,\sigma_x + d_z\,\sigma_z
= \begin{pmatrix} d_z & d_x \\ d_x & -d_z \end{pmatrix}
\label{eq:d_dot_sigma}
\end{equation}
with diagonal elements $\pm d_z$ (spin projections $m_\uparrow = +1$ and $m_\downarrow = -1$ in the Pauli convention) and eigenvalues
\begin{equation}
\lambda_\pm = \pm\sqrt{d_x^2 + d_z^2} \equiv \pm|\va{d}|
\label{eq:eigenvalues_half}
\end{equation}
The two spin channels decouple in the component basis to leading order, with effective couplings $r_\uparrow = r d_z$ and $r_\downarrow = -r d_z$. The soliton velocities in the two channels are
\begin{equation}
v_{\uparrow,\downarrow} = \pm\frac{r\,d_z\,A_{\uparrow,\downarrow}}{\ln(A_{\uparrow,\downarrow}/\varepsilon)}
\label{eq:velocity_half}
\end{equation}
where the opposite signs indicate counter-propagation.

The off-diagonal element~$d_x$ becomes essential during soliton--soliton interactions, even though its net effect vanishes during free propagation, where it produces only the transient excursion of Eq.~(\ref{eq:excursion_exponent}). At the collision point, the off-diagonal coupling becomes pronounced and mediates a transfer of population between spin channels, which is the microscopic origin of the asymmetric scattering observed in Fig.~\ref{fig:3}(b), where the initial and final spin configurations differ.

\subsection{Braid generators for $|S| = 1$ and $|S| = 3/2$}
\label{app:higher_spin}

For $|S| = 1$ with $\va{d} = (d_x, 0, d_z)^T$, the coupling matrix (constructed from the spin-1 matrices in Eq.~(\ref{eqn:spin_1_matrix})) takes the form
\begin{equation}
\va{d}\cdot\hat{\va{S}}\big|_{|S|=1} = \frac{d_x}{\sqrt{2}}\begin{pmatrix} 0 & 1 & 0 \\ 1 & 0 & 1 \\ 0 & 1 & 0 \end{pmatrix} + d_z\begin{pmatrix} 1 & 0 & 0 \\ 0 & 0 & 0 \\ 0 & 0 & -1 \end{pmatrix}
\label{eq:dS_spin1}
\end{equation}
with diagonal elements $d_z m_\alpha = d_z, 0, -d_z$ for the components $(1,0,0)$, $(0,1,0)$ and $(0,0,1)$. The $m = 0$ component carries zero diagonal coupling and therefore does not propagate by itself. It moves only through its spin-flip coupling to the two outer components, and it is coupled to both of them, which is why it serves as the natural read-out channel in Fig.~\ref{fig:5}. The $m = \pm1$ components support counter-propagating solitons as in the $|S|=1/2$ case, but the system now has three internal components and thus two independent crossing types. These two generators correspond to the braid group~$B_3$, matching the braiding notation ($A/a$ and $B/b$ crossings) used in Fig.~\ref{fig:5} of the main text.

For $|S| = 3/2$, the spin matrices in the standard angular momentum representation are
\begin{equation} \label{eqn:spin_3/2_matrix}
\begin{split}
        &\hat{S}_x=\frac{1}{2}\mqty(
    0 & \sqrt{3} & 0 & 0\\
    \sqrt{3} & 0 & 2 & 0\\
    0 & 2 & 0 & \sqrt{3}\\
    0 & 0 & \sqrt{3} & 0\\) \hspace{13pt}
        \hat{S}_y=\frac{i}{2}\mqty(
    0 & -\sqrt{3} & 0 & 0\\
    \sqrt{3} & 0 & -2 & 0\\
    0 & 2 & 0 & -\sqrt{3}\\
    0 & 0 & \sqrt{3} & 0\\)   \\
        &\hspace{55pt}\hat{S}_z=\frac{1}{2}\mqty(
    3 & 0 & 0 & 0\\
    0 & 1 & 0 & 0\\
    0 & 0 & -1 & 0\\
    0 & 0 & 0 & -3\\)
\end{split}
\end{equation}
so that four distinct diagonal couplings $d_z m_\alpha$ with $m_\alpha = \pm 3/2, \pm 1/2$ arise and correspondingly four soliton channels. Three independent generators of the braid group~$B_4$ are available, corresponding to the $A/a$, $B/b$, and $C/c$ crossings in Fig.~\ref{fig:6}. Generically, for spin~$|S|$ there are $2|S|+1$ soliton strands and $2|S|$ independent crossing types, generating the braid group $B_{2|S|+1}$, which is the algebraic structure exploited in Sec.~\ref{subsec:braids} of the main text to construct topological invariants from the soliton dynamics.

Crucially, only a few generic properties of the spin matrices actually enter this construction. The number of components $q = 2|S|+1$ sets the number of strands, while the tridiagonal structure of $\hat{S}_x$ restricts the spin-flip coupling to adjacent components. Every collision is hence an elementary crossing $\sigma_i^{\pm 1}$ between adjacent strands rather than an arbitrary permutation, which is what makes the recorded word an element of $B_q$. The distinct diagonal entries of $\hat{S}_z$ provide the velocity mismatch of Eq.~(\ref{eq:component_velocity}), whereas the particular values of the off-diagonal matrix elements of $\hat{S}_x$ (for instance $\sqrt{3}/2$ and $1$ for $|S| = 3/2$) affect the magnitudes of the imprints through the excursion exponent of Eq.~(\ref{eq:excursion_exponent}), but not the braid word. Any family of $q \times q$ matrices sharing these properties would therefore generate the same algebraic structure, the angular-momentum representation being simply a standard and convenient choice.

\subsection{Component-dependent gains from non-Hermiticity}
\label{app:NH_spinful}

Introducing non-Hermiticity via $\va{a} \neq \vb{0}$ modifies the backward coupling from $\va{d}\cdot\hat{\va{S}}$ to $(\va{d} - \va{a})\cdot\hat{\va{S}}$. In the decoupled regime of Appendix~\ref{app:component_velocity}, the asymmetry experienced by component~$\alpha$ is governed by the diagonal matrix elements in the component basis, i.e., the component is fed with coupling $r(\va{d}\cdot\hat{\va{S}})_{\alpha\alpha} = r\,d_z m_\alpha$ and depleted with coupling $r\bigl((\va{d}-\va{a})\cdot\hat{\va{S}}\bigr)_{\alpha\alpha} = r\,(d_z - a_z)\,m_\alpha$. Repeating the two-site mass balance of Appendix~\ref{app:NHSE_origin} channel by channel, each propagation multiplies the peak amplitude of a right-moving component ($m_\alpha > 0$) by the ratio of feeding to depletion coupling, $d_z/(d_z - a_z)$, and that of a left-moving component ($m_\alpha < 0$), for which the roles of the two couplings are interchanged, by $(d_z - a_z)/d_z$. To leading order in $a_z/d_z$ the per-site logarithmic gain is therefore
\begin{equation}
g_\alpha = \mathrm{sign}(m_\alpha)\,\frac{a_z}{d_z}
\label{eq:g_alpha}
\end{equation}
which is opposite for counter-propagating components. The effective peak amplitude after the soliton has travelled a distance $s_\alpha$ along its direction of motion is then
\begin{equation}
A_{\alpha,\mathrm{eff}}(s_\alpha) = A_\alpha\,e^{g_\alpha\,s_\alpha}
\label{eq:multiband_amp}
\end{equation}
The trajectory equation for each spin component follows by promoting the scalar non-Hermitian result (Eq.~(\ref{eq:NH_trajectory})) to include the component-dependent coupling and gain, such that
\begin{equation}
\boxed{
\frac{\mathrm{d}s_\alpha}{\mathrm{d}t} = r\,d_z|m_\alpha|\,\frac{A_\alpha\,e^{\,g_\alpha\,s_\alpha(t)}}{g_\alpha\,s_\alpha(t) + \ln(A_\alpha/\varepsilon)}
}
\label{eq:multiband_trajectory}
\end{equation}
with propagation direction $\mathrm{sign}(m_\alpha)$. Between interactions, this constitutes a system of $2|S|+1$ decoupled ODEs of the same separable form as Eq.~(\ref{eq:NH_trajectory}). Each therefore admits the same implicit solution (Eq.~(\ref{eq:implicit_trajectory})) and Lambert-$W$ inversion (Eq.~(\ref{eq:Lambert_W_solution})), with the replacements $r \to r\,d_z|m_\alpha|$, $A \to A_\alpha$, and $a \to g_\alpha$.

For $|S| = 1/2$ with $\va{a} = (a_x, 0, a_z)^T$, Eq.~(\ref{eq:g_alpha}) gives $g_\uparrow = a_z/d_z$ and $g_\downarrow = -a_z/d_z$, as can be read off directly from Eqs.~(\ref{eqn:eom_up_main})--(\ref{eqn:eom_down_main}) of the main text. When $a_z > 0$, the spin-up soliton gains amplitude and accelerates while its counter-propagating spin-down partner loses amplitude and decelerates, producing the diverging and subsequently re-converging trajectories that underlie the braiding dynamics. The off-diagonal element $a_x$ of $\va{a}\cdot\hat{\va{S}}$ makes the spin-flip exchange during collisions non-reciprocal and ensures that the gains accumulated by one soliton strand are partially compensated by losses incurred during soliton--soliton interactions, thereby stabilising the braiding over long times.

\subsection{Three conditions for stable braiding}
\label{app:braiding_conditions}

The analysis developed in this section reveals three necessary conditions for the existence of stable, repeating braiding trajectories.

\emph{(i) Velocity mismatch.} The eigenvalues~$\lambda_\alpha$ of $\va{d}\cdot\hat{\va{S}}$ must not all be equal, so that distinct spin channels propagate at different velocities. This is generically satisfied for $|S| \geq 1/2$ provided $\va{d} \neq \vb{0}$, since the spin matrices possess distinct eigenvalues.

\emph{(ii) Curved worldlines.} Non-Hermiticity ($\va{a} \neq \vb{0}$) is required to bend the soliton trajectories so that the strands repeatedly meet. In the Hermitian limit, two solitons that interact once will subsequently diverge with constant velocities and never meet again.

\emph{(iii) Gain-loss balance.} The non-Hermitian gain accumulated by each soliton during free propagation must be approximately compensated by the loss incurred during soliton-soliton interactions. A condition that we have verified numerically to suffice for the parameters in Figs.~\ref{fig:4}--\ref{fig:6} is $|\va{a}| < |\va{d}|$ with both vectors sharing the same orientation in spin space. Its necessity follows from the structure of the propagation mechanism in Eq.~(\ref{eq:spinful_eom}), where each site is fed through $\va{d}\cdot\hat{\va{S}}$ and depleted through $(\va{d}-\va{a})\cdot\hat{\va{S}}$. For $\va{a}$ parallel to $\va{d}$, the depletion coupling is $(1 - |\va{a}|/|\va{d}|)\,\va{d}\cdot\hat{\va{S}}$, which retains the sign structure of the feeding coupling precisely when $|\va{a}| < |\va{d}|$. In the scalar reduction (Eq.~(\ref{eq:HN_model})) this is the condition $a < r$, beyond which the coefficient of $\psi_{n+1}$ in Eq.~(\ref{eq:site_n_decay_NH}) changes sign. For $a > r$, a site is then fed from both of its neighbours and is never drained, so that the logistic propagation of Appendix~\ref{app:twosite} does not occur and the populations grow without bound. The condition $|\va{a}| < |\va{d}|$ is therefore necessary for solitons to propagate at all. That it also suffices for the gain-loss cycle to be stable is, at present, a numerical observation, and the per-hop gain $g_\alpha$ of Eq.~(\ref{eq:g_alpha}) must in addition remain small enough ($|g_\alpha| \ll 1$) for the decoupled description of Appendix~\ref{app:component_velocity} to apply between collisions.

When all three conditions are satisfied, the system supports indefinitely long braiding sequences whose topology is encoded in the lattice background as described in Sec.~\ref{subsec:braids}. The associated braid word $\beta(\mathcal{M})$ and its topological invariants (e.g.\ the Alexander polynomial $\Delta_K(\omega)$) are determined entirely by the initial conditions $(A_\alpha, x_{0,\alpha})$ and the parameters $(\va{d}, \va{a}, r, \varepsilon)$. It remains to be investigated whether this braiding scheme is universal, i.e.\ whether the parameter space $\mathbb{P} = \left\{A_\alpha, x_{0,\alpha},\va{d}, \va{a}, r, \varepsilon\right\}$ is sufficient to produce any desired braid word.

\subsection{Alexander polynomial from the reduced Burau representation}
\label{app:burau}

We conclude this appendix by making explicit how the Alexander polynomial~\cite{alexander_topological_1928}  in the main text (Eq.~(\ref{eqn:alex_example})) is computed from the read-out braid word. The braid group $B_q$ on $q$ strands is generated by the elementary crossings $\sigma_1,\ldots,\sigma_{q-1}$, subject to the relations $\sigma_i\sigma_{i+1}\sigma_i = \sigma_{i+1}\sigma_i\sigma_{i+1}$ and $\sigma_i\sigma_j = \sigma_j\sigma_i$ for $|i-j|\geq 2$~\cite{artin_theory_1947,birman_braids_1974,kassel_braid_2008}. Following the read-out convention of Sec.~\ref{subsec:readout}, an under-crossing (lowercase letter) of adjacent strands $i$ and $i{+}1$ is assigned to the generator $\sigma_i$, and an over-crossing (uppercase letter) to its inverse $\sigma_i^{-1}$.

The reduced Burau representation~\cite{burau_uber_1936,birman_braids_1974} $\bar{\rho}: B_q \to \mathrm{GL}_{q-1}\bigl(\mathbb{Z}[\omega^{\pm1}]\bigr)$ maps each generator to a $(q-1)\times(q-1)$ matrix over Laurent polynomials, namely
\begin{equation}
\bar{\rho}(\sigma_1) = \mqty(-\omega & 0\\ 1 & 1)\oplus\mathds{1}_{q-3}\,,\qquad
\bar{\rho}(\sigma_i) = \mathds{1}_{i-2}\oplus\mqty(1 & \omega & 0\\ 0 & -\omega & 0\\ 0 & 1 & 1)\oplus\mathds{1}_{q-i-2}\,,\qquad
\bar{\rho}(\sigma_{q-1}) = \mathds{1}_{q-3}\oplus\mqty(1 & \omega\\ 0 & -\omega)
\label{eq:burau_gens}
\end{equation}
for $1 < i < q-1$, where the $3\times3$ block acts on rows and columns $(i{-}1,i,i{+}1)$, and one verifies directly that these matrices satisfy the braid relations. For $q=3$, the two generators and their inverses read explicitly
\begin{equation}
\bar{\rho}(\sigma_1)=\mqty(-\omega & 0\\ 1 & 1)\,,\quad
\bar{\rho}(\sigma_2)=\mqty(1 & \omega\\ 0 & -\omega)\,,\quad
\bar{\rho}(\sigma_1^{-1})=\mqty(-\omega^{-1} & 0\\ \omega^{-1} & 1)\,,\quad
\bar{\rho}(\sigma_2^{-1})=\mqty(1 & 1\\ 0 & -\omega^{-1})
\label{eq:burau_B3}
\end{equation}
The Alexander polynomial of the closure $\hat{\beta}$ of a braid $\beta \in B_q$ is then obtained from the determinant formula~\cite{birman_braids_1974,kassel_braid_2008}
\begin{equation}
\Delta_{\hat{\beta}}(\omega)\,\bigl(1+\omega+\cdots+\omega^{q-1}\bigr) \doteq \det\bigl[\bar{\rho}(\beta) - \mathds{1}_{q-1}\bigr]
\label{eq:burau_det}
\end{equation}
where $\doteq$ denotes equality up to a unit $\pm\omega^{\pm k}$, an ambiguity that we fix by normalising the lowest-order coefficient of $\Delta_{\hat\beta}(\omega)$ to $+1$, as in Eq.~(\ref{eqn:alex_example}). As a consistency check, the trefoil braid $\sigma_1^3 \in B_2$ (for which $\bar{\rho}(\sigma_1)$ is the $1\times1$ matrix $-\omega$) gives $\det[\bar{\rho}(\sigma_1^3)-1] = -(1+\omega^3) = -(1+\omega)(\omega^2-\omega+1)$, whence $\Delta(\omega) = \omega^2-\omega+1$, the Alexander polynomial of the trefoil knot.

We now apply Eqs.~(\ref{eq:burau_B3})--(\ref{eq:burau_det}) to the braid word of Fig.~\ref{fig:5}, $\mathcal{M} = \text{bbAbAbAbAbAbbAbA}$, with $\text{b}\mapsto\sigma_1$ and $\text{A}\mapsto\sigma_2^{-1}$. A direct evaluation of the resulting $2\times2$ matrix product reproduces the polynomial of Eq.~(\ref{eqn:alex_example}) exactly,
\begin{equation}
\Delta_K(\omega) = 1-8\omega+30\omega^2-74\omega^3+139\omega^4-212\omega^5+270\omega^6-292\omega^7+\cdots+\omega^{14}
\label{eq:alex_full}
\end{equation}
with palindromic coefficients, as required of an Alexander polynomial. Likewise, consider the four-strand word $\text{BCaBCcaBA}$ of Fig.~\ref{fig:6}, with $\text{a}\mapsto\sigma_1$, $\text{b}\mapsto\sigma_2$, $\text{c}\mapsto\sigma_3$ and uppercase letters mapping to inverses. The determinant in Eq.~(\ref{eq:burau_det}) then vanishes identically, confirming $\Delta_K(\omega)=0$ for this splittable braid.

\bigskip
\noindent In summary, Equations~(\ref{eq:velocity_approx}), \ref{eq:NH_trajectory}, and \ref{eq:multiband_trajectory} constitute the hierarchy of analytic results developed in Appendices~\ref{A1:hermitian_soliton}--\ref{app:spinful}. The Hermitian velocity law~\ref{eq:velocity_approx} governs the straight trajectories of isolated spinless solitons. The non-Hermitian trajectory equation~\ref{eq:NH_trajectory}, whose implicit solution is given in Eq.~(\ref{eq:implicit_trajectory}) and Lambert-$W$ inversion in Eq.~(\ref{eq:Lambert_W_solution}), describes how the non-linear Lotka--Volterra skin effect bends those trajectories. The spinful extension~\ref{eq:multiband_trajectory} further generalises the framework to systems with internal degrees of freedom, where component-dependent velocities and gains produce the braiding dynamics central to the topological memory scheme of the present work, with the resulting braid words classified by the Alexander polynomial via Eq.~(\ref{eq:burau_det}).

\section{Digitized read-out of the stored braid word}
\label{appendix:protocol}

This appendix gives the full read-out protocol summarised in Sec.~\ref{subsec:readout} of the main text (Eqs.~(\ref{eqn:readout_deviation})--(\ref{eqn:digitized_memory})) and in Methods~\ref{subsec:M-readout}. Here, we establish how the soliton can be used to encode information through the localized deformation of the background field. As seen in Fig.~\ref{fig:4}, the imprints persist long after the soliton has passed, and it is in this sense that the lattice provides a static record of the prior interaction history.

For this mechanism to be useful, the stored information should be robust, digitizable and readable. Robustness means that any snapshot of the lattice (after the soliton has passed) should be similar to another snapshot further down in time, experiencing only limited ageing or degradation. By digitizable, we mean that although the raw background field is continuous-valued, the imprint can be resolved against its local neighbourhood background. Readability can be satisfied via being able to infer the imprint without reconstructing any intermediate dynamics.

\subsection{Signed memory word from a single channel}
\label{app:D-single}

Making this precise, let $\psi_{\alpha}(n,t)$ denote the amplitude of spin component $\alpha$ at lattice site $n$ and time $t$, and let $\varepsilon_{\alpha}$ denote the corresponding background value in the absence of any soliton-soliton interaction. At a sufficiently late read-out time $t_{\mathrm{read}} \gg t_{\mathrm{int}}$, with $t_{\mathrm{int}}$ the characteristic duration of a soliton-soliton collision, we define the residual background deviation
\begin{equation}
\delta\psi_{\alpha}(n)
=
\psi_{\alpha}(n,t_{\mathrm{read}})-\varepsilon_{\alpha}
\label{eqn:D1}
\end{equation}
A site has a resolvable memory imprint whenever
\begin{equation}
|\delta\psi_{\alpha}(n)|>\eta_{\alpha}
\label{eqn:D2}
\end{equation}
where $\eta_{\alpha}>0$ is a pre-determined detection threshold. In practice, the reference background need not be known a priori, since it can be estimated from the read-out data itself through a local neighbourhood average,
\begin{equation}
\hat{\varepsilon}_{\alpha}(n) = \sum_{\substack{j=-\ell \\ j\neq 0}}^{\ell} c_j\, \psi_{\alpha}(n+j,\,t_{\mathrm{read}})
\label{eqn:D3}
\end{equation}
where $\ell$ is a short cut-off length scale and the weights $c_j$ (normalised to $\sum_j c_j = 1$) can be chosen to exclude nearest-neighbour distortions. Referencing the deviation $\delta\psi_\alpha(n)$ to the local estimate $\hat{\varepsilon}_\alpha(n)$ rather than to a global constant renders the read-out insensitive to smooth, spatially featureless deformations of the background, including the uniform non-Hermitian wake offsets derived in Appendix~\ref{subsec:sig-single}, while full sensitivity to the sharply localized collision imprints is retained.

\begin{figure}[htb]
    \centering
    \includegraphics[width=0.68\linewidth]{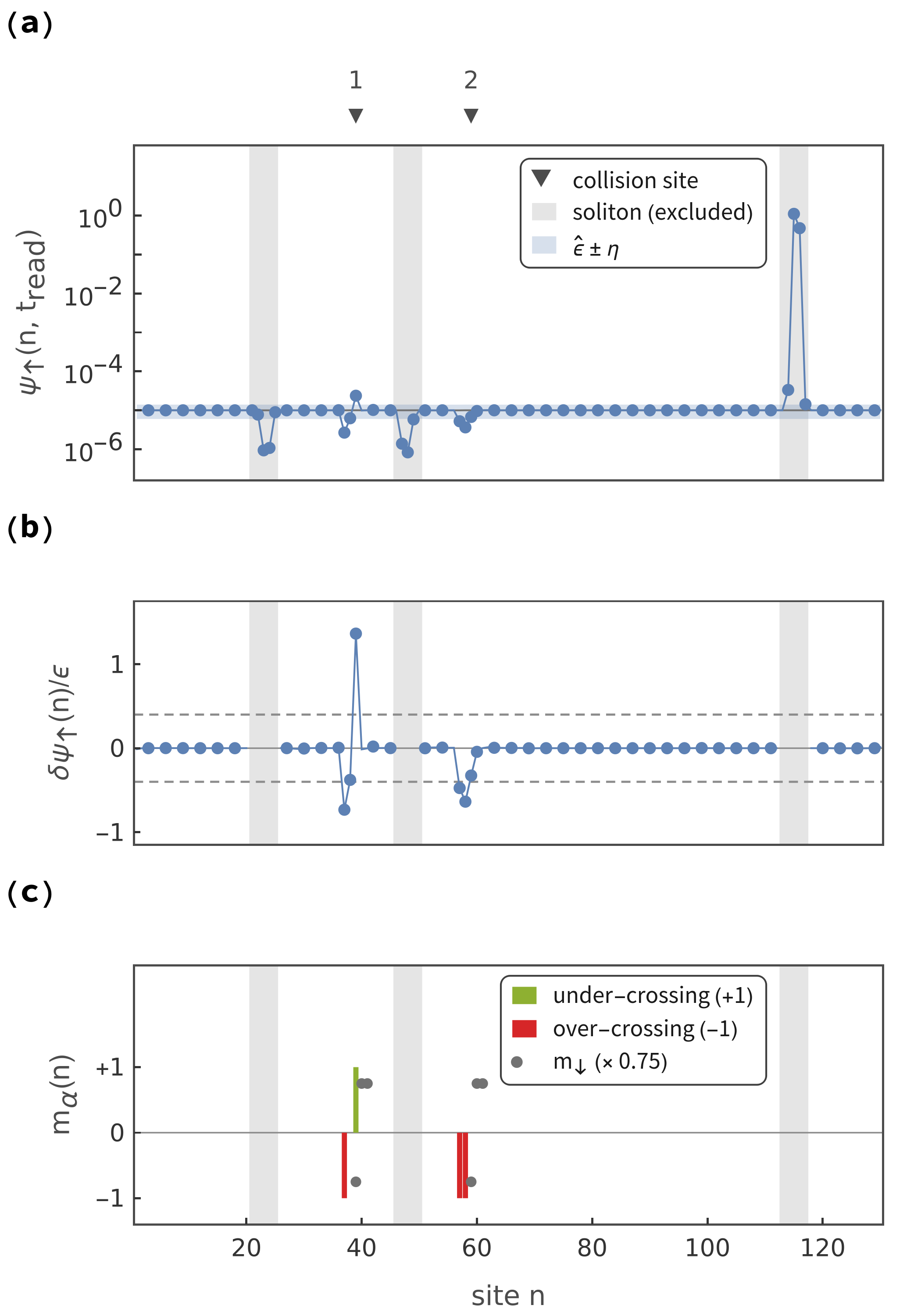}
    \caption{\textbf{The digitized read-out of Eqs.~(\ref{eqn:D1})--(\ref{eqn:D4}) recovers both crossing orientations.} Hermitian $|S|=1/2$ simulation of Eq.~(\ref{eq:spinful_eom}) with $r=1$, $\va{d}=(0.05,0,0.2)^T$, $\va{a}=\vb{0}$, $\varepsilon=10^{-5}$ and $N=130$ sites. A spin-up soliton of amplitude $0.6$ launched at site 30 collides first with a spin-down soliton of amplitude $0.4$ launched at site 46 (collision at site 39, spin-up the larger partner) and then with a spin-down soliton of amplitude $1.0$ launched at site 100 (collision at site 59, spin-up the smaller partner); each soliton is prepared with its steady three-site profile so that the launch leaves no spurious imprint. The read-out is taken at $t_{\mathrm{read}}=4500$, after the solitons have separated (grey bands mark the sites still occupied by solitons, which are excluded from the read-out; arrows give their directions of motion). \textbf{(a)} Raw spin-up population $\psi_\uparrow(n,t_{\mathrm{read}})$ on a logarithmic scale, the local-neighbourhood background estimate $\hat{\varepsilon}_\uparrow(n)$ of Eq.~(\ref{eqn:D3}) (uniform weights over $3\leq|j|\leq8$, which deviates from $\varepsilon$ by less than $1\%$ everywhere) and the band $\hat{\varepsilon}_\uparrow\pm\eta_\uparrow$. \textbf{(b)} Residual deviation $\delta\psi_\uparrow(n)$ of Eq.~(\ref{eqn:D1}) in units of $\varepsilon$, with the threshold $\eta_\uparrow = 0.4\,\varepsilon$ (dashed), about ten times the largest background residual away from the collisions and one third of the largest imprint. \textbf{(c)} Digitized memory variable $m_\uparrow(n)$ of Eq.~(\ref{eqn:D4}) (green bars: under-crossings, $+1$; red bars: over-crossings, $-1$), with the spin-down read-out $m_\downarrow(n)$ superposed as grey markers (scaled for visibility). Each collision leaves a two- to three-site cluster whose dominant lobe at the collision site is positive ($+1.36\,\varepsilon$ at site 39) when the spin-up soliton was the larger partner and negative ($-0.64\,\varepsilon$ at site 58) when it was the smaller, so that the memory word read from the spin-up channel is $\mathcal{M}_\uparrow = (+1,-1)$: the two crossings have opposite orientation. The spin-down channel marks the same two sites.
    \label{fig:S5}}
\end{figure}

This naturally motivates the digitized memory variable
\begin{equation}
m_{\alpha}(n)=
\begin{cases}
+1, & \delta\psi_{\alpha}(n)>\eta_{\alpha}\\[4pt]
-1, & \delta\psi_{\alpha}(n)<-\eta_{\alpha}\\[4pt]
0, & |\delta\psi_{\alpha}(n)|\le \eta_{\alpha}
\end{cases}
\label{eqn:D4}
\end{equation}
where $m_{\alpha}(n)=0$ indicates the absence of a detectable imprint. The memory is therefore not binary at the level of the raw field itself, but becomes discrete after applying the digitizing map, and Fig.~\ref{fig:S5} illustrates the three steps of Eqs.~(\ref{eqn:D1})--(\ref{eqn:D4}) on a simulated two-collision record.

This read-out protocol is the same as that used in the main text. In the pedagogical $|S|=1/2$ case, for instance, we may (by convention) choose the spin-up component as the reference, such that a positive deviation from the background field, $\delta\psi_{\uparrow}(n)>0$, is assigned one crossing orientation and a negative deviation, $\delta\psi_{\uparrow}(n)<0$, the other. Because the interaction is locally compensating, the conjugate spin component acquires the opposite-sign deviation (Appendix~\ref{subsubsec:residual}), so that the same crossing can be read equivalently from either channel.

The physically relevant memory object is the signed and ordered sequence of detected imprints. Formally, let $\{n_j\}_{j=1}^{N_{\mathrm{coll}}}$ denote the spatially ordered lattice sites at which collisions have left detectable imprints in a chosen read-out spin channel $\alpha_\star$. We then define the memory word
\begin{equation}
\mathcal{M}_{\alpha_\star}
=
\bigl(
m_{\alpha_\star}(n_1),
m_{\alpha_\star}(n_2),
\ldots,
m_{\alpha_\star}(n_{N_{\mathrm{coll}}})
\bigr)
\label{eq:D5}
\end{equation}

\subsection{Braid word from several read-out channels}
\label{app:D-braid}

For the extension to $q=2|S|+1$ internal components, the natural topological object is a braid word in the braid group $B_q$, generated by the adjacent crossings
\begin{equation}
\sigma_1,\sigma_2,\dots,\sigma_{q-1}
\end{equation}
where $\sigma_i$ denotes a crossing between strands $i$ and $i+1$, and $\sigma_i^{-1}$ denotes the opposite crossing orientation.

Let $\{n_j\}_{j=1}^{N_{\mathrm{coll}}}$ be the spatially ordered locations of the detected late-time imprints, ordered from left to right (in time). At each $n_j$, the background read-out yields two pieces of information, namely
(i) the identity $i_j \in \{1,\dots,q-1\}$ of the interacting neighbouring spin pair, and
(ii) the crossing orientation $s_j \in \{+1,-1\}$ determined by the sign convention of the corresponding thresholded imprint. We may define the memory word as the nested list
\begin{equation}
\mathcal{M}
=
\bigl(
(i_1,s_1),
(i_2,s_2),
\dots,
(i_{N_{\mathrm{coll}}},s_{N_{\mathrm{coll}}})
\bigr)
\label{eq:D-memory-data}
\end{equation}
with associated braid word
\begin{equation}
\beta(\mathcal{M})
=
\prod_{j=1}^{N_{\mathrm{coll}}} \sigma_{i_j}^{\,s_j}
\qquad s_j \in \{+1,-1\}
\label{eq:D-braid-word}
\end{equation}
The product is taken in the spatial read-out order, i.e.\ from left to right across the late-time background profile.

More generally, let $\mathcal{R}$ denote the set of read-out channels used to reconstruct the crossings. For each channel $\alpha \in \mathcal{R}$, define the thresholded late-time imprint
\begin{equation}
m_\alpha(n)=
\begin{cases}
+1, & \psi_\alpha(n,t_{\mathrm{read}})-\varepsilon_\alpha>\eta_\alpha\\[4pt]
-1, & \psi_\alpha(n,t_{\mathrm{read}})-\varepsilon_\alpha<-\eta_\alpha\\[4pt]
0, & \bigl|\psi_\alpha(n,t_{\mathrm{read}})-\varepsilon_\alpha\bigr|\le \eta_\alpha
\end{cases}
\label{eq:D-thresholded-channel}
\end{equation}
Collect these into the local read-out vector
\begin{equation}
\mathbf{m}(n)
=
\bigl(m_\alpha(n)\bigr)_{\alpha \in \mathcal{R}}
\label{eq:D-local-pattern}
\end{equation}
We then introduce a decoding map
\begin{equation}
\mathcal{D}:\mathbf{m}(n_j)\mapsto (i_j,s_j)\in \{1,\dots,q-1\}\times\{+1,-1\}
\label{eq:D-decoder}
\end{equation}
which assigns to each detected imprint the identity of the interacting neighbouring pair and the crossing orientation. The full memory is then
\begin{equation}
\mathcal{M}
=
\bigl(
\mathcal{D}(\mathbf{m}(n_1)),
\mathcal{D}(\mathbf{m}(n_2)),
\dots,
\mathcal{D}(\mathbf{m}(n_{N_{\mathrm{coll}}}))
\bigr)
\label{eq:D-memory-general}
\end{equation}
with associated braid word
\begin{equation}
\beta(\mathcal{M})
=
\prod_{j=1}^{N_{\mathrm{coll}}}
\sigma_{i_j}^{\,s_j}
\label{eq:D-braid-general}
\end{equation}

The robustness of the memory now follows readily. Although the exact numerical shape of $\delta\psi_{\alpha}(n)$ may be deformed through weak perturbations, the digitized read-out remains unchanged provided that (i) the sign of each detected deviation is preserved, and (ii) the spatial ordering of the imprints is not permuted. It is in this sense that the solitons encode robust memory, rendering the memory word $\mathcal{M}_{\alpha_\star}$ invariant. The absence of pronounced ageing is a sufficient condition for late-time read-out to reflect the historical interaction sequence, and an analytic bound on this ageing is given in Appendix~\ref{appendix:ageing}.

\section{Persistence of imprints against lattice ageing}\label{appendix:ageing}

This appendix establishes the persistence of the written imprints asserted in Sec.~\ref{subsec:signals} of the main text (Eq.~(\ref{eqn:ageing_ratio_main})), of which Methods~\ref{subsec:M-ageing} gives a condensed account. The central concept of memory relies on encoding, and more importantly storing, the information long after the act of writing the information onto a substrate has occurred. As such, it is important to quantify how this written memory degrades with time. Given that the lattice is still governed by the nH-ALVE (Eqs.~(\ref{eqn:ALVE}) and (\ref{eqn:hamiltonian})) after the encoding event has occurred, it is not a priori obvious whether any stray evolution will continue to take place which may degrade the memory appreciably. In other words, the memory encoding protocol developed in Appendix~\ref{appendix:protocol} relies on the persistence of background deviations $\delta\psi_\alpha(n)$ long after all soliton-soliton collisions have concluded.

In this appendix, we quantify the rate at which these imprints evolve under the continued nearest-neighbour dynamics, and thereby establish that the ageing timescale vastly exceeds all other dynamical timescales in the scheme whenever $\varepsilon \ll A$.

\subsection{Dispersive drift of imprints in the linearized regime}\label{subsec:ageing-linear}

We begin with the spinless Hermitian ALVE on an open chain,
\begin{equation}
\dot{\psi}_n = r\,\psi_n\!\left(\psi_{n-1}-\psi_{n+1}\right)
\label{eqn:E-ALVE}
\end{equation}
and consider a region of the lattice through which the soliton has already passed. At late times $t \gg t_{\mathrm{sol}}$, where $t_{\mathrm{sol}}$ is the time at which the soliton peak last occupied the region of interest, all sites in this wake region have relaxed to values near the uniform background $\varepsilon$. We decompose the site amplitude as
\begin{equation}
\psi_n(t) = \varepsilon + \delta\psi_n(t)
\label{eqn:E-pert}
\end{equation}
where the second term is the perturbation caused by the imprint generated onto the lattice through the process of encoding.

Substituting Eq.~(\ref{eqn:E-pert}) into Eq.~(\ref{eqn:E-ALVE}) and expanding to leading order in $\delta\psi_n/\varepsilon$ gives the full perturbative dynamics
\begin{align}
\dot{\delta\psi}_n &= r\,(\varepsilon+\delta\psi_n)\bigl[(\varepsilon+\delta\psi_{n-1})-(\varepsilon+\delta\psi_{n+1})\bigr] \nonumber\\
&= r\,(\varepsilon+\delta\psi_n)\bigl(\delta\psi_{n-1}-\delta\psi_{n+1}\bigr)
\label{eqn:E-full-pert}
\end{align}
At linear order in $\delta\psi/\varepsilon$, this reduces to
\begin{equation}
\dot{\delta\psi}_n = r\varepsilon\bigl(\delta\psi_{n-1}-\delta\psi_{n+1}\bigr) + \mathcal{O}\!\left(\delta\psi^2\right)
\label{eqn:E-linear}
\end{equation}
Eq.~(\ref{eqn:E-linear}) takes the form of a discrete transport equation, with a characteristic rate set by $\omega_{\mathrm{age}} \equiv r\varepsilon$. Crucially, $\omega_{\mathrm{age}}$ is determined entirely by the background field $\varepsilon$, and is hence suppressed relative to the soliton dynamics, which are set by $rA$.

To make progress, we substitute the plane-wave ansatz $\delta\psi_n(t)=\hat{\delta\psi}\,e^{i(kn - \Omega t)}$ into Eq.~(\ref{eqn:E-linear}), yielding the dispersion relation
\begin{equation}
\Omega(k)=-i\,r\varepsilon\bigl(e^{-ik}-e^{ik}\bigr)=2r\varepsilon\sin k
\label{eqn:E-dispersion}
\end{equation}
Since $\Omega(k)$ is purely real, background perturbations in the linearized regime neither grow nor decay, but are transported as dispersive waves with group velocity
\begin{equation}
v_{\mathrm{age}}=\frac{\partial \Omega}{\partial k}\bigg|_{k\to 0}=2r\varepsilon
\label{eqn:E-vage}
\end{equation}
We can now compare this directly against the soliton propagation velocity derived in Appendix~\ref{A1:hermitian_soliton},
\begin{equation}
v_{\mathrm{sol}} = \frac{r(A+\varepsilon)}{\tau} \;\xrightarrow{A\gg\varepsilon}\; \frac{rA}{\ln(A/\varepsilon)}
\label{eqn:E-vsol}
\end{equation}
to obtain the ratio of dynamical timescales
\begin{equation}
\boxed{\frac{T_{\mathrm{age}}}{T_{\mathrm{sol}}} = \frac{v_{\mathrm{sol}}}{v_{\mathrm{age}}} = \frac{A+\varepsilon}{2\varepsilon\,\tau} \;\xrightarrow{A\gg\varepsilon}\; \frac{A}{2\varepsilon\ln(A/\varepsilon)} \sim \frac{A}{\varepsilon}}
\label{eqn:E-ratio}
\end{equation}
This ratio quantifies the separation of scales between the dynamical timescale of the soliton and the ageing timescale of the background. As an example, we use the representative parameters in Fig.~\ref{fig:5} of the main text ($A=5$, $\varepsilon=10^{-8}$, $r=1$, hence $\tau = \ln(5\times10^{8}) \approx 20$), which evaluates to
\begin{equation}
\frac{T_{\mathrm{age}}}{T_{\mathrm{sol}}} \approx \frac{5}{2\times10^{-8}\times 20} \approx 1.3\times 10^{7}
\label{eqn:E-ratio-num}
\end{equation}
indicating that the background evolves approximately seven orders of magnitude more slowly than the timescale over which the soliton traverses the lattice. This enormous separation of scales is the fundamental mechanism underlying the robustness of the memory.

\subsection{Ageing-energy bound on non-linear corrections}
\label{subsec:ageing-nonlinear}
The linearized analysis above establishes that background perturbations propagate at rate $v \sim r\varepsilon$ but do not decay. The leading mechanism by which the imprint profile can be \emph{redistributed} (and hence potentially degraded) arises at quadratic order in $\delta\psi/\varepsilon$. Retaining the next-order correction in Eq.~(\ref{eqn:E-full-pert}), we write
\begin{equation}
\dot{\delta\psi}_n = r\varepsilon\bigl(\delta\psi_{n-1}-\delta\psi_{n+1}\bigr)+r\,\delta\psi_n\bigl(\delta\psi_{n-1}-\delta\psi_{n+1}\bigr)
\label{eqn:E-quadratic}
\end{equation}
The second term couples different Fourier modes and leads to amplitude redistribution across the lattice. A first bound follows from introducing the maximum perturbation amplitude $\delta_{\max}\equiv \max_n |\delta\psi_n(t)|$, which yields
\begin{equation}
\bigl|r\,\delta\psi_n(\delta\psi_{n-1}-\delta\psi_{n+1})\bigr|\le 2r\,\delta_{\max}^2
\label{eqn:E-NL-bound}
\end{equation}
Compared to the linear term, which scales as $2r\varepsilon\,\delta_{\max}$, the nonlinear correction is smaller by a factor of $\delta_{\max}/\varepsilon$. However, this naive bound is inconclusive on its own, since generically $\delta_{\max} \sim \varepsilon$, and a sharper statement requires tracking the total perturbation energy, which we do next.

A more precise characterization of the ageing dynamics follows from considering the total ``ageing energy''
\begin{equation}
\mathcal{E}(t)\equiv \sum_{n}[\delta\psi_n(t)]^2
\label{eqn:E-energy}
\end{equation}
which is a positive-definite functional that quantifies the total deviation of the background from its uniform value $\varepsilon$. If $\mathcal{E}$ is conserved (or grows only slowly), then the imprint profile is preserved, whereas if $\mathcal{E}$ changes rapidly, the memory can degrade. We now derive a rigorous bound on $d\mathcal{E}/dt$.

Differentiating with respect to time gives
\begin{equation}
\frac{d\mathcal{E}}{dt}=2\sum_n\delta\psi_n\,\dot{\delta\psi}_n
\label{eqn:E-dEdt-1}
\end{equation}
Substituting the full perturbative equation of motion Eq.~(\ref{eqn:E-full-pert}), namely $\dot{\delta\psi}_n=r(\varepsilon+\delta\psi_n)(\delta\psi_{n-1}-\delta\psi_{n+1})$, yields
\begin{equation}
\frac{d\mathcal{E}}{dt}=2r\sum_n \delta\psi_n\,(\varepsilon+\delta\psi_n)\,(\delta\psi_{n-1}-\delta\psi_{n+1})
\label{eqn:E-dEdt}
\end{equation}
We now expand the product $\delta\psi_n(\varepsilon+\delta\psi_n)=\varepsilon\,\delta\psi_n+(\delta\psi_n)^2$ to separate Eq.~(\ref{eqn:E-dEdt}) into two distinct contributions, namely
\begin{equation}
\frac{d\mathcal{E}}{dt}=\underbrace{2r\varepsilon\sum_n \delta\psi_n\,(\delta\psi_{n-1}-\delta\psi_{n+1})}_{\displaystyle\text{Term I: linear in }\delta\psi}+\underbrace{2r\sum_n (\delta\psi_n)^2\,(\delta\psi_{n-1}-\delta\psi_{n+1})}_{\displaystyle\text{Term II: quadratic in }\delta\psi}
\label{eqn:E-split}
\end{equation}
We will show that Term~I vanishes identically, so that the entire evolution of $\mathcal{E}$ is controlled by the higher-order Term~II.

\paragraph{Exact conservation under the linear term.} We split Term~I into its two constituent sums,
\begin{equation}
\text{Term~I} = 2r\varepsilon\left[\,\underbrace{\sum_n \delta\psi_n\,\delta\psi_{n-1}}_{\displaystyle \equiv\;S_+}\;-\;\underbrace{\sum_n \delta\psi_n\,\delta\psi_{n+1}}_{\displaystyle \equiv\;S_-}\,\right]
\label{eqn:E-SpSm-def}
\end{equation}
We now demonstrate that $S_+=S_-$ by an explicit relabelling of the summation index. In $S_+$, we substitute the dummy variable $m=n-1$ (equivalently $n=m+1$), so that
\begin{equation}
S_+=\sum_n \delta\psi_n\,\delta\psi_{n-1} = \sum_m \delta\psi_{m+1}\,\delta\psi_m
\label{eqn:E-relabel}
\end{equation}
Writing $\delta\psi_{m+1}\,\delta\psi_m=\delta\psi_m\,\delta\psi_{m+1}$ and relabelling $m\to n$, we obtain
\begin{equation}
S_+=\sum_n \delta\psi_n\,\delta\psi_{n+1}=S_-
\label{eqn:E-SpSm-equal}
\end{equation}
Therefore,
\begin{equation}
\boxed{\sum_n \delta\psi_n\,(\delta\psi_{n-1}-\delta\psi_{n+1})=S_+-S_-=0}
\label{eqn:E-sbp}
\end{equation}

Note that the identity $S_+=S_-$ holds exactly for a periodic chain (where site $n=N+1$ is identified with site $n=1$) or for an open chain with boundary conditions $\delta\psi_0=\delta\psi_{N+1}=0$. In the latter case, the boundary terms generated by the relabelling vanish independently. For any other boundary conditions, Eq.~(\ref{eqn:E-sbp}) acquires corrections of order $\delta\psi_{\mathrm{boundary}}^2$, which are sub-leading in the regime $|\delta\psi|\ll\varepsilon$.

Physically, the vanishing of Term~I means that the linearized ALVE dynamics, which transport perturbations at rate $r\varepsilon$ (Eq.~(\ref{eqn:E-dispersion})), preserve the ageing energy exactly. This is the discrete analogue of the familiar continuum result that the $L^2$-norm $\int u^2\,dx$ is conserved under the linear advection equation $\partial_t u + c\,\partial_x u=0$, because the transport merely shifts the profile without amplifying or compressing it. The anti-symmetric coupling structure of the ALVE ($\psi_{n-1}-\psi_{n+1}$, with the crucial relative minus sign) is what makes this possible.

\begin{figure}[htb]
    \centering
    \includegraphics[width=\linewidth]{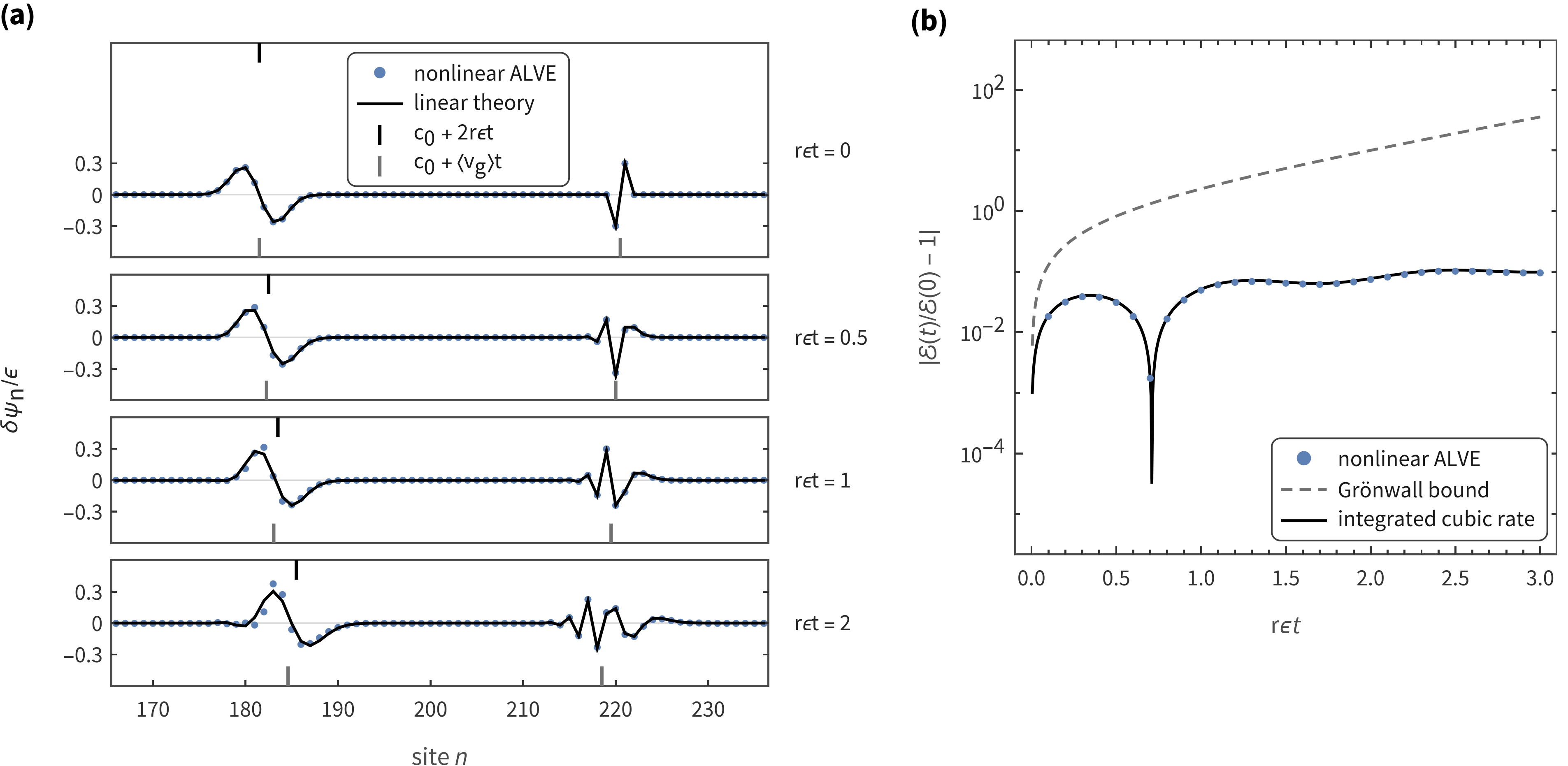}
    \caption{\textbf{A written imprint drifts dispersively but keeps its sign and ordering under the continued lattice dynamics (Eqs.~(\ref{eqn:E-linear}), (\ref{eqn:E-vage}) and (\ref{eqn:E-Gronwall})).} Scalar Hermitian ALVE, Eq.~(\ref{eqn:E-ALVE}), with $r=1$, $\varepsilon=10^{-4}$ and $N=400$ sites, initialized with the uniform background plus two signed imprints of amplitude $\delta_{\max}=0.3\,\varepsilon$: a smooth $(+,-)$ pair of Gaussian lobes of width $1.5$ sites centred on sites 180 and 183, and a sharp $(-,+)$ pair on the adjacent sites 220 and 221. \textbf{(a)} Imprint profile $\delta\psi_n/\varepsilon$ at $r\varepsilon t = 0$, $0.5$, $1$ and $2$: full nonlinear dynamics (markers) and the exact solution of the linearized Eq.~(\ref{eqn:E-linear}) (solid). Black ticks mark $c_0 + 2r\varepsilon t$, the displacement at the maximal transport speed $v_{\mathrm{age}}$ of Eq.~(\ref{eqn:E-vage}); grey ticks mark the displacement at the spectrum-averaged group velocity of each imprint. The smooth imprint drifts rightward at $0.73\,v_{\mathrm{age}}$ and keeps its shape, whereas the sharp imprint, whose Fourier weight sits near $k=\pi$ where the group velocity $2r\varepsilon\cos k$ is negative, drifts leftward at $0.5\,v_{\mathrm{age}}$ and disperses; $v_{\mathrm{age}}$ bounds the transport speed in either direction. The signs and the ordering of the imprints are preserved throughout. \textbf{(b)} Relative change of the ageing energy $\mathcal{E}(t)$ (markers), the integrated cubic rate of Eq.~(\ref{eqn:E-dEdt-cubic}) (solid, which reproduces the simulation to $10^{-6}$, confirming that the linear term of Eq.~(\ref{eqn:E-split}) vanishes identically) and the Gr\"onwall bound $e^{4r\delta_{\max}t}-1$ of Eq.~(\ref{eqn:E-Gronwall}) (dashed). The measured change of $\mathcal{E}$ stays below $11\%$ over $r\varepsilon t = 3$, two and a half orders of magnitude below the bound; the cusp at $r\varepsilon t \approx 0.7$ is a sign change of $\mathcal{E}/\mathcal{E}(0)-1$.
    \label{fig:S6}}
\end{figure}

\paragraph{Cubic rate from the quadratic term.} With Term~I identically zero, only Term~II survives, giving
\begin{equation}
\frac{d\mathcal{E}}{dt}=2r\sum_n (\delta\psi_n)^2\,(\delta\psi_{n-1}-\delta\psi_{n+1})
\label{eqn:E-dEdt-cubic}
\end{equation}
This expression is cubic in $\delta\psi$, such that the leading mechanism for ageing energy evolution is a non-linear mode-coupling process, suppressed by an additional factor of $\delta_{\max}/\varepsilon$ compared to the (vanishing) linear term. Bounding the right-hand side of this remaining contribution,
\begin{equation}
\left|\frac{d\mathcal{E}}{dt}\right|\le 4r\,\delta_{\max}\sum_n(\delta\psi_n)^2=4r\,\delta_{\max}\,\mathcal{E}
\label{eqn:E-Ebound}
\end{equation}
and applying Gr\"onwall's inequality gives
\begin{equation}
\boxed{\mathcal{E}(t)\le \mathcal{E}(t_0) e^{4r \delta_{\max} (t-t_0)}}
\label{eqn:E-Gronwall}
\end{equation}
The ageing energy can therefore grow with a rate constant at most $\Gamma_{\mathrm{age}}=4r\,\delta_{\max}$, giving a characteristic ageing timescale
\begin{equation}
T_{\mathrm{age}}^{(\mathrm{NL})}=\frac{1}{\Gamma_{\mathrm{age}}}=\frac{1}{4r\,\delta_{\max}}
\label{eqn:E-Tage}
\end{equation}
The memory read-out remains faithful to the collision history, provided the total observation window satisfies $t_{\mathrm{obs}}\ll T_{\mathrm{age}}^{(\mathrm{NL})}$. For the parameters of Fig.~\ref{fig:5} ($A=5$, $\varepsilon=10^{-8}$, $r=1$), taking $\delta_{\max}\sim 10^{-7}$ (an imprint one order of magnitude above $\varepsilon$, which is reasonable as evidenced from Fig.~\ref{fig:4}), we find $T_{\mathrm{age}}^{(\mathrm{NL})}\sim 2.5\times 10^6$ in units of $1/r$. This drastically exceeds the soliton traversal time $T_{\mathrm{sol}}\sim\tau/(rA)\approx 4$, confirming the robustness of the memory to nonlinear ageing effects. Fig.~\ref{fig:S6} follows a written imprint through three ageing times $1/(r\varepsilon)$ under the full nonlinear dynamics and compares it with the linear transport of Eq.~(\ref{eqn:E-linear}) and the bound of Eq.~(\ref{eqn:E-Gronwall}).

\subsection{Ageing with internal components and non-Hermiticity}\label{subsec:ageing-extensions}

In a system with $q=2|S|+1$ internal degrees of freedom, the post-soliton linearized dynamics on each spin component $\alpha$ reads
\begin{equation}
\dot{\delta\psi}_\alpha(n) = \sum_\beta r_{\alpha\beta}\,\varepsilon_\beta\bigl[\delta\psi_\beta(n-1)-\delta\psi_\beta(n+1)\bigr]+\mathcal{O}(\delta\psi^2)
\label{eqn:E-multi-linear}
\end{equation}
where the coupling matrix $r_{\alpha\beta}$ is inherited from the evolution operator $\vu{H}$ (Eq.~(\ref{eqn:hamiltonian})). The eigenvalues of the $q\times q$ matrix $r_{\alpha\beta}\varepsilon_\beta$ are all of order $r\varepsilon|\va{d}|$, so the ageing timescale of the multicomponent system remains $\mathcal{O}(r\varepsilon)$. The timescale separation established in Eq.~(\ref{eqn:E-ratio}) therefore carries over directly to all spin systems considered in the main text, including $|S|=1/2$ (Fig.~\ref{fig:4}), $|S|=1$ (Fig.~\ref{fig:5}), and $|S|=3/2$ (Fig.~\ref{fig:6}).

The effect of non-Hermiticity ($\va{a}\neq\vb{0}$) on the ageing dynamics merits separate attention, and we find it by linearizing the scalar non-Hermitian dynamics (Eq.~(\ref{eq:HN_model})) about the uniform background gives
\begin{equation}
\dot{\delta\psi}_n = a\varepsilon\,\delta\psi_n + r\varepsilon\,\delta\psi_{n-1} - (r-a)\varepsilon\,\delta\psi_{n+1}
\label{eqn:E-nH-linear}
\end{equation}
and inserting the plane-wave ansatz yields a complex mode frequency with growth rate
\begin{equation}
\mathrm{Re}\bigl[-i\Omega(k)\bigr] = a\varepsilon\,(1+\cos k)\;\in\;[0,\,2a\varepsilon]
\label{eqn:E-nH-growth}
\end{equation}
Background perturbations therefore do grow once $\va{a}\neq\vb{0}$, but at a rate bounded by $2a\varepsilon$, parametrically smaller than even the Hermitian transport rate $r\varepsilon$ (since $a \ll r$). The associated ageing timescale $T^{(\mathrm{NH})}_{\mathrm{age}} = 1/(2a\varepsilon)$ exceeds the soliton timescale by $rA/(2a\varepsilon\tau)$, of order $10^{8}$ for the parameters of Fig.~\ref{fig:5}. Moreover, the dominant effect of non-Hermiticity on the timescale separation is not through the background dynamics, but through the soliton dynamics, since the NHSE amplifies the soliton amplitude as $A\to Ae^{ax_s(t)}$ along its trajectory, which accelerates the soliton and further widens the gap. The non-Hermitian timescale ratio becomes
\begin{equation}
\frac{T_{\mathrm{age}}}{T_{\mathrm{sol}}^{(\mathrm{NH})}}=\frac{Ae^{ax_s}}{2\varepsilon\bigl[ax_s+\tau\bigr]}
\label{eqn:E-ratio-nH}
\end{equation}
which is a monotonically increasing function of the soliton position $x_s$. The non-Hermitian skin effect therefore \emph{enhances} the robustness of the memory by continuously accelerating the soliton relative to the essentially static background.

\subsection{Sufficient conditions for an unchanged read-out}\label{subsec:ageing-conditions}

Collecting the results of the preceding analysis, we state the conditions under which the digitized memory word $\mathcal{M}$ (Eq.~(\ref{eq:D5})) and its braid-word extension (Eq.~(\ref{eq:D-braid-word})) remain invariant under post-soliton evolution.

(i) The detection threshold satisfies $\eta_\alpha \gg \delta_{\max}^2/\varepsilon$, so that the quadratic redistribution of perturbation energy cannot promote a sub-threshold site to a detectable imprint, nor can it flip the sign of an existing one.

(ii) The read-out time satisfies $t_{\mathrm{read}}-t_{\mathrm{int}} \ll 1/(4r\delta_{\max})$, ensuring that the total ageing energy $\mathcal{E}$ has not grown appreciably from its value at the time of imprinting.

(iii) Adjacent sites that are imprinted are separated by at least $\Delta n \gg v_{\mathrm{age}}\,(t_{\mathrm{read}}-t_{\mathrm{int}})=2r\varepsilon\,(t_{\mathrm{read}}-t_{\mathrm{int}})$ lattice spacings, preventing the slow dispersive drift of the perturbation profile from merging or reordering neighbouring imprints.

In addition, the local-neighbourhood threshold construction of Appendix~\ref{appendix:protocol} immunizes the read-out against spatially uniform background drifts, including the non-Hermitian wake offsets of Appendix~\ref{subsec:sig-single}. In practice, all three conditions are comfortably satisfied whenever $\varepsilon/A \ll 1$, which is precisely the regime in which all numerical simulations in the main text are performed and discussed.

\section{Signed imprints from spin-dependent collisions}\label{appendix:generation}

This appendix derives the collision imprint and its sign, in Sec.~\ref{subsubsec:imprint} of the main text (Eq.~(\ref{eqn:sig_scale_main})) and used in Sec.~\ref{subsec:signals}, of which Methods~\ref{subsec:M-imprint} gives a condensed account. Having bounded how the imprints age, we now trace how they are generated in the first place. The central result of this appendix is that permanent, chirally-signed imprints on the background lattice arise \emph{exclusively} from spin-dependent soliton--soliton collisions. We demonstrate this through a progression of three cases, namely (i)~a single soliton traversing a uniform background, (ii)~the collision of two spinless solitons, and (iii)~the collision of solitons carrying internal spin, where the sign of the resulting imprint encodes the over- or under-crossing orientation of the braid. Throughout, we use the nH-ALVE (Eq.~(\ref{eqn:ALVE})) with the evolution operator of Eq.~(\ref{eqn:hamiltonian}).

\subsection{Background restoration behind a single soliton}\label{subsec:sig-single}

In the Hermitian limit, the ALVE possesses a conserved quantity known as the first Manakov integral~\cite{manakov_complete_1975}. To derive it, we take the logarithmic derivative of the equation of motion Eq.~(\ref{eqn:E-ALVE}),
\begin{equation}
\frac{d}{dt}\ln\psi_n = \frac{\dot\psi_n}{\psi_n} = r\bigl(\psi_{n-1}-\psi_{n+1}\bigr)
\label{eqn:F-log-deriv}
\end{equation}
and sum over all sites to obtain
\begin{equation}
\frac{d}{dt}\sum_n\ln\psi_n = r\sum_n\bigl(\psi_{n-1}-\psi_{n+1}\bigr)
\label{eqn:F-Manakov-deriv}
\end{equation}
whose right-hand side is a telescoping sum. Writing it out explicitly,
\begin{equation}
\sum_n\bigl(\psi_{n-1}-\psi_{n+1}\bigr) = \sum_n\psi_{n-1}-\sum_n\psi_{n+1}
\label{eqn:F-telescope-1}
\end{equation}
Relabelling $m=n-1$ in the first sum and $m=n+1$ in the second, both become $\sum_m\psi_m$, so their difference vanishes identically (for periodic or open boundary conditions with appropriate treatment of the endpoints). Therefore
\begin{equation}
\boxed{\mathcal{M}\equiv\sum_n\ln\psi_n = \mathrm{const}}
\label{eqn:F-Manakov}
\end{equation}

We now apply this conservation law to the two-site subsystem that dominates during the propagation of the soliton peak from site $n$ to site $n+1$. During this transfer, the soliton peak amplitude $A$ is much larger than all other site amplitudes ($\sim\varepsilon$). The sites $n$ and $n+1$ therefore dominate the dynamics, while all other sites contribute only at order $\varepsilon$. This motivates the two-site reduction, in which we isolate the contribution of sites $n$ and $n+1$ to the conservation law and treat the remaining sites as a slowly-varying reservoir.

At the onset of the transfer ($t=t_n^{(-)}$, just before the propagation), the site amplitudes are
\begin{equation}
\psi_n\approx A,\qquad \psi_{n+1}\approx\varepsilon
\label{eqn:F-before}
\end{equation}
At the completion of the transfer ($t=t_n^{(+)}$, just after), they are
\begin{equation}
\psi_n\approx\varepsilon'_n,\qquad \psi_{n+1}\approx A
\label{eqn:F-after}
\end{equation}
Since the contributing sites change only at order $\varepsilon$ during the transfer, their combined shift to $\mathcal{M}$ is at most $\mathcal{O}(\varepsilon/A)$. The two-site contribution must therefore be conserved to leading order, i.e.,
\begin{equation}
\ln\psi_n\big|_{t_n^{(-)}} + \ln\psi_{n+1}\big|_{t_n^{(-)}} \;\approx\; \ln\psi_n\big|_{t_n^{(+)}} + \ln\psi_{n+1}\big|_{t_n^{(+)}}
\label{eqn:F-2site-times}
\end{equation}
Substituting Eqs.~(\ref{eqn:F-before}) and (\ref{eqn:F-after}) gives
\begin{equation}
\ln A + \ln\varepsilon \;\approx\; \ln\varepsilon'_n + \ln A
\label{eqn:F-2site}
\end{equation}
in which the $\ln A$ terms cancel on both sides, giving immediately
\begin{equation}
\ln\varepsilon'_n\approx\ln\varepsilon \qquad\Longrightarrow\qquad \varepsilon'_n\approx\varepsilon
\label{eqn:F-eps-prime}
\end{equation}
such that the departing site relaxes back to the original background value $\varepsilon$ after the soliton passes, at least to leading order.

\subsubsection{Subleading correction from explicit integration}

Since the result $\varepsilon'_n\approx\varepsilon$ was obtained from the conservation law at leading order, we now compute the sub-leading correction by explicitly integrating the equations of motion for the two-site system.

During the propagation, the dominant dynamical coupling is between sites $n$ and $n+1$, with the neighbours $\psi_{n-1}\approx\varepsilon$ and $\psi_{n+2}\approx\varepsilon$ acting as a static reservoir. The equations of motion for the active pair reduce to
\begin{align}
\dot\psi_n &= r\,\psi_n\bigl(\psi_{n-1}-\psi_{n+1}\bigr) \approx r\,\psi_n\bigl(\varepsilon-\psi_{n+1}\bigr) \label{eqn:F-2site-eom-n}\\[4pt]
\dot\psi_{n+1} &= r\,\psi_{n+1}\bigl(\psi_n-\psi_{n+2}\bigr) \approx r\,\psi_{n+1}\bigl(\psi_n-\varepsilon\bigr) \label{eqn:F-2site-eom-n1}
\end{align}
From these, we form the quantity $\ln\psi_n+\ln\psi_{n+1}$, whose time derivative is
\begin{align}
\frac{d}{dt}\bigl(\ln\psi_n+\ln\psi_{n+1}\bigr) &= \frac{\dot\psi_n}{\psi_n}+\frac{\dot\psi_{n+1}}{\psi_{n+1}} \nonumber\\[4pt]
&= r\bigl(\varepsilon-\psi_{n+1}\bigr)+r\bigl(\psi_n-\varepsilon\bigr) \nonumber\\[4pt]
&= r\bigl(\psi_n-\psi_{n+1}\bigr)
\label{eqn:F-log-sum-deriv}
\end{align}
This is \emph{not} exactly zero, but vanishes only when $\psi_n=\psi_{n+1}$, which occurs at the midpoint of the transfer. To bound the integrated effect, we note that during the transfer, the exact logistic solutions of Eqs.~(\ref{eq:psi_n1_explicit})--(\ref{eq:psi_n_explicit}) give
\begin{equation}
\psi_n(t)\approx\frac{A}{1+e^{\gamma(t-t_n)}},\qquad \psi_{n+1}(t)\approx\frac{A}{1+e^{-\gamma(t-t_n)}}
\label{eqn:F-logistic-pair}
\end{equation}
with $\gamma=r(A+\varepsilon)$. Using these profiles, the difference $\psi_n-\psi_{n+1}$ evaluates to
\begin{equation}
\psi_n-\psi_{n+1} = A\,\frac{e^{-\gamma(t-t_n)}-e^{\gamma(t-t_n)}}{\bigl(1+e^{\gamma(t-t_n)}\bigr)\bigl(1+e^{-\gamma(t-t_n)}\bigr)} = -A\,\tanh\!\left(\frac{\gamma(t-t_n)}{2}\right)\cdot\mathrm{sech}^2\!\left(\frac{\gamma(t-t_n)}{2}\right)
\label{eqn:F-diff-logistic}
\end{equation}
where we have used the identity $\cosh^2(x)-\sinh^2(x)=1$. The function $f(u)=\tanh(u)\,\mathrm{sech}^2(u)$ is odd in $u$ and bounded by $|f(u)|\leq 2/(3\sqrt{3})$. Integrating Eq.~(\ref{eqn:F-log-sum-deriv}) over the full transfer time $(-\infty,+\infty)$ gives
\begin{equation}
\int_{-\infty}^{+\infty}\frac{d}{dt}\bigl(\ln\psi_n+\ln\psi_{n+1}\bigr)\,dt = r\int_{-\infty}^{+\infty}\bigl(\psi_n-\psi_{n+1}\bigr)\,dt
\label{eqn:F-integral}
\end{equation}
The left-hand side is $[\ln\psi_n+\ln\psi_{n+1}]_{-\infty}^{+\infty}=(\ln\varepsilon'_n+\ln A)-(\ln A+\ln\varepsilon)=\ln(\varepsilon'_n/\varepsilon)$.

For the right-hand side, we substitute the logistic profiles (Eq.~(\ref{eqn:F-logistic-pair})) and note that the integrand $\psi_n-\psi_{n+1}$ is an odd function of $t-t_n$ (as seen from Eq.~(\ref{eqn:F-diff-logistic})), so the integral vanishes exactly under the two-site logistic approximation, i.e.,
\begin{equation}
\int_{-\infty}^{+\infty}(\psi_n-\psi_{n+1})\,dt = 0
\label{eqn:F-odd-vanish}
\end{equation}
This confirms $\ln(\varepsilon'_n/\varepsilon)=0$, i.e.\ $\varepsilon'_n=\varepsilon$, to the accuracy of the logistic approximation.

The leading correction arises from the fact that the true dynamics deviates from the logistic form due to the coupling to the reservoir sites $\psi_{n-1}$ and $\psi_{n+2}$. These couplings break the odd symmetry of the integrand at relative order $\varepsilon/A$, since the reservoir amplitude $\varepsilon$ is the scale at which the two-site reduction fails. Each of the two (cancelling) half-lobes of the integral $r\int(\psi_n-\psi_{n+1})\,dt$ has magnitude of order $rA/\gamma = A/(A+\varepsilon) = \mathcal{O}(1)$, so an $\mathcal{O}(\varepsilon/A)$ asymmetry between them leaves a residual
\begin{equation}
\ln\frac{\varepsilon'_n}{\varepsilon}\sim \frac{\varepsilon}{A+\varepsilon}\;\xrightarrow{A\gg\varepsilon}\;\frac{\varepsilon}{A}
\label{eqn:F-correction-log}
\end{equation}
Exponentiating and keeping terms of order $\mathcal{O}(\varepsilon/A)$ gives $\varepsilon'_n/\varepsilon\approx 1+\varepsilon/A$, so
\begin{equation}
\frac{|\varepsilon'_n-\varepsilon|}{\varepsilon}\sim\frac{\varepsilon}{A}
\label{eqn:F-correction}
\end{equation}
The correction is in fact even smaller than this algebraic estimate suggests. Accounting for the full lattice dynamics (rather than just the two-site reduction), the integrability of the Volterra chain~\cite{kac_explicitly_1975} constrains the residual to be exponentially suppressed in the soliton--background ratio. As such, a single soliton in the Hermitian limit leaves essentially no trace on the background.

\paragraph{Uniform wake offset from non-Hermiticity.} In the non-Hermitian case ($\va{a}\neq \vb{0}$, with the scalar reduction of Eq.~(\ref{eq:HN_model})), the conservation law Eq.~(\ref{eqn:F-Manakov}) is broken in a precisely quantifiable way. Taking the logarithmic derivative of $\dot\psi_n = \psi_n\bigl[r\psi_{n-1}-(r-a)\psi_{n+1}\bigr]$ and summing over sites, the telescoping cancellation is now imperfect and leaves the exact identity (up to boundary terms)
\begin{equation}
\dv{t}\mathcal{M} = \dv{t}\sum_n\ln\psi_n = a\sum_n\psi_n
\label{eqn:F-nH-balance}
\end{equation}
This identity fixes the budget of logarithmic mass generated per unit time, and its bookkeeping over one site propagation (duration $\Delta t_n = \tau_n/(rA_n)$, with $A_n$ the local peak amplitude and $\tau_n = \ln(A_n/\varepsilon)$) determines the wake exactly to leading order. Three destinations absorb the budget, the first being the far background, where every site obeys $\dot\psi_m \approx a\varepsilon\,\psi_m$, a spatially uniform drift $\varepsilon(t)\approx\varepsilon\,e^{a\varepsilon t}$ on the long timescale $(a\varepsilon)^{-1}$, which accounts for the background portion of $\sum_n\psi_n$. Second, the soliton peak absorbs $\Delta\ln A = \ln(1+a) \approx a$ per hop, by the two-site mass balance of Eq.~(\ref{eq:mass_gain}). Third, the remainder of the peak-region budget, $a A_n\Delta t_n - a = a(\tau_n - 1)$, is deposited at the site the soliton has just vacated, giving
\begin{equation}
\boxed{\;\ln\frac{\varepsilon'_n}{\varepsilon} = a\,(\tau_n-1)
\qquad\Longleftrightarrow\qquad
\varepsilon'_n = \varepsilon\left(\frac{A_n}{\varepsilon}\right)^{a} e^{-a}\;}
\label{eqn:F-nH-wake}
\end{equation}
A soliton that gains amplitude ($a>0$) therefore leaves a wake \emph{enhanced} above $\varepsilon$, while a decaying soliton ($a<0$) leaves a suppressed wake $\varepsilon'_n = \varepsilon(\varepsilon/A_n)^{|a|}e^{|a|}$. The sign of the wake offset thus tracks the sign of the channel's gain. To leading order in $a$ the offset is spatially uniform, with a weak second-order position dependence entering through $\tau_n = \tau + a\,n$. In spinful braiding dynamics, counter-propagating channels carry opposite gains $g_\pm$ (Appendix~\ref{app:NH_spinful}) and hence opposite wake offsets, consistent with the opposite background displacements of the two spin channels visible in Fig.~\ref{fig:4}(b).

Crucially, neither the uniform drift nor the wake offset constitutes a detectable \emph{imprint} in the sense of Appendix~\ref{appendix:protocol}, since both are spatially featureless. The digitized memory variable $m_\alpha(n)$ of Eq.~(\ref{eqn:D4}), referenced to the local neighbourhood background (Eq.~(\ref{eqn:D3})), remains identically zero in the single-soliton wake.

\subsection{Elastic collisions without internal components}\label{subsec:sig-collision}

We now consider the collision of two solitons with amplitudes $A_1>A_2$ (and hence $v_1>v_2$, cf.\ Eq.~(\ref{eqn:soliton_velocity})) on a uniform background $\varepsilon$. This corresponds to the configuration shown in Fig.~\ref{fig:3}(a) of the main text, where a fast soliton overtakes a slow one and the interaction is mediated by a carrier soliton that transfers population between the two.

In the Hermitian limit, the two-soliton scattering is exactly elastic and thereby time-reversal symmetric. Specifically, the soliton amplitudes are preserved up to interchange (the fast soliton emerges with the amplitude of the slow soliton, and vice versa), and the only lasting effect of the collision is a constant spatial shift of each worldline. We give a self-contained argument for the elasticity and for the restoration of the background, which are the two properties needed here. Besides the Manakov integral of Eq.~(\ref{eqn:F-Manakov}), the Hermitian chain conserves the total population, as summing Eq.~(\ref{eqn:E-ALVE}) over all sites gives $\dv{t}\sum_n\psi_n = r\sum_n(\psi_n\psi_{n-1}-\psi_n\psi_{n+1}) = 0$, since the two sums telescope into one another after the relabelling $n\to n+1$. Long before and long after the collision the two solitons are well separated, so that each conserved quantity is a sum of single-soliton contributions. These contributions depend only on the respective amplitude, namely $\sum_n(\psi_n-\varepsilon) = P(A_1) + P(A_2)$ and $\sum_n\ln(\psi_n/\varepsilon) = L(A_1) + L(A_2)$, where $P(A) = A[1+O(\sqrt{\varepsilon/A})]$ is the population carried by a soliton and $L(A) = 2\ln(A/\varepsilon)[1+O(1/\tau)]$ its logarithmic weight (the peak contributes $\ln(A/\varepsilon)$ and its two neighbours, at $\sqrt{A\varepsilon}$ in the steady profile of Fig.~\ref{fig:S1}, contribute $\tfrac{1}{2}\ln(A/\varepsilon)$ each). Any residual population or logarithmic weight left on the background would have to be subtracted from the outgoing solitons. Since $P$ and $L$ are independent functions of the amplitude, the two conservation laws admit only the solutions $\{A_1',A_2'\} = \{A_1,A_2\}$ for the outgoing amplitudes, and leave no budget for a residual on the background. For the Volterra chain this conclusion is exact, since the collision is described by the two-soliton solution of the inverse-scattering method~\cite{kac_explicitly_1975,manakov_complete_1975}. In this solution, the solitons exchange their amplitudes through the carrier soliton of Fig.~\ref{fig:3}(a) and each worldline is displaced by a constant number of sites that depends on the two amplitudes (the phase shift familiar from the Toda lattice~\cite{toda_theory_1989}). While the explicit value of this shift is not needed for the memory scheme, it is crucial that the background at the collision site is fully restored to $\varepsilon$ as $t\to\infty$.

When $\va{a}\neq \vb{0}$, the collision becomes inelastic, since the exponential gain $e^{ax_s}$ experienced by each soliton depends on its instantaneous position, and the carrier soliton acquires its own non-Hermitian amplification during the finite collision duration $\Delta t_{\mathrm{coll}}$. This breaks the exact amplitude exchange and leaves a residual perturbation in the collision region, which vanishes as $a\to0$ and is spatially smooth. Specifically, it extends over the several sites traversed by the carrier soliton during the exchange, and it carries no sign structure tied to the order in which the solitons arrived. It therefore does not produce a sharp, localized imprint suitable for the digital read-out of Appendix~\ref{appendix:protocol}, and we do not pursue it further. The braiding imprints of the following subsection arise from a different mechanism, the spin-flip coupling, and are present already at $\va{a}=\vb{0}$.

At this stage, we have motivated the need for \emph{internal spin degrees of freedom, which are essential for permanent imprint generation}. Without spin, the collision is either exactly elastic (Hermitian) or produces only weak, spatially extended perturbations (non-Hermitian). It is the spin--spin interaction between soliton components that provides the mechanism for depositing a localized, chirally signed imprint at the collision site.

\subsection{Over- and under-crossings from spin-dependent collisions}\label{subsec:sig-spin}

We now come to the central mechanism underpinning this work, namely the spin-dependent collision. With $q=2|S|+1$ internal components per site, the evolution is governed by the component-resolved nH-ALVE (Eq.~(\ref{eq:spinful_eom})), in which each site is fed by its left neighbour through the coupling matrix $r\,\va{d}\cdot\hat{\va{S}}$ and drained into its right neighbour through $r\,(\va{d}-\va{a})\cdot\hat{\va{S}}$. Two solitons carrying distinct spins interact through the off-diagonal (spin-flip) couplings parameterized by $d_x$ and, in the non-Hermitian case, $a_x$.

\subsubsection{Population transfer at the collision site}

At the collision site $n_c$, where both soliton peaks are simultaneously present, the off-diagonal coupling $d_x\hat{S}_x$ drives population transfer between spin channels. We examine this process in detail for the $|S|=1/2$ case, where the intra-generation coupling takes the form $\va{d}\cdot\hat{\va{S}}=d_x\sigma_x+d_z\sigma_z$ (with $d_y=0$ as established in the main text).

Consider two solitons, with soliton 1 initialized to the spin-up state $(\varepsilon,A_1)^T$ and soliton 2 to the spin-down state $(A_2,\varepsilon)^T$, as in the set-up of Fig.~\ref{fig:3}(b) with $\va{d}=(0.2,0,0.2)^T$. When the solitons are well separated, each propagates independently through the lattice with velocity (Eq.~(\ref{eq:velocity_half})) governed by the diagonal coupling $d_z$, namely
\begin{equation}
v_\alpha \approx \frac{r\,d_z\,A_\alpha}{\ln(A_\alpha/\varepsilon)}
\label{eqn:F-spin-vel}
\end{equation}
At the collision site, both solitons are simultaneously present, and the $\hat{S}_x$ coupling drives inter-channel population transfer at a rate
\begin{equation}
\dot\psi_{n_c,\uparrow}\big|_{\mathrm{flip}} \approx r\,d_x\,\psi_{n_c,\uparrow}\,\psi_{n_c,\downarrow}
\label{eqn:F-flip-rate}
\end{equation}
Here we have extracted the off-diagonal matrix element of $\hat{S}_x=\sigma_x$ for $|S|=1/2$. Because the two solitons are counter-propagating, their relative speed is $v_1+v_2$, and the coupling is active for the time the two peaks take to cross the overlap region of approximately one lattice site, i.e.,
\begin{equation}
\Delta t_{\mathrm{coll}}\sim \frac{1}{v_1+v_2}
\label{eqn:F-tcoll}
\end{equation}
which we evaluate explicitly below (Eq.~(\ref{eqn:F-tcoll-derived})).

The key point is that the $d_x$ coupling transfers population \emph{between} spin channels, and this transfer is generically \emph{asymmetric} whenever $A_1\neq A_2$. During the collision, the faster soliton (with larger amplitude at the overlap region) donates more population per unit time than the slower soliton can absorb, leaving a net residual at the collision site. Because the transfer goes from $\uparrow$ to $\downarrow$ and vice versa simultaneously, this residual takes opposite signs in the two spin channels.

\subsubsection{Scale and sign of the residual imprint}\label{subsubsec:residual}

After the collision, each spin channel retains a persistent deviation from $\varepsilon$ at the collision site, whose scaling we now derive from the inter-spin-channel dynamics.

\begin{figure}[htb]
    \centering
    \includegraphics[width=\linewidth]{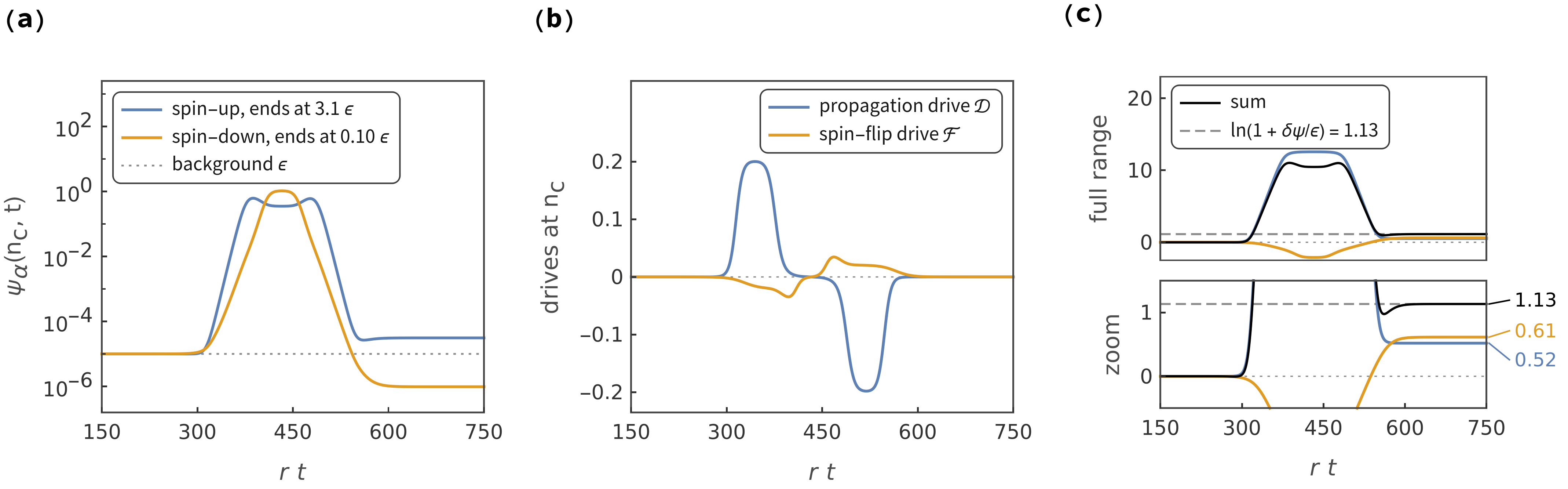}
    \caption{\textbf{A collision leaves a net residual in both the propagation and the spin-flip drives of Eqs.~(\ref{eqn:F-eom-up})--(\ref{eqn:F-eom-down}) at the collision site.} Hermitian $|S|=1/2$ simulation with $r=1$, $\va{d}=(0.05,0,0.2)^T$, $\va{a}=\vb{0}$, $\varepsilon=10^{-5}$ ($\tau = 11.5$) on $N=60$ sites: a spin-up soliton of amplitude $A_1 = 1$ launched at site 10 moves rightward and a spin-down soliton of amplitude $A_2=0.4$ launched at site 21 moves leftward, each prepared with its steady three-site profile; they meet at $rt\approx407$ at the collision site $n_c=17$ and separate again. \textbf{(a)} Populations $\psi_{n_c,\uparrow}$ (blue) and $\psi_{n_c,\downarrow}$ (orange) at the collision site, on a logarithmic scale; the two pulses pass in succession and the site is left at $3.1\,\varepsilon$ in the spin-up channel and $0.10\,\varepsilon$ in the spin-down channel, i.e.\ $\delta\psi_\uparrow(n_c) = +2.1\,\varepsilon$ and $\delta\psi_\downarrow(n_c) = -0.90\,\varepsilon$. \textbf{(b)} The two contributions to $\mathrm{d}\ln\psi_{n_c,\uparrow}/\mathrm{d}t$ in Eq.~(\ref{eqn:F-log-up}): the diagonal (propagation) drive $\mathcal{D}^{(\uparrow)}_{n_c}$ (blue) and the off-diagonal (spin-flip) drive $\mathcal{F}^{(\uparrow)}_{n_c}$ (orange), computed from the simulated neighbouring sites. \textbf{(c)} Their running time integrals and their sum (black), which reproduces $\ln[\psi_{n_c,\uparrow}(t)/\varepsilon]$ exactly; the dashed line is $\ln(1+\delta\psi_\uparrow/\varepsilon) = 1.13$ from the final state (upper strip: full range; lower strip: enlargement of the late-time plateaus). For an isolated passage both integrals return to zero. In the collision the spin-flip integral settles at $+0.61$, and the diagonal integral also retains a contribution, $+0.52$, because the spin-flip coupling delays the spin-up pulse at $n_c\pm1$ so that its ingress and egress lobes no longer cancel; both contributions vanish as $d_x\to0$. The resulting imprint, $+2.1\,\varepsilon$, is within a factor of two of the scaling estimate of Eq.~(\ref{eqn:F-sig-scale}), $\varepsilon\tau(d_x/d_z)(A_1-A_2)/(A_1+A_2) = 1.2\,\varepsilon$, and its sign is that of $A_1 - A_2$ for all impact phases tested, with the spin-down channel always acquiring the opposite sign.
    \label{fig:S7}}
\end{figure}

\paragraph{Two-channel equations of motion.} For $|S|=1/2$, the intra-generation coupling is $\va{d}\cdot\hat{\va{S}}=d_x\sigma_x+d_z\sigma_z$ (with $d_y=0$), giving the matrix
\begin{equation}
\va{d}\cdot\hat{\va{S}}=\begin{pmatrix} d_z & d_x \\ d_x & -d_z\end{pmatrix}
\label{eqn:F-coupling-matrix}
\end{equation}
The multicomponent ALVE (Eqs.~(\ref{eqn:ALVE}) and (\ref{eqn:hamiltonian}), in the Hermitian limit $\va{a}=\vb{0}$) then gives the site-resolved equations of motion for each spin channel as
\begin{align}
\dot\psi_{n,\uparrow} &= r\,\psi_{n,\uparrow}\bigl[d_z\bigl(\psi_{n-1,\uparrow}-\psi_{n+1,\uparrow}\bigr)+d_x\bigl(\psi_{n-1,\downarrow}-\psi_{n+1,\downarrow}\bigr)\bigr] \label{eqn:F-eom-up}\\[6pt]
\dot\psi_{n,\downarrow} &= r\,\psi_{n,\downarrow}\bigl[d_x\bigl(\psi_{n-1,\uparrow}-\psi_{n+1,\uparrow}\bigr)-d_z\bigl(\psi_{n-1,\downarrow}-\psi_{n+1,\downarrow}\bigr)\bigr] \label{eqn:F-eom-down}
\end{align}
where the relative sign in the $d_z$ term arises from the $\pm1$ diagonal entries of $\sigma_z$. Physically, the $+d_z$ coupling drives rightward propagation of the spin-$\uparrow$ soliton, while the $-d_z$ coupling drives leftward propagation of the spin-$\downarrow$ soliton. The off-diagonal $d_x$ terms couple the two channels and are responsible for the spin-dependent imprints. Fig.~\ref{fig:S7} illustrates Eqs.~(\ref{eqn:F-eom-up})--(\ref{eqn:F-eom-down}) at the collision site of a simulated spin-up/spin-down collision, separating the diagonal and off-diagonal drives and their time integrals.

\paragraph{Propagation and spin-flip drives.} To isolate the origin of the residual, we take the logarithmic derivative of Eqs.~(\ref{eqn:F-eom-up}) and (\ref{eqn:F-eom-down}). This removes the non-linear prefactor $\psi_{n,\alpha}$ and yields
\begin{align}
\frac{d}{dt}\ln\psi_{n,\uparrow} &= \underbrace{r\,d_z\bigl(\psi_{n-1,\uparrow}-\psi_{n+1,\uparrow}\bigr)}_{\displaystyle\mathcal{D}_n^{(\uparrow)}\,:\;\text{diagonal (propagation)}}+\underbrace{r\,d_x\bigl(\psi_{n-1,\downarrow}-\psi_{n+1,\downarrow}\bigr)}_{\displaystyle\mathcal{F}_n^{(\uparrow)}\,:\;\text{off-diagonal (spin-flip)}} \label{eqn:F-log-up}\\[6pt]
\frac{d}{dt}\ln\psi_{n,\downarrow} &= \underbrace{r\,d_x\bigl(\psi_{n-1,\uparrow}-\psi_{n+1,\uparrow}\bigr)}_{\displaystyle\mathcal{F}_n^{(\downarrow)}\,:\;\text{off-diagonal (spin-flip)}}+\underbrace{(-r\,d_z)\bigl(\psi_{n-1,\downarrow}-\psi_{n+1,\downarrow}\bigr)}_{\displaystyle\mathcal{D}_n^{(\downarrow)}\,:\;\text{diagonal (propagation)}} \label{eqn:F-log-down}
\end{align}
The diagonal terms $\mathcal{D}_n^{(\alpha)}$ drive the propagation of each soliton independently and are the same terms analysed in Appendix~\ref{subsec:sig-single}, where we showed that their contribution to the background residual over time vanishes for an unperturbed passage. The off-diagonal terms $\mathcal{F}_n^{(\alpha)}$ couple the two channels through the spin-flip interaction and are the source of the collision imprint. Besides contributing directly, they also perturb the timing of each soliton's own pulse during the collision, so that the diagonal integrals no longer cancel exactly either (Fig.~\ref{fig:S7}(c)). Since both effects vanish as $d_x \to 0$, we now analyse the direct contribution in detail, which sets the scale and the sign of the residual.

\paragraph{Time-integrated residual at the collision site.} The total change in $\ln\psi_{n_c,\uparrow}$ from the initial time ($\psi_{n_c,\uparrow}=\varepsilon$) to the final time ($\psi_{n_c,\uparrow}=\varepsilon+\delta\psi^{(\mathrm{sig})}_\uparrow$) is obtained by integrating Eq.~(\ref{eqn:F-log-up}) over all time, giving
\begin{equation}
\ln\frac{\varepsilon+\delta\psi^{(\mathrm{sig})}_\uparrow}{\varepsilon} = \underbrace{\int_{-\infty}^{+\infty}\mathcal{D}_{n_c}^{(\uparrow)}(t)\,dt}_{\displaystyle= \;0\;\text{for an unperturbed passage}} + \int_{-\infty}^{+\infty}\mathcal{F}_{n_c}^{(\uparrow)}(t)\,dt
\label{eqn:F-total-change}
\end{equation}
The first integral vanishes when the diagonal coupling drives the spin-up soliton through $n_c$ undisturbed and restores the background, as established in the single-soliton analysis of Appendix~\ref{subsec:sig-single}. In the collision, however, it retains a contribution of the same order as the second, induced by the spin-flip coupling (Fig.~\ref{fig:S7}(c)), which we absorb into the order-one prefactors of the scaling estimate below. The residual therefore originates from the off-diagonal coupling, and to leading order we write
\begin{equation}
\ln\!\left(1+\frac{\delta\psi^{(\mathrm{sig})}_\uparrow}{\varepsilon}\right) = r\,d_x\int_{-\infty}^{+\infty}\bigl[\psi_{n_c-1,\downarrow}(t)-\psi_{n_c+1,\downarrow}(t)\bigr]\,dt
\label{eqn:F-residual-integral}
\end{equation}
We denote the right-hand side as $r\,d_x\,\mathcal{I}_\downarrow(n_c)$, where $\mathcal{I}_\downarrow(n_c)$ is the time-integrated spatial gradient of the spin-down soliton profile evaluated at the neighbours of the collision site.

\paragraph{Vanishing of $\mathcal{I}_\downarrow(n_c)$ for an isolated soliton.} For an isolated spin-down soliton propagating leftward through a uniform background $\varepsilon$, the temporal profile at each site $m$ is the flat-topped pulse of Appendix~\ref{app:logistic} (Eq.~(\ref{eq:pulse_profile})),
\begin{equation}
\psi_{m,\downarrow}^{(0)}(t)\approx\varepsilon + A_2\,P\bigl(t-t_m\bigr)
\label{eqn:F-logistic-down}
\end{equation}
where $P$ is the normalised single-site pulse and $t_m$ is the pulse-centre time at site $m$. The pulse consists of a logistic rise of steepness $\gamma_2=r\,d_z\,(A_2+\varepsilon)$, a plateau of unit height, and a mirror-image fall, and is therefore \emph{even} about its centre. For leftward propagation, the soliton reaches $n_c+1$ before $n_c-1$, so $t_{n_c+1}<t_{n_c}<t_{n_c-1}$, with the propagation time
\begin{equation}
\tau_{\mathrm{hop},2}=t_{n_c-1}-t_{n_c}=t_{n_c}-t_{n_c+1}=\frac{\ln(A_2/\varepsilon)}{r\,d_z\,(A_2+\varepsilon)}
\label{eqn:F-thop-2}
\end{equation}
derived from an inversion of Eq.~(\ref{eqn:F-spin-vel}).

The spatial gradient $\psi_{n_c-1,\downarrow}^{(0)}-\psi_{n_c+1,\downarrow}^{(0)}$ is therefore the difference of two identical pulses separated in time by $2\tau_{\mathrm{hop},2}$, i.e., the pulse at $n_c+1$ (early) minus the pulse at $n_c-1$ (late). For an isolated soliton, the early and late pulses have identical (even) shapes, differing only by a time translation. Their difference is an antisymmetric (odd) function of time about the midpoint $t_{n_c}$, and its integral over $(-\infty,+\infty)$ vanishes exactly, i.e.,
\begin{equation}
\mathcal{I}_\downarrow^{(0)}(n_c)=\int_{-\infty}^{+\infty}\bigl[\psi_{n_c-1,\downarrow}^{(0)}(t)-\psi_{n_c+1,\downarrow}^{(0)}(t)\bigr]\,dt=0
\label{eqn:F-I0-zero}
\end{equation}

\paragraph{Symmetry breaking by the spin-up soliton.} The integral $\mathcal{I}_\downarrow(n_c)$ is rendered nonzero by the presence of the spin-up soliton at the collision site, which perturbs the spin-down soliton profile and breaks the odd symmetry. To compute this correction, we write the spin-down amplitude as $\psi_{n,\downarrow}=\psi_{n,\downarrow}^{(0)}+\psi_{n,\downarrow}^{(1)}$, where $\psi_{n,\downarrow}^{(1)}$ is the first-order correction in $d_x/d_z$. From Eq.~(\ref{eqn:F-eom-down}), the perturbation satisfies
\begin{equation}
\dot\psi_{n,\downarrow}^{(1)}=\psi_{n,\downarrow}^{(0)}\cdot r\,d_x\bigl(\psi_{n-1,\uparrow}^{(0)}-\psi_{n+1,\uparrow}^{(0)}\bigr)+(\text{diagonal terms that shift the soliton profile})
\label{eqn:F-pert-down}
\end{equation}
The first term is the spin-flip source, which is non-zero only when the spin-up soliton is in the neighbourhood of site $n$ (so that $\psi_{n\pm1,\uparrow}^{(0)}\gg\varepsilon$). The diagonal terms merely shift the soliton timing and do not contribute to the net integral $\mathcal{I}_\downarrow$. The spin-flip source has a definite time asymmetry because the spin-up soliton (propagating rightward) passes through $n_c$ at a specific time relative to the spin-down soliton (propagating leftward). This asymmetry is controlled by the \emph{relative velocity} of the two solitons, and hence by the amplitude difference $A_1-A_2$.

To extract the scaling, we note that the spin-flip source $r\,d_x\,\psi_{n,\downarrow}^{(0)}\cdot(\psi_{n-1,\uparrow}^{(0)}-\psi_{n+1,\uparrow}^{(0)})$ has magnitude $\sim r\,d_x\,A_2\cdot A_1$ and acts for the collision duration $\Delta t_{\mathrm{coll}}$. The gross inter-channel transfer accumulated during the collision is therefore
\begin{equation}
\psi_{n_c,\downarrow}^{(1)}\sim r\,d_x\,A_1\,A_2\,\Delta t_{\mathrm{coll}}
\label{eqn:F-pert-scale}
\end{equation}
Most of this transfer, however, is carried away by the departing solitons, and the residual left \emph{at the collision site} is controlled by the ingress--egress asymmetry quantified below. The collision duration $\Delta t_{\mathrm{coll}}$ is the time during which both soliton peaks overlap at $n_c$. This is set by the relative velocity $\Delta v=v_1+v_2$ (the solitons are counter-propagating, so their speeds add). Using the velocity law $v_\alpha=r\,d_z\,A_\alpha/\ln(A_\alpha/\varepsilon)$ and taking $\ln(A_1/\varepsilon)\approx\ln(A_2/\varepsilon)\equiv\tau$ for simplicity, we obtain
\begin{equation}
\Delta v = r\,d_z\,\frac{A_1+A_2}{\tau}
\label{eqn:F-rel-vel}
\end{equation}
The overlap region extends over $\sim 1$ lattice site (the soliton width), so the collision duration is
\begin{equation}
\Delta t_{\mathrm{coll}}\sim\frac{1}{\Delta v}=\frac{\tau}{r\,d_z\,(A_1+A_2)}
\label{eqn:F-tcoll-derived}
\end{equation}

\paragraph{Ingress--egress asymmetry of the collision.}
Consider the collision in the reference frame centered at the collision midpoint. In this frame, the spin-up soliton approaches from the left with effective speed $\sim v_1$, and the spin-down soliton from the right with speed $\sim v_2$. The spin-flip coupling $d_x$ generates a perturbation that has two contributions, corresponding to the ``ingress'' phase (solitons approaching) and the ``egress'' phase (solitons separating). In the ingress phase, the faster soliton is advancing into the collision region, creating a spin-flip source with one sign. In the egress phase, the faster soliton is pulling away, creating a source with the opposite sign.

If $A_1=A_2$ (and hence $v_1=v_2$), the collision is symmetric under time reversal about the midpoint, and the ingress and egress contributions cancel exactly. The integral $\mathcal{I}_\downarrow(n_c)$ then vanishes and produces no residual, which is a type of $\mathcal{PT}$ symmetry.

When $A_1\neq A_2$, the time-reversal symmetry is broken, and the faster soliton spends less time in the collision region during egress than during ingress (or vice versa), such that the two contributions no longer cancel. The net asymmetry is proportional to the velocity difference $\Delta v_{\mathrm{asym}}\equiv v_1-v_2\propto A_1-A_2$, divided by the total velocity $v_1+v_2\propto A_1+A_2$. The fractional asymmetry of the integral is therefore
\begin{equation}
\frac{\mathcal{I}_\downarrow(n_c)}{\mathcal{I}_\downarrow^{(\mathrm{max})}}\sim\frac{v_1-v_2}{v_1+v_2}=\frac{A_1-A_2}{A_1+A_2}
\label{eqn:F-asymmetry}
\end{equation}

\paragraph{Scaling law of the residual.} We now collect the estimates and carefully track dimensions. The off-diagonal integral in Eq.~(\ref{eqn:F-residual-integral}) is $r\,d_x\,\mathcal{I}_\downarrow(n_c)$, which must be dimensionless (since it equals $\ln(1+\delta\psi/\varepsilon)$).

During the collision, the spatial gradient of the spin-down soliton at $n_c$ has peak magnitude $\sim A_2$ and persists for the propagation time $\tau_{\mathrm{hop},2}$ of Eq.~(\ref{eqn:F-thop-2}) (equivalently, the single-site pulse of Eq.~(\ref{eqn:F-logistic-down}) has time-integrated area $A_2\,\tau_{\mathrm{hop},2}$). The unperturbed time integral therefore has magnitude
\begin{equation}
|\mathcal{I}_\downarrow^{(\mathrm{symm})}|\sim A_2\cdot\tau_{\mathrm{hop},2} = \frac{\ln(A_2/\varepsilon)}{r\,d_z\,(1+\varepsilon/A_2)}\;\xrightarrow{A_2\gg\varepsilon}\;\frac{\ln(A_2/\varepsilon)}{r\,d_z}
\label{eqn:F-I-scale}
\end{equation}
which is the magnitude of each of the (cancelling) ingress and egress half-integrals. The net asymmetry, as derived in Eq.~(\ref{eqn:F-asymmetry}), contributes a fraction $(A_1-A_2)/(A_1+A_2)$, giving
\begin{equation}
\mathcal{I}_\downarrow(n_c)\sim\frac{\ln(A_2/\varepsilon)}{r\,d_z}\cdot\frac{A_1-A_2}{A_1+A_2}
\label{eqn:F-I-net}
\end{equation}
One can verify that $r\,d_x\,\mathcal{I}_\downarrow(n_c)$ is indeed dimensionless, since $r$ has dimensions of $[\mathrm{amplitude}\cdot\mathrm{time}]^{-1}$ (from $\dot\psi_n=r\psi_n(\cdots)$), so $r\times[\mathrm{amplitude}\cdot\mathrm{time}]=1$. The result is
\begin{equation}
\frac{\delta\psi^{(\mathrm{sig})}_\uparrow(n_c)}{\varepsilon}\sim\frac{d_x}{d_z}\,\ln\!\left(\frac{A_2}{\varepsilon}\right)\,\frac{A_1-A_2}{A_1+A_2}
\label{eqn:F-residual-ratio}
\end{equation}
Writing $\tau\equiv\ln(A/\varepsilon)$ for solitons of comparable amplitude $A_1\sim A_2\sim A$ (as used throughout the main text), this becomes
\begin{equation}
\boxed{\delta\psi^{(\mathrm{sig})}_\uparrow(n_c)\sim\varepsilon\,\tau\,\frac{d_x}{d_z}\,\frac{A_1-A_2}{A_1+A_2}}
\label{eqn:F-sig-scale}
\end{equation}
where $\tau=\ln(A/\varepsilon)$ is the characteristic logarithmic scale introduced in the velocity derivation (Appendix~\ref{A1:hermitian_soliton}), and is also the number of $e$-foldings separating the soliton peak from the background. For the parameters of Fig.~\ref{fig:5} ($A=5$, $\varepsilon=10^{-8}$), one has $\tau\approx 20$.

Having obtained the scaling law for the collision imprint, we note four points.

(i) The overall scale $\varepsilon$ reflects the fact that the imprint is a small deviation of the \emph{background} field. The solitons themselves carry amplitudes of order $A\gg\varepsilon$, but the soliton propagation process (Appendix~\ref{A1:hermitian_soliton}) restores the background to $\varepsilon$ after each transit, such that only a small residual from the collision-induced perturbation survives.

(ii) The logarithmic factor $\tau=\ln(A/\varepsilon)$ arises because the collision perturbs the soliton profile over a time window of order $\tau_{\mathrm{hop}}\sim\tau/(rA)$, during which the spin-flip coupling acts on an amplitude of order $A$. The product of these two scales yields a contribution proportional to $\tau$, reflecting the logarithmic separation between the soliton and the background.

(iii) The ratio $d_x/d_z$ is the perturbative parameter controlling the strength of the spin-flip coupling relative to the propagation coupling. When $d_x=0$, the two channels decouple and the collision becomes elastic in each channel independently, producing no residual.

(iv) The factor $(A_1-A_2)/(A_1+A_2)$ encodes the kinematic asymmetry of the collision, as it measures the fractional velocity difference between the two solitons, which controls the degree to which the time-reversal symmetry of the collision is broken. When $A_1=A_2$, the collision is $\mathcal{PT}$-symmetric and the ingress and egress contributions to the spin-flip integral cancel exactly.

\paragraph{Opposite imprints in the two spin channels.} An identical analysis for the spin-down channel, starting from the logarithmic derivative Eq.~(\ref{eqn:F-log-down}), gives
\begin{equation}
\ln\!\left(1+\frac{\delta\psi^{(\mathrm{sig})}_\downarrow(n_c)}{\varepsilon}\right) = r\,d_x\int_{-\infty}^{+\infty}\bigl[\psi_{n_c-1,\uparrow}(t)-\psi_{n_c+1,\uparrow}(t)\bigr]\,dt
\label{eqn:F-residual-down}
\end{equation}
The integral $\mathcal{I}_\uparrow(n_c)$ now involves the spin-up soliton gradient. Because the spin-up soliton propagates \emph{rightward} (opposite to the spin-down soliton), the spatial gradient $\psi_{n_c-1,\uparrow}-\psi_{n_c+1,\uparrow}$ has the opposite sign convention relative to the collision midpoint. Repeating the symmetry-breaking analysis, the asymmetry factor acquires a relative sign,
\begin{equation}
\mathcal{I}_\uparrow(n_c)\sim -\frac{\ln(A_1/\varepsilon)}{r\,d_z}\cdot\frac{A_1-A_2}{A_1+A_2}
\label{eqn:F-I-up}
\end{equation}
where the overall minus sign arises from the reversed propagation direction. This gives
\begin{equation}
\delta\psi^{(\mathrm{sig})}_\downarrow(n_c)\sim -\varepsilon\,\tau\,\frac{d_x}{d_z}\,\frac{A_1-A_2}{A_1+A_2}
\label{eqn:F-sig-down}
\end{equation}
and therefore the anti-correlation
\begin{equation}
\boxed{\delta\psi^{(\mathrm{sig})}_\uparrow(n_c)\approx-\delta\psi^{(\mathrm{sig})}_\downarrow(n_c)}
\label{eqn:F-opposite}
\end{equation}
This anti-correlation is a direct consequence of the locally mass-compensating nature of the $\sigma_x$ coupling, since what is transferred into the $\uparrow$ channel at site $n_c$ is drawn from the $\downarrow$ channel at the same site. This is what motivates using the $S=0$ state in a $|S|=1$ system as a read-out channel, and we shall now extend this feature to generic spin systems with $|S|>1/2$.

\subsubsection{Three-strand braid for $|S|=1$}\label{subsubsec:spin1}

The generalization to $|S|=1$ involves three internal degrees of freedom per site, labeled by $(1,0,0)$, $(0,1,0)$, and $(0,0,1)$ in the component basis. The spin matrices are the standard spin-1 representations (Eq.~(\ref{eqn:spin_1_matrix})),
\begin{equation}
\hat{S}_x=\frac{1}{\sqrt{2}}\begin{pmatrix} 0&1&0\\1&0&1\\0&1&0\end{pmatrix},\quad \hat{S}_z=\begin{pmatrix} 1&0&0\\0&0&0\\0&0&-1\end{pmatrix}
\end{equation}
The off-diagonal structure of $\hat{S}_x$ now connects only adjacent spin components, namely $(1,0,0)\leftrightarrow(0,1,0)$ and $(0,1,0)\leftrightarrow(0,0,1)$. Crucially, $(1,0,0)$ and $(0,0,1)$ are \emph{not} directly coupled by $\hat{S}_x$, but interact only through the intermediate component $(0,1,0)$.

This adjacency structure maps directly onto the braid group $B_3$, which is generated by the two elementary crossings $\sigma_1$ (a crossing between strands 1 and 2) and $\sigma_2$ (a crossing between strands 2 and 3). The physical mechanism that selects which generator is activated at each collision site is determined by \emph{which pair of spin components is involved}. Specifically, a collision between the $(1,0,0)$ and $(0,1,0)$ solitons produces a $\sigma_1$ or $\sigma_1^{-1}$ crossing, while a collision between the $(0,1,0)$ and $(0,0,1)$ solitons produces a $\sigma_2$ or $\sigma_2^{-1}$ crossing.

Consider the concrete set-up of Fig.~\ref{fig:5} with parameters $\va{d}=(0.22,0,0.2)^T$, $\va{a}=(0.07,0,0.06)^T$, $r=1$, $\varepsilon=10^{-8}$, and initial conditions $\bm{\psi}(n{=}0)=(7A,\varepsilon,\varepsilon)^T$, $\bm{\psi}(n{=}10)=(\varepsilon,5A,\varepsilon)^T$, $\bm{\psi}(n{=}20)=(\varepsilon,\varepsilon,A)^T$ with $A=5$. The three solitons are initialized with distinct amplitudes and distinct spin projections, so that each pair collides with a well-defined amplitude asymmetry.

The $(0,1,0)$ spin component serves as the read-out channel $\alpha_\star$ because it participates in both types of crossing ($\sigma_1$ and $\sigma_2$) and therefore captures the full braid information through a single channel. Two cases arise at each collision site $n_j$.

(a) If the collision involves the $(1,0,0)$ and $(0,1,0)$ strands, then the $d_x$ coupling transfers population between these two channels. When the $(1,0,0)$-soliton arrives faster (larger instantaneous amplitude), the residual in the $(0,1,0)$ channel is positive, i.e., $\delta\psi_{(0,1,0)}(n_j)>0$, an under-crossing ($\sigma_1$, denoted ``b''). The reverse ordering gives $\delta\psi_{(0,1,0)}(n_j)<0$, an over-crossing ($\sigma_1^{-1}$, denoted ``B'').

(b) If the collision involves the $(0,1,0)$ and $(0,0,1)$ strands, the same mechanism applies with the $\hat{S}_x$ matrix element connecting these components. When the $(0,1,0)$-soliton has larger amplitude, the residual in the $(0,1,0)$ channel is depressed, i.e., $\delta\psi_{(0,1,0)}(n_j)<0$, now interpreted as an under-crossing of the second pair ($\sigma_2$, denoted ``a''). The reverse gives an over-crossing ($\sigma_2^{-1}$, denoted ``A'').

Reading from left to right across the late-time background profile of the $(0,1,0)$ component (Fig.~\ref{fig:5}(b,c)), the ordering and signs of the detected deviations exactly reproduce the braiding sequence ``bbAbAbAbAbAbbAbA'' established from the Feynman-diagram analysis of the soliton trajectories. The associated Alexander polynomial, computed via the reduced Burau representation (Appendix~\ref{app:burau}), is
\begin{equation}
\Delta_K(\omega)=1-8\omega+30\omega^2-74\omega^3+\cdots+\omega^{14}
\label{eqn:F-alex-example}
\end{equation}
That this topological invariant can be reconstructed from the static late-time lattice read-out is the central demonstration of the memory protocol.

\subsubsection{Four-strand braid for $|S|=3/2$}\label{subsubsec:spin32}

The extension to $|S|=3/2$ involves four components per site and the braid group $B_4$, generated by three elementary crossings $\sigma_1$, $\sigma_2$, $\sigma_3$ corresponding to the three adjacent pairs. The spin-$3/2$ matrices (Eq.~(\ref{eqn:spin_3/2_matrix})) have off-diagonal structure that connects components 1--2, 2--3, and 3--4, in direct analogy with the $|S|=1$ case.

The example of Fig.~\ref{fig:6} uses this system and produces the braiding sequence ``BCaBCcaBA''. The decoding of the crossing orientations from the background lattice now requires two read-out channels, $(0,1,0,0)$ and $(0,0,1,0)$, since a single channel can only distinguish crossings that involve that channel's spin component. Together, these two channels provide a decoding map $\mathcal{D}$ (Eq.~(\ref{eq:D-decoder})) that uniquely identifies each of the six possible crossings $\{\sigma_1^{\pm1},\sigma_2^{\pm1},\sigma_3^{\pm1}\}$.

The convention at the level of the read-out channels is as follows. A collision between the $(1,0,0,0)$ and $(0,1,0,0)$ strands (type $\sigma_1$) produces an imprint in the $(0,1,0,0)$ channel but not in $(0,0,1,0)$. Conversely, a collision between $(0,0,1,0)$ and $(0,0,0,1)$ (type $\sigma_3$) produces an imprint in $(0,0,1,0)$ but not in $(0,1,0,0)$. A collision between $(0,1,0,0)$ and $(0,0,1,0)$ (type $\sigma_2$) produces imprints in \emph{both} channels, with opposite signs, which provides a unique ``fingerprint'' for each crossing type.

Note that the sign conventions between the two read-out channels must be defined self-consistently. As discussed in the main text, adopting the convention of Sec.~\ref{subsec:readout} for the $(0,1,0,0)$ channel, self-consistency requires the reversed assignment in the $(0,0,1,0)$ channel, i.e., a $\sigma_2$ crossing recorded as a positive deviation in one channel appears as a negative deviation in the other. This sign reversal between adjacent read-out channels is a generic feature, which follows from the structure of $\hat{S}_x$, which couples adjacent components with equal matrix elements but transfers population in opposite directions relative to each channel's reference.

In the specific example of Fig.~\ref{fig:6}, the resulting braid is \emph{splittable}, with the Alexander polynomial evaluating to $\Delta_K(\omega)=0$ (Appendix~\ref{app:burau}). This is topologically equivalent to all other splittable braids, illustrating that the protocol can represent a variety of topologically distinct configurations including trivial ones.

\subsection{Crossing orientation under non-Hermiticity}\label{subsec:sig-nH}

The analysis above identifies the \emph{kinematic ordering} of soliton amplitudes as the mechanism that determines crossing orientation, to which non-Hermiticity contributes in two distinct ways.

First, and most importantly, non-Hermiticity \emph{curves the soliton trajectories}, enabling the repeated collisions that are necessary for non-trivial braiding. In the Hermitian limit, soliton worldlines are straight and any given pair of solitons can collide at most once. The NHSE, by continuously modifying the soliton amplitudes via $A\to Ae^{ax_s(t)}$, generates the curvature that allows solitons to re-encounter one another with reversed kinematic ordering. This is the mechanism that produces both over- and under-crossings from the same pair of spin components.

Second, the asymmetric coupling $(\va{d}-\va{a})$ in the backward direction modifies the spin-flip rate during each collision. This introduces a correction to the imprint amplitude, namely
\begin{equation}
\delta\psi^{(\mathrm{sig})}_\alpha(n_c)\;\to\;\delta\psi^{(\mathrm{sig})}_\alpha(n_c)\left[1+\mathcal{O}\!\left(\frac{|\va{a}|}{|\va{d}|}\right)\right]
\label{eqn:F-nH-correction}
\end{equation}
For $|\va{a}|\ll|\va{d}|$, the regime used in all main-text simulations (e.g.\ $\va{a}=(0.07,0,0.06)$ vs.\ $\va{d}=(0.22,0,0.2)$ in Fig.~\ref{fig:5}), this correction preserves the sign of the imprint and hence the crossing orientation. The non-Hermitian corrections become pronounced only when $|\va{a}|\sim|\va{d}|$, at which point the decoupling between spin channels breaks down and the braid structure itself becomes ill-defined.

\subsection{Hierarchy of ingredients for a signed imprint}\label{subsec:sig-summary}

(i) A \emph{single soliton} traversing a uniform background leaves no detectable trace, since the background is restored to $\varepsilon$ up to corrections exponentially suppressed in $A/\varepsilon$ (Eq.~(\ref{eqn:F-correction})). In the non-Hermitian case, a spatially featureless wake offset is generated (Eq.~(\ref{eqn:F-nH-wake})), but it carries no local structure and is transparent to the neighbourhood-referenced read-out, which establishes that imprints require \emph{two-body collisions}.

(ii) A \emph{spinless two-soliton collision} in the Hermitian limit produces only a phase shift (Appendix~\ref{subsec:sig-collision}) and restores the background exactly. Non-Hermiticity introduces a weak, spatially extended perturbation, but not a localized digital imprint, which establishes that imprints require \emph{internal spin}.

(iii) A \emph{spin-dependent collision} generates a localized, persistent, chirally signed imprint at the collision site (Eq.~(\ref{eqn:F-opposite})). The sign of the imprint in the reference channel determines whether the crossing is an over- or under-crossing. The spatial location of the imprint records which pair of spin components collided. Together, these determine the braid generator and its orientation, which is the complete information needed to reconstruct the braid word and compute topological invariants.

(iv) \emph{Non-Hermiticity} is required to curve soliton trajectories so that repeated collisions occur with alternating kinematic ordering, generating both positive and negative generators $\sigma_i^{\pm1}$ from the same pair of strands. Without non-Hermiticity, each pair of strands can cross at most once, such that the repeated, alternating crossings that make the non-commutativity of the braid group available then cannot occur, and the accessible braid words reduce to trivial permutation braids.

The combination of spin-dependent interactions and non-Hermitian trajectory curvature therefore constitutes the minimal physical picture required for the encoding of non-Abelian topological memory in solitonic lattice systems.

\end{document}